\documentclass[aps,prb,reprint,superscriptaddress,floatfix]{revtex4-2}

\usepackage[english]{babel}

\usepackage{iftex}
\ifLuaTeX
    \usepackage{fontspec}
    \defaultfontfeatures{Ligatures=TeX}
    \usepackage{mathtools}
    \usepackage{unicode-math}
    \unimathsetup{math-style=TeX, bold-style=TeX}
\else
    \usepackage[utf8]{inputenc}
    \usepackage[T1]{fontenc}
    \usepackage{lmodern}
    \usepackage{mathtools, amssymb}
\fi

\usepackage{tabularray}
\DefTblrTemplate{capcont}{short}{\UseTblrTemplate{caption-tag}{default}\UseTblrTemplate{caption-sep}{default}(continued)}
\SetTblrTemplate{capcont}{short}

\usepackage{quantikz}

\usepackage{dsfont}
\usepackage{graphicx}
\usepackage{multirow}
\usepackage{enumitem}
\usepackage{nicefrac} 
\usepackage{cancel}
\usepackage[dvipsnames]{xcolor}
\usepackage[colorlinks=true,linkcolor=blue,citecolor=blue,urlcolor=blue]{hyperref}
\usepackage{soul}
\usepackage[caption=false,subrefformat=parens]{subfig}

\newcommand{\figref}[1]{Fig.~\ref{#1}}
\newcommand{\Hop}{\mathcal H}
\newcommand{\Uop}{\mathcal U}

\usepackage[normalem]{ulem}

\begin{document}
\let\SMaddcontentsline\addcontentsline
\renewcommand{\addcontentsline}[3]{}

\title{Green's function quantum impurity solvers for dynamical mean-field theory on neutral-atom arrays with realistic noise}
\date{\today}

\author{Janik Kramer}
\affiliation{Technical University of Munich, School of CIT, Boltzmannstraße 3, 85748 Garching, Germany}
\affiliation{d-fine GmbH, An der Hauptwache 7, 60313 Frankfurt am Main, Germany}

\author{Rene B\"{o}ttcher}
\affiliation{Airbus Central Research and Technology, Willy-Messerschmitt-Straße 1, 82024 Taufkirchen, Germany}

\author{Nele Burchartz}
\affiliation{Institute for Frontier Materials on Earth and in Space, German Aerospace Center (DLR), 51170 Cologne, Germany}

\author{Lo\"ic Dumortier}
\affiliation{Institute for Frontier Materials on Earth and in Space, German Aerospace Center (DLR), 51170 Cologne, Germany}

\author{Suzana G. Fries}
\affiliation{Institute for Frontier Materials on Earth and in Space, German Aerospace Center (DLR), 51170 Cologne, Germany}

\author{Leon F. Granz}
\affiliation{Institute for Frontier Materials on Earth and in Space, German Aerospace Center (DLR), 51170 Cologne, Germany}

\author{Daniel Herr}
\affiliation{d-fine AG, Brandschenkestrasse 150, 8002 Zürich, Switzerland}

\author{Ria Jobanputra}
\affiliation{PlanQC GmbH, Münchener Str. 34, 85748 Garching, Germany}

\author{Martin Kiffner}
\affiliation{PlanQC GmbH, Münchener Str. 34, 85748 Garching, Germany}

\author{Ayse Kotil}
\affiliation{PlanQC GmbH, Münchener Str. 34, 85748 Garching, Germany}

\author{Andreas Kruckenhauser}
\affiliation{PlanQC Austria GmbH, Pembaurstra\ss e 14, 6020 Innsbruck, Austria}

\author{Marc Landmann}
\affiliation{Institute for Frontier Materials on Earth and in Space, German Aerospace Center (DLR), 51170 Cologne, Germany}

\author{Sabine Matysik}
\affiliation{d-fine GmbH, An der Hauptwache 7, 60313 Frankfurt am Main, Germany}

\author{Lara C. Pereira dos Santos}
\affiliation{Institute for Frontier Materials on Earth and in Space, German Aerospace Center (DLR), 51170 Cologne, Germany}

\author{Herzain I. Rivera-Arrieta}
\affiliation{Exomatter GmbH, Agnes-Pockels-Bogen 1, 80992 München, Germany}

\author{Simona Scheit}
\affiliation{d-fine GmbH, An der Hauptwache 7, 60313 Frankfurt am Main, Germany}

\author{Matthias Sperl}
\affiliation{Institute for Frontier Materials on Earth and in Space, German Aerospace Center (DLR), 51170 Cologne, Germany}

\author{Silvana Tumminello}
\affiliation{Institute for Frontier Materials on Earth and in Space, German Aerospace Center (DLR), 51170 Cologne, Germany}

\author{Anne-Maria Visuri}
\affiliation{PlanQC GmbH, Münchener Str. 34, 85748 Garching, Germany}

\author{Piero Naldesi}
\affiliation{PlanQC Austria GmbH, Pembaurstra\ss e 14, 6020 Innsbruck, Austria}

\begin{abstract}
Quantum computers provide direct access to the real-time evolution of strongly correlated impurity models, from which the Green's functions required by dynamical mean-field theory can be extracted. 
On current quantum platforms, however, gate errors and finite sampling limit the achievable accuracy, raising the question of which Green's function solver is most robust to them. 
Here, we compare two quantum impurity solvers: (i) an approach based on the Fourier transform of the real-time Green's function and (ii) a subspace expansion that uses only the overlaps between time-evolved states.
Both approaches are benchmarked with circuits compiled for a neutral-atom processor, under a realistic gate-level noise model that includes atom loss and with finite shot statistics. 
To advance toward material-specific applications, we consider the strongly correlated transition-metal oxide La$_{2}$CuO$_{4}$, whose nontrivial correlation effects are captured by a physically motivated single-orbital impurity model with few enough bath sites to permit exact reference solutions. 
After post-selection on the particle number, sum-rule normalization and correction for noise-induced damping, both protocols reconstruct the spectral function of the insulating model with errors below half the bath-discretization error, even for gate errors exceeding those of the baseline noise model. 
For the system sizes and noise levels investigated, this accuracy is limited primarily by the Trotter step and the finite time window rather than by gate noise. 
The self-energy remains more challenging to reconstruct. 
On the Matsubara axis, its error exceeds the bath-discretization error, and in a metallic test case, the damping correction degrades the reconstruction. 
On the real-frequency axis, it falls below half the discretization error only when the matrix pencil method is applied to the real-time Green's function measured with protocol (i) over a sufficiently long time window.
The achievable accuracy is thus governed primarily by the length of the time window and the choice of reconstruction method rather than by the measurement circuit, which calls for their joint optimization.
\end{abstract}

\maketitle

\section{Introduction}
\label{sec:intro}

Strongly correlated electrons underlie some of the most remarkable phenomena of condensed matter physics, including the Mott metal--insulator transition~\cite{Imada1998MetalInsulator}, Kondo screening and heavy-fermion behavior~\cite{hewson1997kondo,Coleman2007HeavyFermions}, Hund-metal physics~\cite{Lanata2013OrbitalSelectivity} and the transfer of spectral weight across the Fermi level in transition-metal oxides~\cite{Fujimori2001ElectronicStructure}. Describing these phenomena remains challenging within conventional electronic structure methods. Static mean-field approaches neglect dynamical electronic correlations, while exact many-body methods are restricted to small systems by the exponential growth of the Hilbert-space dimension.

Dynamical mean-field theory (DMFT)~\cite{MetznerVollhardt1989,Georges1992,Georges1996DMFT} retains the full temporal dynamics of local electronic correlations while approximating the spatial dependence of the electronic self-energy. The lattice problem is thereby mapped onto an effective impurity problem, in which a small region of the lattice is embedded in a self-consistently determined dynamical bath. This region can consist of a single site, described by the single-impurity Anderson model (SIAM)~\cite{AndersonSIAM}, or a cluster of sites~\cite{Kotliar2001CDMFT,Maier2005RMP}. Although the bath is non-interacting, the coupled impurity–bath system remains an interacting quantum many-body problem.

\begin{figure}[t]
    \centering
    \includegraphics[width=\columnwidth]{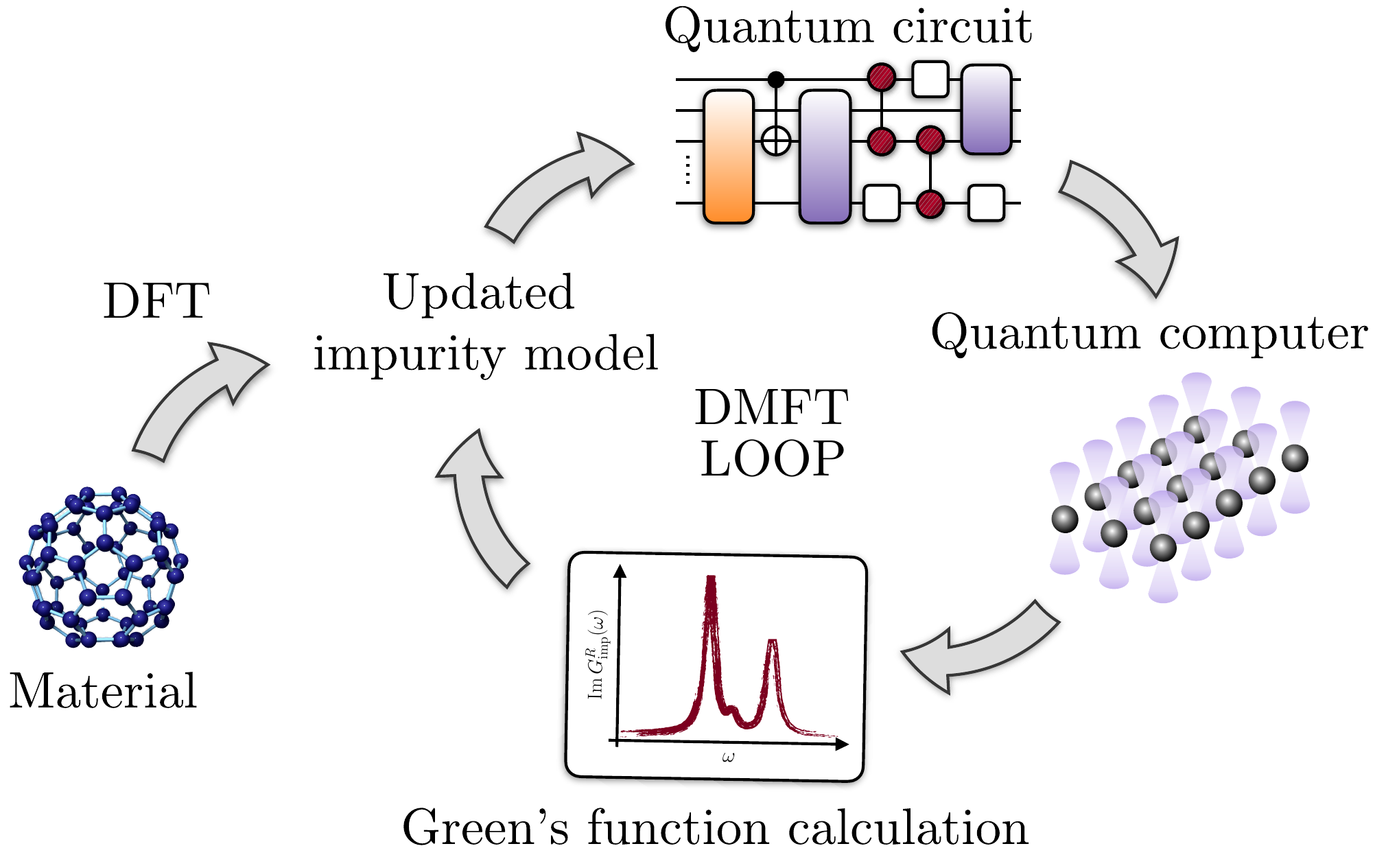}
    \caption{Schematic illustration of the DFT+DMFT cycle. The impurity model is constructed from the DFT-derived electronic structure and solved for its Green's function, and the bath is updated at each iteration until the self-consistency condition in Eq.~\eqref{eq:self-consistency} is satisfied. In the hybrid quantum-classical workflow, a quantum impurity solver replaces the conventional classical solver.}
    \label{fig:intro}
\end{figure}

The bath parameters are then determined self-consistently such that the impurity experiences the same effective electronic environment as a site of the original lattice. This condition is satisfied when the impurity Green's function, which describes the propagation of an electron or a hole added to the impurity, matches the local Green's function of the original lattice, computed using the self-energy obtained from the impurity model. Solving the impurity model and updating the bath are repeated until self-consistency is reached, and these two steps form the DMFT cycle illustrated in \figref{fig:intro}.

In simulations of real materials, DMFT is usually combined with density functional theory (DFT)~\cite{HohenbergKohn1964,KohnSham1965}. DFT provides the electronic band structure that enters the cycle, and DMFT adds the local dynamical electronic correlations. Together they make it possible to predict the properties of strongly correlated materials~\cite{Anisimov1997,Lichtenstein1998,Kotliar2006RMP,Held2007}.

The task of the impurity solver is to compute the impurity Green's function at every iteration of the DMFT cycle. Several classical impurity solvers exist, each limited in a different way. Exact diagonalization is restricted by the size of the bath~\cite{Caffarel1994ED}, while quantum Monte Carlo requires analytic continuation to obtain real-frequency quantities~\cite{JarrellGubernatis1996} and may suffer from the sign problem in multiorbital systems~\cite{Gull2011CTQMC}. The numerical renormalization group and real-time tensor network methods face limitations associated with the number of impurity orbitals and the evolution time~\cite{Bulla2008NRG,Wolf2014Chebyshev,Ganahl2015MPS,Bauernfeind2017FTPS}.

Results from computational complexity bound what classical methods can do. The ground-state and free energies of an impurity coupled to a bath of $N_b$ sites can be computed classically in time polynomial in $N_b$~\cite{BravyiGosset2017,Jiang2026,Arunachalam2026}. Simulating its real-time evolution, instead, can be as hard as universal quantum computation~\cite{Arunachalam2026,Jiang2026}. In both cases, the classical methods~\cite{BravyiGosset2017,Vilkoviskiy2023,Thoenniss2024} carry a cost exponential in the number of impurity orbitals. In practice, this prevents their application to realistic multiorbital impurities.

Quantum processors offer an alternative route to the simulation of impurity dynamics.
By encoding the fermionic spin orbitals in qubits~\cite{JordanWigner1928,Bravyi2002,Verstraete2005}, the many-body state can be represented using a number of qubits linear in the system size, irrespective of its entanglement.
The time evolution can then be implemented through quantum gates without explicitly storing the exponentially large many-body wave function~\cite{Feynman1982,CiracZoller2012Goals,Bloch2008ManyBody,BlattRoos2012QS,FermionicProcessor,Naldesi2023FermionicCorrelations}.

This time evolution provides access to the impurity Green's function, whose particle-addition and particle-removal contributions can be expressed in terms of overlaps between quantum states.
The corresponding correlation functions can be measured on a quantum processor~\cite{Bauer2016Hybrid,Keen2020,Jaderberg2020,Rungger2020}, giving access to the real-frequency response without analytic continuation.
Alternatively, the states generated along the time evolution encode the excitation energies and spectral weights entering the Lehmann representation of the Green's function~\cite{Lehmann1954}.
These quantities can be extracted from a subspace spanned by the time-evolved states~\cite{McClean2017QSE,Stair2020,Klymko2022,Jamet2022,Yoshioka2025}.
Both approaches allow the quantum processor to serve as an impurity solver within the DMFT cycle (\figref{fig:intro}).

On current noisy devices~\cite{Preskill2018NISQ} this comes at a price. Evaluating the Green's function at each time point requires the execution of a separate quantum circuit. Gate errors accumulate with circuit depth, which increases with the evolution time, and each value is estimated from a finite number of circuit repetitions (shots). Circuit depth and measurement budget thus limit the bath size and the attainable accuracy. Both quantities are the resources against which the performance of a quantum impurity solver must be assessed.

Within these limits, self-consistent DMFT calculations with quantum impurity solvers have so far been demonstrated only for the smallest impurity models, with a single bath site, on quantum hardware~\cite{Keen2020,Rungger2020,Steckmann2023,Backes2023} or emulated devices~\cite{Ehrlich2025,Diniz2024}, and for up to seven bath sites in noiseless simulations~\cite{Jamet2022,Hogan2026}. Other studies call the quantum solver only once, on a bath from a classically converged DMFT calculation. This has been demonstrated on quantum hardware for up to six bath sites~\cite{Selisko2025,Wolf2026DMFT,Hogan2026,Pedersen2026} and in simulations without gate noise for up to eleven bath sites~\cite{Karabin2026,Patel2026,Jamet2023}. Table~\ref{tab:literature} in Appendix~\ref{sm:biblio} summarizes these works, together with alternative hybrid approaches such as the Gutzwiller scheme of Ref.~\cite{Yao2021}.

These studies differ in the impurity solvers, benchmark metrics and noise conditions, which makes a systematic comparison of their results nontrivial. To the best of our knowledge, no study has compared different families of quantum impurity solvers for the same impurity problem under platform-specific noise conditions, at equal shot budgets and, separately, at equal numbers of executed $CZ$ gates. 

In the following, we compare two families of quantum impurity solvers that differ in how they extract spectral information from the time evolution.
Time-domain protocols reconstruct the Green's function in frequency space by Fourier transforming real-time correlators, with a spectral resolution limited by the accessible evolution time~\cite{Bauer2016Hybrid,Keen2020}. Frequency-domain protocols instead extract the poles and spectral weights of the Green's function from a subspace of time-evolved states~\cite{Klymko2022}.
This approach can achieve a comparable spectral resolution at shorter evolution times, but the extraction of spectral information may become sensitive to errors in the measured data~\cite{Moitra2015}.
Whether the shorter evolution times translate into improved reconstruction accuracy under finite quantum resources is therefore not evident.

As representatives of the two families, we select the real-time measurement of the Green's function followed by a Fourier transform (TEV, Appendix~\ref{sm:tev}) and a time-evolution quantum subspace expansion based exclusively on overlap measurements (\mbox{QSE-S}, Appendix~\ref{sm:qse}).
Both protocols rely on the same ground state preparation and time evolution, but differ in circuit depth, number of circuits and classical post-processing.

The comparison is carried out under the noise of a neutral-atom processor. Neutral atoms trapped in optical tweezers form a quantum computing platform whose entangling gates use laser excitation to Rydberg states~\cite{Browaeys2020Rydberg,Bernien2017Rydberg51,bluvstein2024logical,manetsch2025tweezer}. All circuits are compiled into the native gate set of the processor and simulated with a gate-level noise model built on experimental data, which includes the error mechanisms of the platform (Sec.~\ref{sec:hardware}). All results are sampled with a finite measurement budget.

As a physically motivated benchmark, we consider a single-orbital impurity model of the parent cuprate compound La$_2$CuO$_4$, with interaction strengths corresponding to insulating and metallic regimes. We study impurity models with up to five bath sites, that is, up to 13 qubits including the ancilla, for which exact reference solutions are accessible to classical solvers. The benchmark measures the reconstruction errors in the spectral function and in the self-energy against the number of shots and the total number of executed $CZ$ gates. We separate the error contributions of bath discretization, Trotterization, gate noise and finite sampling, and assess how far post-selection and classical post-processing mitigate the errors of the quantum simulation.

We find that, at the considered system sizes, the accuracy of the reconstructed Green's function is governed by the time window over which the impurity correlators are measured, by the Trotter step and by the spectral reconstruction method, rather than by the measurement circuit. After post-selection on the particle numbers, sum-rule normalization and correction for noise-induced damping, both protocols reconstruct the spectral function of the insulating model with an error below half the bath-discretization error. TEV does so with fewer shots and fewer executed $CZ$ gates than \mbox{QSE-S}. The most accurate reconstruction, however, is the frequency-domain one applied to the longer time series measured for TEV. The shorter time window of frequency-domain protocols thus does not by itself give higher accuracy for a given quantum resource budget.

The manuscript is organized as follows. Section~\ref{sec:dmft} reviews the DMFT mapping and introduces the material and the bath discretization, Sec.~\ref{sec:impurity} the protocols, the post-selection and the post-processing, Sec.~\ref{sec:gsprep} the ground-state preparation, Sec.~\ref{sec:hardware} the platform and its noise model, and Sec.~\ref{sec:results} the benchmark results; Sec.~\ref{sec:conclusions} concludes the manuscript.

\section{Dynamical mean-field theory}
\label{sec:dmft}

DMFT~\cite{Georges1992,Georges1996DMFT} maps the interacting lattice problem onto an effective impurity model, in which an interacting impurity is coupled to a self-consistently determined non-interacting bath representing the surrounding lattice. This approximation becomes exact in the limit of infinite coordination number, provided that the hopping amplitudes are scaled with the inverse square root of the coordination number~\cite{MetznerVollhardt1989}. The resulting impurity model is the SIAM, whose Hamiltonian for a single impurity orbital and a bath of $N_b$ sites reads
\begin{align}
\begin{aligned}\Hop={}&\sum_\sigma(\epsilon_d-\mu)\,n_\sigma+U\,n_\uparrow n_\downarrow\\&+\sum_{k,\sigma}\epsilon_k\,d_{k\sigma}^\dagger d_{k\sigma}+\sum_{k,\sigma}V_k\big(d_{k\sigma}^\dagger c_\sigma+{\rm h.c.}\big).\end{aligned}
\label{eq:SIAM}
\end{align}
Here we define two sets of fermionic creation and annihilation operators, $\{c_\sigma^\dagger,c_\sigma\}$ for the impurity and $\{d_{k\sigma}^\dagger,d_{k\sigma}\}$ for the $k=1,\dots,N_b$ bath sites, with spin index $\sigma$, and $n_\sigma=c_\sigma^\dagger c_\sigma$ is the spin-resolved impurity occupation number operator. The parameter $\epsilon_d$ denotes the impurity energy level, $U$ the local Coulomb interaction strength, $\epsilon_k$ the energy of bath site $k$, and $V_k$ the hopping amplitude between the impurity and bath site $k$, which is assumed to be real. The bath energies $\epsilon_k$ are defined relative to the chemical potential $\mu$, such that $\mu$ enters the Hamiltonian explicitly only through the impurity energy term. The Hamiltonian $\Hop$ commutes with the operator for the total electron number $N$ and, separately, with the operators for particle numbers $N_\uparrow$ and $N_\downarrow$ of each spin, so that its eigenstates can be chosen with definite $N$, $N_\uparrow$ and $N_\downarrow$.

The central quantity of interest in DMFT is the retarded Green's function of the impurity,
\begin{align}
iG^R_\sigma(t)=\Theta(t)\,\langle\{c_\sigma(t),c_\sigma^\dagger\}\rangle,
\label{eq:retGF}
\end{align}
where $\Theta$ is the Heaviside step function, $\{\cdot,\cdot\}$ denotes the anticommutator, and $\langle\cdot\rangle$ the thermal expectation value with respect to the equilibrium state of the Hamiltonian $\Hop$ at inverse temperature $\beta=1/k_{B}T$. The annihilation operator in the Heisenberg picture is given by $c_\sigma(t)=e^{i\Hop t}c_\sigma e^{-i\Hop t}$. For the paramagnetic solution the relevant quantity is the spin-averaged Green's function $\bar G=\tfrac12(G^R_\uparrow+G^R_\downarrow)$. The Fourier–Laplace transform of the retarded Green’s function,
\begin{align}
G^R_\sigma(z)=\int_0^\infty dt\,e^{izt}G^R_\sigma(t),
\label{eq:ret_green_om}
\end{align}
is a function of the complex frequency $z$ in the upper half-plane $(\operatorname{Im}z>0)$.

The bath acts on the impurity through the hybridization function
\begin{align}
\Delta^{(N_b)}(z)=\sum_{k=1}^{N_b}\frac{V_k^2}{z-\epsilon_k},
\label{eq:hybridization}
\end{align}
from which we obtain the non-interacting impurity Green's function
\begin{align}
G_0(z)=\frac{1}{z-(\epsilon_d-\mu)-\Delta^{(N_b)}(z)}
\label{eq:G_non_interacting}
\end{align}
corresponding to the Green's function of the Hamiltonian in Eq.~\eqref{eq:SIAM} at $U=0$. The self-energy, which accounts for the effects of the local Coulomb interaction on the impurity Green’s function, is defined by the Dyson equation
\begin{align}
\Sigma(z)=G_0(z)^{-1}-\bar G(z)^{-1}.
\label{eq:dyson}
\end{align}
The central approximation of single-site DMFT is to neglect the momentum dependence of the lattice self-energy while retaining its full frequency dependence, $\Sigma(\mathbf{k},z)\approx\Sigma(z),$ where $\Sigma(z)$ is obtained from the effective impurity model. Within this approximation, the local lattice Green’s function is given by
\begin{align}
G_{\rm loc}(z)=\int d\xi\,
\frac{\rho(\xi)}{z+\mu-\epsilon_d-\xi-\Sigma(z)},
\end{align}
where $\xi$ are the non-interacting band energies measured relative to the impurity energy level $\epsilon_d$, and $\rho(\xi)$ is the corresponding non-interacting density of states. The bath is determined self-consistently by requiring that the impurity Green’s function reproduces the local lattice Green’s function,
\begin{align}
\bar G(z)=G_{\rm loc}(z).
\label{eq:self-consistency}
\end{align}
This self-consistency condition ensures that the impurity embedded in its effective bath reproduces the local single-particle properties of the lattice. Since the self-energy $\Sigma$ itself depends on the bath, the self-consistency condition Eq.~\eqref{eq:self-consistency} must be satisfied through an iterative procedure. As schematically illustrated in \figref{fig:intro}, the impurity model is initially constructed based on a DFT calculation and subsequently solved for the impurity Green's function $\bar G$. The DMFT self-energy $\Sigma$ is determined using the Dyson equation, Eq.~\eqref{eq:dyson}, and serves as input for the calculation of the local lattice Green’s function $G_{\rm loc}$. The hybridization function, Eq.~\eqref{eq:hybridization}, is then updated, and the procedure is repeated until self-consistency is reached. 

We evaluate the retarded Green's function, Eq.~\eqref{eq:ret_green_om}, at a finite distance $\eta>0$ from the real-frequency axis, $z=\omega+i\eta$, such that each spectral pole is represented by a Lorentzian with a half-width of $\eta$ in the spectral function
\begin{align}
A_\sigma(\omega)=-\frac1\pi\,{\rm Im}\,G^R_\sigma(\omega+i\eta).
\label{eq:spectral}
\end{align}
The broadening parameter $\eta$ thus sets the energy resolution of the spectral function. Throughout this work, we use the same broadening for the retarded Green's function and the self-energy, and adopt the shorthand notation $G(\omega)\equiv G(\omega+i\eta)$ and $\Sigma(\omega)\equiv\Sigma(\omega+i\eta)$; the spin index $\sigma$ is dropped where it is not needed.

\subsection{Material and bath discretization}
\label{sec:system}

We apply this scheme to a material that exhibits strong electronic correlation effects while allowing for a sufficiently compact impurity model to enable a systematic benchmark of quantum impurity solvers. This material is La$_2$CuO$_4$, the parent compound of the cuprate superconductors, a charge-transfer insulator~\cite{ZSA1985} whose low-energy electronic structure can be described within an effective single-band picture based on the antibonding band formed by hybridization between the Cu $d_{x^2-y^2}$ and O $2p$ orbitals~\cite{Emery1987,ZhangRice1988}. This band is half-filled and separated from other bands in the vicinity of the Fermi level, so that the impurity can be modeled by a single orbital. Within this effective single-band description, the local interaction $U$ opens a Mott gap, which plays the role of the charge-transfer gap of La$_2$CuO$_4$~\cite{ZhangRice1988,deMedici2009}. The DFT-derived band is projected onto a maximally localized Wannier function~\cite{Marzari2012,Lechermann2006} and the DMFT cycle is  iterated until self-consistency is reached. The DMFT calculations are performed using the \texttt{solid\_dmft} framework~\cite{Merkel2022} built on TRIQS~\cite{TRIQS2015}, employing a continuous-time hybridization-expansion (CT-HYB) impurity solver~\cite{Gull2011CTQMC} at an inverse temperature of $\beta=10$~eV$^{-1}$. We consider two paramagnetic DMFT solutions, each with its own self-consistently determined bath (Appendix~\ref{sm:model}). Our primary benchmark is the insulating solution at $U=5$, whose spectral gap is consistent with the observed insulating character of undoped La$_2$CuO$_4$. The metallic solution at $U=1$ provides a contrasting test case: it allows us to assess whether the impurity solvers reconstruct the spectral function and self-energy with comparable accuracy in the metallic and insulating regimes. 

The quantum impurity solvers considered below compute the impurity Green’s function for the Hamiltonian in Eq.~\eqref{eq:SIAM} and require a finite number of bath sites. The self-consistently determined hybridization function $\Delta(z)$, corresponding to a continuous bath, is therefore approximated by its discretized representation $\Delta^{(N_b)}(z)$ in Eq.~\eqref{eq:hybridization} with $N_b$ bath sites and with the bath-parameters $\epsilon_k$ and $V_k$ fitted to $\Delta(z)$ on the Matsubara axis~\cite{Caffarel1994ED} for $N_b=1,\ldots,10$. Increasing the number of bath sites generally improves the accuracy of the discretized hybridization function but comes at the expense of increased quantum resource requirements for solving the resulting impurity model. Each impurity solver is called once using the bath parameters fitted to the classically converged DMFT solution. Here, we assume zero temperature (see Appendix~\ref{sm:green_def} for details) and evaluate the expectation value in Eq.~\eqref{eq:retGF} with respect to the ground state of the finite-bath SIAM Hamiltonian, Eq.~\eqref{eq:SIAM}. For all the baths considered, exact diagonalization yields a ground-state spin doublet with an odd number of electrons (see Appendix~\ref{sm:doublet}). Since $\Hop$ is invariant under spin rotations, the two members of this doublet, which we denote by $\ket{\psi_0^+}$ and $\ket{\psi_0^-}$, are degenerate and are mapped onto each other by a spin flip, which exchanges $N_\uparrow$ and $N_\downarrow$. When evaluated for either state alone, $G^R_\uparrow$ and $G^R_\downarrow$ differ, because the two spin channels are not equally populated. Their spin-averaged Green's function $\bar G$ is identical for $\ket{\psi_0^+}$ and $\ket{\psi_0^-}$ (see Appendix~\ref{sm:doublet}) and corresponds to the zero-temperature limit of the thermal Green's function. The two doublet members also yield consistent results when using the quantum impurity solvers (cf. Appendix~\ref{sm:tables}). We therefore benchmark the performance of the quantum impurity solvers against the numerically exact zero-temperature solution, although the prior DMFT cycle was converged at $\beta=10$~eV$^{-1}$. Integrating the quantum solvers directly into the finite-temperature DMFT cycle would require extending the present ground-state protocols to finite temperatures, which could be pursued in future work. Nevertheless, the present ground-state approach provides a controlled setting for systematically assessing the performance of quantum impurity solvers under realistic hardware noise and finite sampling statistics, independently of the convergence behavior of the DMFT cycle.

A good fit on the imaginary Matsubara axis does not guarantee an accurate representation of the pole structure of the hybridization function on the real-frequency axis, where the benchmark is carried out. We therefore assess the quality of the bath discretization in terms of the physical quantities considered in the benchmark. The finite-bath model is solved by exact diagonalization, for all bath sizes up to $N_b=10$, and the solution determined for the largest bath is taken as reference. The bath discretization error $\varepsilon_{\rm disc}$ at a given bath size $N_b$ is quantified using the $L_1$ distances between the corresponding spectral function and self-energy and their respective reference solutions at $N_b=10$,
\begin{align}
\mathcal L^{(1)}_A &=\int d\omega\,|A(\omega)-A_{\rm ref}(\omega)|,\\
\mathcal L^{(1)}_\Sigma &=\int d\omega\,|\Sigma(\omega)-\Sigma_{\rm ref}(\omega)|,
\end{align}
where $A(\omega)=-{\rm Im}\,\bar G(\omega)/\pi$ is the spin-averaged spectral function. Both distances are evaluated using the broadening parameter $\eta$ specified in Sec.~\ref{sec:tev}, with the integration restricted to the energy window $|\omega|\le6$~eV. The resulting quantity $\mathcal L^{(1)}_A$ is dimensionless, whereas $\mathcal L^{(1)}_\Sigma$ is given in eV$^2$ (see Table~\ref{tab:sm_disc}). At $U=5$, the discretization error drops by an order of magnitude from $N_b=5$ to $N_b=6$; the reference is therefore comparatively loose for the bath sizes studied here.
In the metallic case, $U=1$, the error is smaller and decreases gradually with $N_b$ (see Appendix~\ref{sm:model}).

The solver error is the same pair of distances of the reconstructed spectral function and self-energy from the exact solution of the same finite-bath Hamiltonian. We draw half the discretization error, $\varepsilon_{\rm disc}/2$, in the figures as a guide to the eye, not as an accuracy target. This helps comparing the error of the solver with the error already made by representing the bath with $N_b$ sites, whereas the accuracy that a solver must reach is set by the convergence of the self-consistency, which is not addressed here (Appendix~\ref{sm:thresholds}). We consider the self-energy besides the spectral function because it is the quantity that enters Eq.~\eqref{eq:self-consistency}. On the real axis it shows the gap and the positions of the poles more sharply than on the Matsubara axis (Appendix~\ref{sm:green_def}).

\begin{figure}[t!]
\centering
\includegraphics[width=\columnwidth]{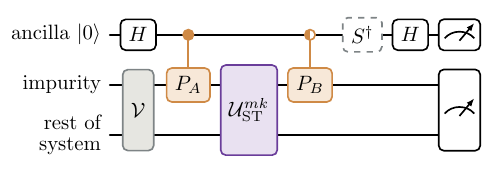}
\caption{Measurement of the correlator  $\langle\psi_0|P_B(t_k)P_A|\psi_0\rangle$, with $P_A,P_B\in\{X,Y\}$ on the impurity qubit of spin $\sigma$: $\mathcal V$ prepares the ground state, $\Uop_{\rm ST}^{mk}$ evolves the register to $t_k$, and H is the Hadamard gate. $P_A$ is controlled by the ancilla in $\ket1$; $P_B$ is controlled in $\ket1$ in TEV (filled half of the dot), so that the interfering branches lie in the sector of $\ket{\psi_0}$, and in $\ket0$ in \mbox{QSE-S} (open half), so that both branches lie in the sectors $N_\sigma\pm1$ and the register readout separates the two channels. The ancilla is measured in the $X$ basis or, in \mbox{QSE-S}, with the dashed $S^\dagger$, in the $Y$ basis, for the real and imaginary parts. Every time $t_k$ is a separate circuit, and the register is measured in the computational basis for the post-selection (Sec.~\ref{sec:parity}).}
\label{fig:circuits}
\end{figure}

\section{Quantum impurity solvers}
\label{sec:impurity}
The DMFT cycle of Sec.~\ref{sec:dmft} requires, at each iteration, the calculation of the Green's function of the SIAM in Eq.~\eqref{eq:SIAM}.
In this section we show how a quantum processor computes it with the two protocols, TEV and \mbox{QSE-S}, and how their data are post-selected and post-processed.

At positive times, the Green's function of Eq.~\eqref{eq:retGF} splits into the amplitudes of two channels,
\begin{align}
iG^R_\sigma(t)&=S^{\rm e}(t)+\overline{S^{\rm h}(t)},
\label{eq:qses_tev}\\
S^{\rm e}(t)&=\langle c_\sigma(t)\,c_\sigma^\dagger\rangle,\quad S^{\rm h}(t)=\langle c_\sigma^\dagger(t)\,c_\sigma\rangle,
\label{eq:Sigma_k}
\end{align}
where $S^{\rm e}$ and $S^{\rm h}$ are the return amplitudes of the ground state with an electron (e) or a hole (h) added at the impurity, after an evolution for a time $t$.
The protocols we propose are based on the same sequence: we prepare the ground state, entangle it with an ancilla, evolve it in time and measure the ancilla.
Still, they differ in which parts of the correlators of Eq.~\eqref{eq:S_pauli} they measure, only the real ones (TEV) or also the imaginary ones (\mbox{QSE-S}), and in how they post-process them.

To run this sequence on a quantum processor, we first map the spin orbitals of the SIAM onto qubits by a Jordan--Wigner (JW) transformation~\cite{JordanWigner1928}.
The transformation maps each of the $2(N_b+1)$ spin orbitals onto one qubit, whose state gives the occupation of the orbital, and each fermionic operator $a_j$ onto Pauli operators.
To preserve the fermionic anticommutation, it orders the orbitals along a one-dimensional path, i.e.\ an ordering of the orbitals, and attaches to $a_j$ a string of $Z$ operators on the qubits that precede qubit $j$ along the path,
\begin{align}
\label{eq:jw}
a_j&=\Big(\prod_{l<j}Z_l\Big)\,\sigma_j^-,\qquad
a_j^\dagger a_j=\tfrac12(\mathds{1}-Z_j),\\ &\sigma_j^-=\tfrac12(X_j+iY_j),
\end{align}
where $a_j$ is the impurity operator $c_\sigma$ or a bath operator $d_{k\sigma}$, and $X_j$, $Y_j$ and $Z_j$ are the Pauli operators on qubit $j$.
In a hopping term $a_i^\dagger a_j$ the two strings cancel on the qubits that precede both, and leave the parity of the qubits between $i$ and $j$ along the path (Appendix~\ref{sm:encoding}).

The path is a free choice, and it decides which qubits each string covers.
In Eq.~\eqref{eq:SIAM} the impurity couples to every bath site (star geometry), whereas on a path a qubit has at most two neighbors, so that for $N_b>2$ some hoppings carry a string.
Each string extends the hopping to all the qubits it covers, up to $N_b$ for the farthest bath site, so that the cost of a Trotter step grows as $N_b^2$ (Appendix~\ref{sm:encoding}).
We therefore transform the bath into a nearest-neighbor chain, by the Lanczos tridiagonalization started from the bath orbital $\sum_kV_kd_{k\sigma}$ that couples to $c_\sigma$~\cite{Wilson1975,Saad2011}.
The impurity orbital is untouched, and so is its Green's function (Appendix~\ref{sm:chain}).
With the two impurity qubits next to each other and each spin chain attached to its own impurity qubit, every hopping acts only on neighboring qubits and requires no string (Appendix~\ref{sm:encoding}).

The ground state $\ket{\psi_0}$ of the chain is prepared with the circuit $\mathcal V$ of Sec.~\ref{sec:gsprep}.
We evolve it with second-order Trotter steps $\Uop_{\rm ST}$ of length $\Delta t_{\rm ST}$, whose error we quantify in Sec.~\ref{sec:res_lambda}.
Each step conserves $N_\uparrow$ and $N_\downarrow$ (Appendix~\ref{sm:trotter}), so it does not mix sectors, i.e.\ sets of states with different $N_\uparrow$ and $N_\downarrow$.

On this path each impurity operator equals $\sigma^-$ on its qubit times the parity of a conserved particle number (Appendix~\ref{sm:encoding}).
In the absence of errors the two parities in each amplitude of Eq.~\eqref{eq:Sigma_k} are equal and cancel.
The replacement of $c_\sigma$ by $\sigma^-$ therefore holds in correlators but not for the operators themselves, and only approximately for the prepared state and under noise (Sec.~\ref{sec:parity}).
The amplitudes become $S^{\rm e}(t)=\langle\sigma^-(t)\,\sigma^+\rangle$ and $S^{\rm h}(t)=\langle\sigma^+(t)\,\sigma^-\rangle$, with $\sigma^\pm$ on the impurity qubit of spin $\sigma$ and $\sigma^+=(\sigma^-)^\dagger$.

Expanding $\sigma^\pm$, each amplitude is a combination of the four correlators $\langle P_B(t)P_A\rangle$, with $P_A,P_B\in\{X,Y\}$.
The terms $\langle\sigma^\pm(t)\,\sigma^\pm\rangle$, which add or remove two electrons, vanish, so that $\langle Y(t)Y\rangle=\langle X(t)X\rangle$ and $\langle X(t)Y\rangle=-\langle Y(t)X\rangle$ and only two correlators are independent.
Hence
\begin{align}
S^{\rm e,h}(t)=\tfrac12\big[\langle X(t)X\rangle\pm i\langle Y(t)X\rangle\big],
\label{eq:S_pauli}
\end{align}
with the upper (lower) sign for addition (removal).
Noise can break these relations, so we measure and average all four correlators (Appendices~\ref{sm:tev_circuit} and \ref{sm:qse_circuit}).

Since $P_B(t)P_A$ is not Hermitian, its expectation value is not that of an observable.
We measure each correlator with the Hadamard test~\cite{Somma2002,Roncaglia2003} of \figref{fig:circuits}.
The ancilla controls $P_A$ before and $P_B$ after the evolution, and the two branches interfere on the ancilla.
Its readout basis selects the real or the imaginary part.

\subsection{Time domain}
\label{sec:tev}

The first protocol, TEV, measures the retarded Green's function, the sum in Eq.~\eqref{eq:qses_tev}, directly in the time domain. It therefore uses only the real parts of the correlators calculated on the ground state $|\psi_0\rangle$,
\begin{align}
M_{BA}(t_k)={\rm Re}\,\langle\psi_0|P_B(t_k)P_A|\psi_0\rangle,
\label{eq:M_re}
\end{align}
evaluated at times $t_k=k\,\delta t$, $k=0,\dots,K$, with $\delta t=m\,\Delta t_{\rm ST}$ (Appendix~\ref{sm:tev_circuit}). By Eq.~\eqref{eq:S_pauli}, $iG^R_\sigma(t_k)=M_{XX}(t_k)+iM_{YX}(t_k)$, where we replace $M_{XX}$ by $\tfrac12(M_{XX}+M_{YY})$ and $M_{YX}$ by $\tfrac12(M_{YX}-M_{XY})$, which coincide in the absence of noise. Each correlator is measured with the Hadamard test in \figref{fig:circuits}, with the ancilla measured in the $X$ basis.

We obtain the frequency-domain Green's function from Eq.~\eqref{eq:ret_green_om} at $z=\omega+i\eta$, which amounts to Fourier transforming the damped signal $G^R(t)e^{-\eta t}$. Because $G^R(t)$ is measured on the finite grid $t_k$, we approximate the transform by a sum over the samples,
\begin{align}
G^R(\omega)\simeq\sum_{k=0}^{K}c_k(\omega)\,G^R(t_k)\,e^{-\eta t_k},
\label{eq:ft}
\end{align}
where $c_k(\omega)$ are the weights of the Filon quadrature~\cite{Filon1928}. The quadrature interpolates $G^R(t)e^{-\eta t}$ with a cubic spline and integrates the oscillating factor $e^{i\omega t}$ exactly. Unlike a discrete Fourier transform, which treats the full integrand as constant between samples, this approach bounds the sampling error independently of $\omega$ (Appendix~\ref{sm:filon}).

We take $\eta=0.5$~eV, which resolves the main spectral peaks for every bath size considered. These peaks are separated by more than 1~eV. Some baths also contain closer pairs of poles that this broadening does not resolve. These pairs are an artifact of the finite bath (Appendix~\ref{sm:eta}).

The broadening sets the required time window $T=K\,\delta t$. We set $T\simeq3/\eta$, so that the signal discarded beyond $T$ is damped to $e^{-\eta T}\simeq5\%$. A smaller $\eta$ would require a longer window and therefore deeper circuits.

The time step, in turn, must be small enough to resolve the fastest oscillations in the signal. We require $\delta t<\pi/\omega_{\max}$, where $\omega_{\max}$ is the largest excitation energy with sizable weight, to prevent higher frequencies from being aliased onto lower ones (Appendix~\ref{sm:tev_grid}).

\subsection{Frequency domain}
\label{sec:qse}

The second protocol, \mbox{QSE-S}, extracts the poles of the Green's function from the two amplitudes of Eq.~\eqref{eq:Sigma_k}, measured separately with the imaginary parts of the correlators, which carry the distinction between addition and removal. For a finite bath, the Green's function is a finite sum of poles, given by the Lehmann representation~\cite{Lehmann1954},
\begin{align}
\begin{aligned}G^R_\sigma(\omega)={}&\sum_{p\in{\rm e}}\frac{w_p^{\rm e}}{\omega+i\eta-(E_p-E_0)}\\&+\sum_{p\in{\rm h}}\frac{w_p^{\rm h}}{\omega+i\eta+(E_p-E_0)},\end{aligned}
\label{eq:Gimp_w}
\end{align}
where the sums run over eigenstates $\ket p$ of $\Hop$, with energies $E_p$, connected to the ground state $\ket{\psi_0}$, of energy $E_0$, by adding or removing an electron of spin $\sigma$. These are the addition (e) and removal (h) channels, respectively. Their weights are $w_p^{\rm e}=|\langle p|c_\sigma^\dagger|\psi_0\rangle|^2$ and $w_p^{\rm h}=|\langle p|c_\sigma|\psi_0\rangle|^2$. The eigenstates in each channel have fixed $N_\uparrow$ and $N_\downarrow$. Only a few poles have sizable weights, and \mbox{QSE-S} targets these poles.

We sample the two amplitudes, $S_k^{\rm e,h}\equiv S^{\rm e,h}(t_k)$, at times $t_k=k\,\Delta t$, $k=0,\dots,n_{\rm sub}$, with $n_{\rm sub}$ the subspace size defined below. The step $\Delta t=m\,\Delta t_{\rm ST}$ is again a multiple of the Trotter step. We choose it equal to the TEV step $\delta t$, although this is not required, and use a shorter time window.

Let $\Uop=e^{iE_0'\Delta t}\,\Uop_{\rm ST}^m$ be the evolution over one time step, with $e^{-iE_0'\Delta t}$ the phase that $\Uop_{\rm ST}^m$ gives to $\ket{\psi_0}$. If $\ket{\psi_0}$ is an eigenstate of $\Uop_{\rm ST}$, then $\Uop\ket{\psi_0}=\ket{\psi_0}$ and the overlaps are sums of exponentials (Appendix~\ref{sm:qses}),
\begin{equation}
S_k^{\rm e,h}=\sum_{p}\tilde w_p^{\rm e,h}\,\big(\zeta_p^{\rm e,h}\big)^k,
\label{eq:Sigma_exp}
\end{equation}
with non-negative weights $\tilde w_p^{\rm e,h}$ and poles $\zeta_p^{\rm e,h}$. If the prepared state is not an eigenstate of $\Uop$, additional frequencies appear (Appendices~\ref{sm:qses} and \ref{sm:stationarity}).

We measure the overlaps with the Hadamard test in \figref{fig:circuits}, in which the ancilla controls $P_B$ from $\ket{0}$ rather than $\ket{1}$~\cite{Yoshioka2025}. Both branches of the circuit then end in sectors with one electron more or one less than $\ket{\psi_0}$, and register readout separates the two channels (Appendix~\ref{sm:qse_circuit}). We measure the ancilla in both the $X$ and $Y$ bases to obtain the real and imaginary parts.

A real-time quantum subspace expansion~\cite{McClean2017QSE,Stair2020,Klymko2022,Jamet2022,Yoshioka2025} searches for the poles of the Green's function in a small subspace spanned by the time evolution of an initial state. For each channel, the subspace is spanned by $\ket{\phi_k}=\Uop^k\ket\chi$, $k=0,\dots,n_{\rm sub}-1$, where $\ket\chi$ is $c_\sigma^\dagger\ket{\psi_0}$ or $c_\sigma\ket{\psi_0}$, depending on the channel. The measured overlaps $S_k^{\rm e,h}$ are the overlaps of these states with the initial state $\ket\chi$ when $\ket{\psi_0}$ is an eigenstate of $\Uop$ (Appendix~\ref{sm:qses}).

The standard form of the expansion, which we call QSE-H, diagonalizes $\Hop$ in this subspace. In the construction considered here, its matrix elements $\langle\phi_i|\Hop|\phi_j\rangle$ require controlled preparation of the ground state. This makes its circuits an order of magnitude deeper than those of \mbox{QSE-S} (Appendix~\ref{sm:qseh}), so we do not use QSE-H.

We extract the poles instead by projecting the time-evolution operator onto this subspace. The projection requires the overlaps between subspace states, $S^{(0)}_{ij}=\langle\phi_i|\phi_j\rangle$, and between states separated by one further step, $S^{(1)}_{ij}=\langle\phi_i|\Uop|\phi_j\rangle$. Since $\Uop$ is unitary, both matrices reduce to the measured sequence for the corresponding channel, $S^{(0)}_{ij}=S^{\rm e,h}_{j-i}$ and $S^{(1)}_{ij}=S^{\rm e,h}_{j-i+1}$, with $S^{\rm e,h}_{-k}=\overline{S^{\rm e,h}_k}$, so that no additional circuit is needed. The projected problem is the matrix pencil~\cite{Hua1990,Klymko2022,Shen2023ODMD,Ding2024ESPRIT}
\begin{equation}
\mathbf S^{(1)}\mathbf d_p=\zeta_p\,\mathbf S^{(0)}\mathbf d_p,
\label{eq:qses_pencil}
\end{equation}
whose eigenvalues $\zeta_p=e^{-i\varepsilon_p\Delta t}$ give, through their phases, the excitation energies $\varepsilon_p$ of the effective Hamiltonian $\Hop_{\rm eff}=\Hop+O(\Delta t_{\rm ST}^2)$ generated by the Trotter step~\cite{ChildsPRX2021Trotter}. For exact overlaps, the pencil recovers these energies exactly when $n_{\rm sub}$ is at least the number of poles of the channel and the full rank is retained. The ground-state phase cancels in the measured overlaps, so unlike QSE-H, the pencil requires no separate estimate of $E_0$ (Appendix~\ref{sm:qseh}).

The weights can be obtained either from the pencil eigenvectors or, once the $\zeta_p$ are fixed, by a least-squares fit of Eq.~\eqref{eq:Sigma_exp}, which is linear in the weights. These methods agree for noiseless, exact data when $n_{\rm sub}$ is at least the number of poles. We use the fit to all measured time steps, described in Appendix~\ref{sm:recon}. The reconstructed Green's function is Eq.~\eqref{eq:Gimp_w} with these poles and weights.

Because the broadening in Eq.~\eqref{eq:Gimp_w} is applied only after reconstruction, we can reduce $\eta$ using the same data, unlike in TEV, at the cost of larger errors in the spectrum (Sec.~\ref{sec:res_grid}, Appendix~\ref{sm:eta}). The time step $\Delta t$ and subspace size $n_{\rm sub}$ set the frequency range and resolution of the reconstruction. Closely spaced poles are especially sensitive to numerical and measurement errors~\cite{Moitra2015}, so we choose both parameters using noiseless simulations compared with the exact solution (Appendices~\ref{sm:time_grid} and~\ref{sm:protocol}).

The pencil does not require the two channels to be measured separately. The combined sequence $g_k\equiv S^{\rm e}_k+\overline{S^{\rm h}_k}$, which is $iG^R_\sigma(t_k)$ for $k\ge0$, is also a sum of exponentials with non-negative weights, and it satisfies $g_{-k}=\overline{g_k}$. The sequence therefore defines a Toeplitz pencil with Hermitian $\mathbf S^{(0)}$, just as a single channel does. Applying the pencil to TEV data returns the poles of both channels at once (Sec.~\ref{sec:res_grid}). The two channels remain distinguishable by the sign of the frequency of each pole, since $\ket{\psi_0}$ is the lowest-energy state over all particle-number sectors. So the addition poles appear at positive and the removal poles at negative frequencies. The trade-off is that poles from both channels must be resolved within the same subspace. For a given $n_{\rm sub}$, fewer poles are resolved than when the channels are treated separately.

\subsection{Post-selection}
\label{sec:parity}

An error that changes $N_\uparrow$ or $N_\downarrow$, or loses an atom, can be detected at readout. Every circuit of the two protocols ends with the readout of the ancilla and of the whole register. The readout gives $N_\uparrow$ and $N_\downarrow$ and reveals a lost atom as an empty tweezer. Since the Trotter step conserves both numbers, the signal lies in known sectors, namely that of $\ket{\psi_0}$ in TEV and those of the two channels in \mbox{QSE-S}. A shot is kept only if no atom is lost and the register lies in one of these sectors. The rejected shots do not contribute to the numerators of the estimators, which are divided by the number of shots without loss, the same for both channels (Appendix~\ref{sm:postsel}).

This symmetry verification~\cite{BonetMonroig2018Symmetry,McArdle2019SymmetryVQE} removes every error whose net effect at readout is a lost atom or a change of $N_\uparrow$ or $N_\downarrow$. Errors that leave the register in an accepted sector pass it and are left to the post-processing. The post-selection costs a factor $1/a$ in shots, with $a$ the accepted fraction of all shots. It is not free of bias, since the rejected shots still carry part of the signal (Appendix~\ref{sm:postsel}).

\subsection{Post-processing}
\label{sec:estimators}

Without noise the evolution is unitary, and the poles $\zeta_p$ of Eq.~\eqref{eq:Sigma_exp} lie on the unit circle. The errors that pass the selection damp the measured sequences, increasingly so at later times, and move the poles inside the circle. The post-processing brings them back, on average.

We call $x_k$ the ideal sequence of each spin, with $x_k=iG^R(t_k)$ in TEV and $x_k=S_k^{\rm e}$, $S_k^{\rm h}$ in \mbox{QSE-S}, and $\tilde x_k$ the post-selected one. We model $\tilde x_k$ as $x_k$ multiplied by a weight $f_0$, already present at $k=0$, and by a damping $r^k$ common to all poles, so that every pole $\zeta_p$ becomes $r\,\zeta_p$. The corrected estimator is
\begin{equation}
\hat x_k=\frac{\tilde x_k}{f_0\,r^k}.
\label{eq:correction}
\end{equation}
Here $f_0$ is the fraction of the signal that survives the preparation and the controlled operations on the impurity qubit.

The factor $r$ is an effective damping per sampling step, chosen from the measured sequences. It models the residual damping from errors that pass the selection, mostly dephasing (Sec.~\ref{sec:noise_classes}). The model assumes that these errors are the same at every time step and do not shift the poles. A shift is not corrected and adds to the error (Appendix~\ref{sm:scope}).

The correction has three stages. After the post-selection (P), the sum-rule normalization (N) fixes the weight, by setting $r=1$ and $f_0={\rm Re}\,\tilde x_0$ in TEV and $f_0={\rm Re}\,(\tilde S_0^{\rm e}+\tilde S_0^{\rm h})$ in \mbox{QSE-S}. The sequence is then normalized at zero lag, $\int d\omega\, A_\sigma(\omega) = 1$, and the two channels keep their relative weight. The reconstruction that follows can still change the zeroth moment slightly (Appendices~\ref{sm:green_sym} and~\ref{sm:recon}).

The envelope correction (E) fixes the modulus of the poles. It also divides by $r^k$, with $r$ a single number for both spins, chosen so that the poles of the corrected sequence lie closest to the unit circle (Appendices~\ref{sm:stages} and~\ref{sm:envelope}). Being common to all poles, $r$ under-corrects those that decay faster. We refer to the estimate after stage E as mitigated.

This $r$ is a regularization motivated by the noise rather than a measured decay rate. A pencil that compresses closely spaced poles into fewer modes returns eigenvalues of modulus below one even for a unitary evolution (Appendix~\ref{sm:scope}). The damping could instead be measured, at each time, on mirror circuits~\cite{Urbanek2021,Rahman2022,Proctor2022Mirror}, with the same gates run half forward and half backward. In these circuits the Trotter error cancels and only the noise remains. The correction would still assume the damping to be common to all poles.

In TEV the pencil serves only to estimate $r$, and the corrected sequence is then transformed by Eq.~\eqref{eq:ft}. In \mbox{QSE-S} the corrected sequence enters the pencil, Eq.~\eqref{eq:qses_pencil}. In every pencil we discard the directions of $\mathbf S^{(0)}$ with eigenvalue below a fraction $\tau=10^{-2}$ of the largest, since along them the statistical errors would be amplified (Appendix~\ref{sm:recon}).

\section{Ground-state preparation}
\label{sec:gsprep}

Both protocols require the preparation of the ground state $\ket{\psi_0}$ of the SIAM in each circuit evaluation. We represent this state accurately as a matrix product state~\cite{Schollwoeck2011DMRG} and convert it into a state-preparation circuit using the classical variational disentanglement method~\cite{Mansuroglu2026CVD,Szoldra2026scalableMPS} (see Appendix~\ref{sm:gsprep}). In this method, a parametrized brickwall circuit $W$ is optimized classically to minimize the bipartite entanglement of $W\ket{\psi_0}$. The inverse circuit then approximately prepares the ground state, $W^\dagger\ket{0}^{\otimes N_q} \approx \ket{\psi_0}$, with $N_q=2(N_b+1)$. This approach, which maps a classically computed matrix product state to a preparation circuit, has also been used for impurity models~\cite{Jamet2023} and more generally to initialize or pre-optimize quantum circuits~\cite{Rudolph2023,Khan2023VTNE,Leimkuhler2025TNQE,Martin2026TNpreopt}. We compile the circuit to the native gates described in Sec.~\ref{sec:hardware} and simulate it with the same noise as the rest of the protocol. This incorporates preparation errors into the benchmark as they would arise on the device (cf. Sec.~\ref{sec:res_lambda}).

The two states $\ket{\psi_0^+}$ and $\ket{\psi_0^-}$ (cf. Sec.~\ref{sec:system}) are prepared and measured separately, and the difference between their results serves as a consistency check. We use the two members of the doublet differently at the two interaction strengths to distinguish preparation errors from protocol errors. At $U=5$, the states are obtained from independent optimizations, so the check probes both preparation and protocol. At $U=1$, $\ket{\psi_0^-}$ is obtained by applying a spin flip to $\ket{\psi_0^+}$, so discrepancies reflect protocol errors alone. For $N_b=6$, the optimization fails to converge in the correct sector, limiting the study to bath sizes $N_b\le5$ (see Appendix~\ref{sm:gsprep}). A preparation circuit built from particle-number-conserving gates could remove this limitation (see Appendix~\ref{sm:gsprep}), which we leave for a future study.

\begin{figure*}[ht]
\centering
\includegraphics[width=\linewidth]{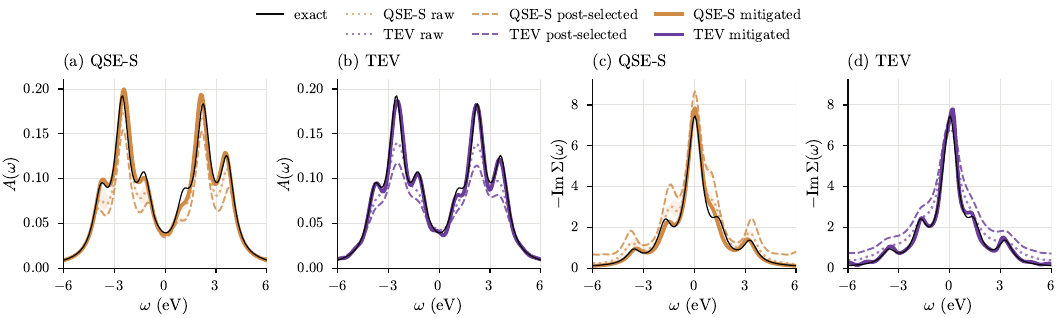}
\caption{Reconstructed spectral functions for (a) \mbox{QSE-S} and (b) TEV, and self-energies for (c) \mbox{QSE-S} and (d) TEV, for the insulating solution ($U=5$) at $N_b=5$, $\eta=0.5$~eV and $\ket{\psi_0^+}$, with $10^7$ shots per reconstruction. Each panel compares the exact solution with the raw, post-selected and mitigated estimates. The latter includes post-selection, sum-rule normalization and envelope correction. Solid lines show the medians over 200 replicas, and shaded bands indicate the 16th--84th percentile range. For TEV without envelope correction, the bands are narrower than the line width.}
\label{fig:spectra}
\end{figure*}

\section{Neutral-atom platform}
\label{sec:hardware}

We consider a processor of ${}^{88}$Sr atoms individually trapped in optical tweezers~\cite{finkelstein2024universal}. Each atom carries one qubit, encoded in the ${}^1\!S_0$ ground state and the metastable ${}^3\!P_0$ clock state~\cite{santra2005high}. Coherent driving of the clock transition implements global $R_X(\pm\pi/2)$ pulses, which act on all atoms simultaneously, while differential light shifts provide individually addressed $R_Z(\theta)$ rotations. Entangling controlled-$Z$ ($CZ$) gates use single-photon excitation from ${}^3\!P_0$ to a Rydberg state, where van der Waals interactions suppress the simultaneous excitation of two nearby atoms~\cite{Jaksch2000FastGates,lukin2001dipole,levine2019parallel}. For the circuits considered here, the atoms remain at fixed positions and all two-qubit gates act between neighboring atoms. Arbitrary single-qubit operations are compiled from local $R_Z$ rotations and global clock pulses, with two global pulses per layer of single-qubit gates applied in parallel (Appendix~\ref{sm:noise}). This compilation makes the global pulses part of the cost and noise of each layer, including operations targeting only a subset of the register.

\subsection{Physical noise mechanisms and error model}
\label{sec:hardware_noise}

During the global $R_X(\pm\pi/2)$ clock pulses, photon recoil couples the qubit dynamics to atomic motion, while laser frequency fluctuations introduce fluctuations of the detuning. The Rydberg gates are also affected by these processes and, additionally, by the finite Rydberg-state lifetime. Together these mechanisms produce population errors, dephasing and population/atom loss. We consider a calibrated processor, with systematic over- and under-rotations assumed negligible, and treat local $R_Z$ rotations as ideal, since their errors can be kept below $10^{-4}$ (Appendix~\ref{sm:noise}).

Each ideal clock pulse or $CZ$ gate is followed by a gate-dependent error channel,
\begin{equation}
\mathcal E_g(\rho)=\sum_m K_m\rho K_m^\dagger.
\label{eq:hardware_channel}
\end{equation}
Separate Kraus-operator sets describe the errors of the global $R_X(\pm\pi/2)$ pulses and the $CZ$ gates. The channel for the $R_X(\pm\pi/2)$ gate preserves trace, while the $CZ$ channel is not trace preserving, with the missing trace representing detectable atom loss.

To test robustness against changes in noise strength, we scale the error models of both gate types by a common factor $\lambda$. In the chosen Kraus representation, $K_0$ is the dominant positive operator, close to the identity. We rescale the remaining operators and adjust $K_0$ accordingly:
\begin{align}
K_m(\lambda)&=\sqrt{\lambda}\,K_m,\qquad m\ge1,\nonumber\\
K_0(\lambda)&=\sqrt{\mathds{1}-\lambda\big(\mathds{1}-K_0^\dagger K_0\big)}.
\label{eq:lambda} 
\end{align}
This scales the weights of the incoherent error processes and atom loss linearly with $\lambda$. The original model is recovered at $\lambda=1$, while $\lambda=0$ gives ideal gates. We restrict $\lambda$ to values for which the square-root argument remains positive semidefinite (Appendix~\ref{sm:lambda}).

At the baseline noise strength $\lambda=1$, the average gate infidelities are considered to be $3.85\times10^{-4}$ per $R_X(\pm\pi/2)$ gate and $1.20\times10^{-3}$ per $CZ$, with an average loss probability of $7.5\times10^{-4}$ (Table~\ref{tab:sm_channels}). 
These values define an optimistic baseline, consistent in order of magnitude with error levels explored in theoretical studies of neutral-atom processors~\cite{Tsai2025}. We perform simulations at $\lambda\in\{0.5,1,2,3,4,6\}$, with the gate infidelities and loss probability increasing linearly with $\lambda$ (Sec.~\ref{sec:res_lambda}). 
This sweep extends the benchmark to experimentally reported error scales. At $\lambda=3$ and 4, the $CZ$ infidelities are $3.6\times10^{-3}$ and $4.8\times10^{-3}$, respectively, comparable to reported entangling-gate errors~\cite{finkelstein2024universal,Evered2023}. At $\lambda=6$ the clock-pulse infidelity is $2.3\times10^{-3}$, close to the reported value of $2.2\times10^{-3}$ for a $\pi/2$ pulse on the ${}^{88}$Sr clock qubit~\cite{finkelstein2024universal}.

\subsection{Noise classification and mitigation}
\label{sec:noise_classes}

The effect of an error on the protocols depends on whether it can be detected at readout. We distinguish three components of the noise: atom loss, bit flips and dephasing (Appendix~\ref{sm:noise}). Atom loss occurs in the $CZ$ gates, while bit-flip components arise from the global clock pulses. Both gate types suffer from dephasing. In the computational basis, bit flips change the occupations of the encoded fermionic orbitals, whereas dephasing changes coherences without directly changing these occupations.

Post-selection retains only shots without loss and in the particle-number sectors expected for the protocol (Sec.~\ref{sec:parity}). Since errors propagate through the compiled gates, their detection depends on their net effect at readout: a bit flip need not leave the register outside an accepted sector, and compensating flips can escape detection. Bit flips on the ancilla are also invisible to the particle-number check. Dephasing within an accepted sector likewise passes the selection, leaving residual errors in the measured correlators.

The errors that survive post-selection introduce damping as the evolution circuits grow deeper. 
The post-processing of Sec.~\ref{sec:estimators}, Eq.~\eqref{eq:correction}, addresses these effects.

Readout errors are treated separately from the simulated gate noise. Misreads on the register can cause both false rejection and false acceptance during post-selection, increasing the shot cost, introducing residual bias, and reducing the measured signal. An offset arises when the probabilities of misreading $0$ as $1$ and $1$ as $0$ on the ancilla differ. To remove the offset, we swap $0$ and $1$ on the ancilla before its measurement in half the shots and undo this swap in the recorded outcomes. Normalization corrects the remaining overall reduction of the signal. The readout model and additional shot cost are discussed in Appendix~\ref{sm:readout}.

\section{Results}
\label{sec:results}

We now compare how accurately the two impurity solvers reconstruct the spectral function and the self-energy under gate noise and finite sampling, and at which cost in shots and $CZ$ gates. Unless stated otherwise, we compare the TEV and \mbox{QSE-S} protocols for the insulating solution with Coulomb interaction $U=5$, broadening $\eta=0.5$~eV, bath size $N_b=5$ and initial state $\ket{\psi_0^+}$. The metallic solution with $U=1$ is considered only for $N_b=4$. The working points are $\Delta t=0.3$ and $n_{\rm sub}=10$ for \mbox{QSE-S}, $\delta t=0.3$ and $T=6$ for TEV, each time step being a single Trotter step. They were chosen based on noiseless simulations, in a range where the results depend only weakly on them (Appendix~\ref{sm:protocol}).

The budget $N_{\rm shots}$ counts all circuit executions of a reconstruction, the discarded ones included, and is allocated uniformly over the circuits. A Neyman allocation~\cite{Neyman1934,Wecker2015,Rubin2018}, proportional to the sensitivity of the uncorrected spectrum to each time, was tested in TEV, and in \mbox{QSE-S} without the correction. However, it does not commute with the envelope correction, which divides the overlap at step $k$ by $r^k$ and thus changes these sensitivities, while $r$ is estimated from the late times that the allocation depletes. Allocation and correction should rather be determined iteratively, which we leave for future work (Appendix~\ref{sm:alloc}).

Each budget is repeated with 200 independent multinomial samples of the simulated outcome probabilities, of which the figures show the median and the 16--84\% range (Appendix~\ref{sm:metrics}). The limit of infinitely many shots, obtained from the exact outcome probabilities, gives the asymptotic error of the reconstruction. Since $r$ is estimated from the data, this limit is a trend rather than a strict bound, and the median at finite budget can lie below it. The budgets do not include readout errors; their effect on the shot cost is discussed in Appendix~\ref{sm:readout}.

\subsection{Spectra and post-processing}
\label{sec:res_noisy}

Figure~\ref{fig:spectra} compares the spectral function (a, b) and the self-energy (c, d) of \mbox{QSE-S} and TEV with the exact solution for the largest bath, $N_b=5$, at $10^7$ shots, at three levels of processing: the raw estimate from all shots, the post-selected estimate and the mitigated one. Already without correction both protocols place correctly the lower and upper Hubbard bands, the peaks of electron removal and addition split by about $U$ across the Mott gap, but with too little weight, and the self-energy is wrong where $G$ is small, since $\delta\Sigma\simeq\delta G/G^2$ by Eq.~\eqref{eq:dyson}. Post-selection alone lowers the weight further, since the rejected shots still carry part of the signal (Appendix~\ref{sm:postsel}). The normalization and the envelope correction, with $r$ chosen so that the poles of the corrected sequence lie closest to the unit circle (Sec.~\ref{sec:estimators}), restore it: the spectral function then follows the exact one, and the self-energy deviates only where $|G|$ is small.

\begin{figure*}[tb]
\centering
\includegraphics[width=\linewidth]{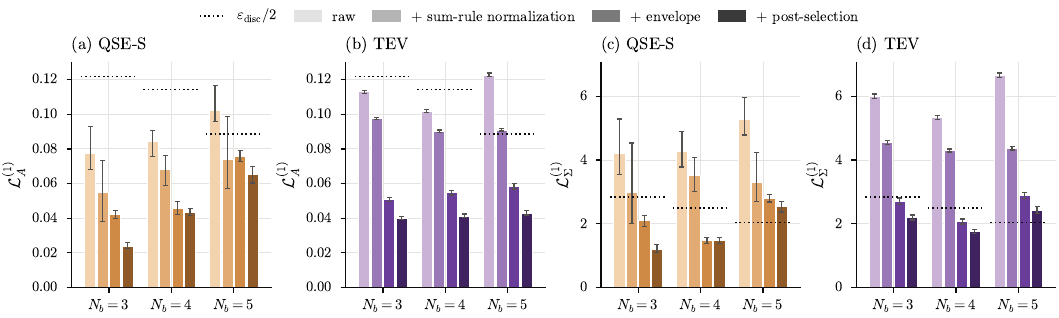}
\caption{Reconstruction errors after each post-processing stage for the insulating case ($U=5$) at $\eta=0.5$~eV and $\ket{\psi_0^+}$, with $10^7$ shots per reconstruction: spectral function error $\mathcal L^{(1)}_A$ for (a) \mbox{QSE-S} and (b) TEV, and self-energy error $\mathcal L^{(1)}_\Sigma$ for (c) \mbox{QSE-S} and (d) TEV. The first three bars show the post-processing stages applied to the full shot ensemble, while the last corresponds to the full protocol, with normalization and envelope correction recomputed from the post-selected shots (Sec.~\ref{sec:res_noisy}). Bars indicate the medians over 200 replicas, and whiskers denote the 16th--84th percentile range. Dotted segments indicate half the bath-discretization error, $\varepsilon_{\rm disc}/2$, as a reference.}
\label{fig:stages}
\end{figure*}

Figure~\ref{fig:stages} separates the contributions of the stages, giving the error of the spectral function (a, b) and of the self-energy (c, d) of both protocols after each stage at $N_b=3$, 4 and 5. Since post-selection alone removes spectral weight, the stages are shown in a different order from the protocol. Normalization and envelope correction are first applied to all shots, so that each is judged on a spectrum with the correct weight. Post-selection is added last, with both recomputed on the accepted shots. The errors in the order of the protocol are given in Table~\ref{tab:sm_stages_order}. With all three stages the spectral function lies below $\varepsilon_{\rm disc}/2$ at every bath size, and the self-energy only up to $N_b=4$: at $N_b=5$ its noiseless error alone exceeds three quarters of $\varepsilon_{\rm disc}/2$ (Appendix~\ref{sm:sigma}).

\subsection{Sources of error}
\label{sec:res_lambda}

At the noise level of the model, the error that remains after the corrections is not set by the gates. Removing one ingredient at a time, for infinitely many shots, shows that, at $N_b=4$ and 5, the Trotter step accounts for most of the noiseless error of \mbox{QSE-S}, whereas in TEV it contributes as much as the finite window or less. For both protocols, the error introduced by device noise is smaller than the error already present in the noiseless case (Appendix~\ref{sm:floor}). In \mbox{QSE-S} part of this error comes from the prepared state, which is not stationary under the Trotter propagator: replacing it by a stationary state lowers the noiseless error at $N_b=5$ by about a third (Appendix~\ref{sm:stationarity}). The two protocols differ accordingly in their dependence on the bath: from $N_b=3$ to 5 the error of TEV, set by its window and its Trotter step, hardly changes, whereas that of \mbox{QSE-S} nearly triples.

\begin{figure}[tb]
\centering
\includegraphics[width=\columnwidth]{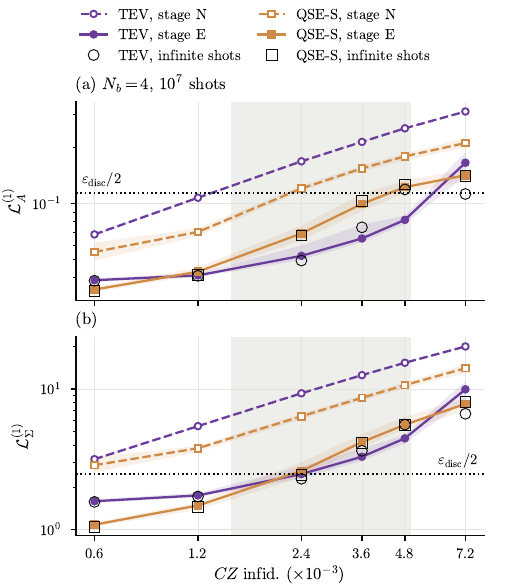}
\caption{(a) $\mathcal L^{(1)}_A$ and (b) $\mathcal L^{(1)}_\Sigma$ after stage N (open symbols, dashed) and stage E (filled symbols, solid) against the average $CZ$ infidelity $1.2\times10^{-3}\lambda$, with $\lambda$ the noise strength of Eq.~\eqref{eq:lambda}, for the insulating solution ($U=5$) at $N_b=4$, $\eta=0.5$~eV and $\ket{\psi_0^+}$, with $10^7$ shots. Lines are medians over 200 replicas, bands the 16--84\% range, black symbols the limit of infinitely many shots after stage E. The gray band marks the reported $CZ$ infidelities, dotted lines $\varepsilon_{\rm disc}/2$.}
\label{fig:lambda}
\end{figure}

The noise becomes relevant as its strength is increased. Figure~\ref{fig:lambda} shows the error of the spectral function (a) and of the self-energy (b) at $N_b=4$ and $10^7$ shots, after stage N and after stage E, as the channels are scaled by $\lambda$ from 0.5 to 6 as in Eq.~\eqref{eq:lambda}, plotted against the corresponding $CZ$ infidelity. The spectral function stays below $\varepsilon_{\rm disc}/2$ up to $\lambda=3$ for \mbox{QSE-S} and $\lambda=4$ for TEV, values at which the $CZ$ infidelity lies within the reported range, the self-energy only up to $\lambda=1$ and $\lambda=2$, respectively (Table~\ref{tab:sm_robust}). The damping is caused mostly by the global pulses (Appendix~\ref{sm:sources}), which reach the infidelity reported for a $\pi/2$ pulse on the ${}^{88}$Sr clock qubit~\cite{finkelstein2024universal} only at $\lambda\simeq6$, where both protocols exceed $\varepsilon_{\rm disc}/2$.

\subsection{Window, reconstruction and broadening}
\label{sec:res_grid}

The two protocols reach their resolution in different ways. The window of \mbox{QSE-S}, $n_{\rm sub}\Delta t=3$~eV$^{-1}$, is half that of TEV, and its Rayleigh limit, $2\pi/(n_{\rm sub}\Delta t)\simeq2$~eV, exceeds the spacing of the dominant poles. \mbox{QSE-S} resolves them because the pencil of Sec.~\ref{sec:qse} is not bound by this limit, which makes its circuits shallower but its error sensitive to $n_{\rm sub}$ (Appendix~\ref{sm:nsub}). The closest pairs of poles, about 0.05~eV apart at $N_b=3$ and 5, are resolved by neither protocol.

Since both protocols reconstruct the same Green's function, we apply both reconstruction methods to each measured time series (Appendix~\ref{sm:grid}, Table~\ref{tab:sm_grid}). The Fourier transform performs poorly over the shorter window, consistent with its resolution scaling as $1/T$, whereas the matrix pencil on the longer window gives the most accurate reconstruction and brings the self-energy at $N_b=5$ below $\varepsilon_{\rm disc}/2$, at the measurement cost of TEV (Sec.~\ref{sec:res_resources}). For the pencil at $10^7$ shots, truncating the same series from $T=6$ to $T=3$ raises the median $\mathcal L^{(1)}_\Sigma$ from 1.55 to 2.84~eV$^2$ when $r$ is re-estimated, and to 2.20~eV$^2$ when $r$ is held at its full-window value. The window thus affects both the reconstruction at fixed $r$ and the estimate of $r$ itself.

\begin{figure}[tb]
\centering
\includegraphics[width=\columnwidth]{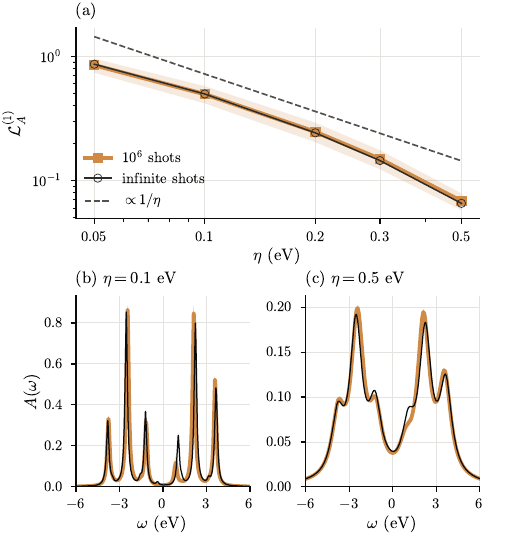}
\caption{\mbox{QSE-S} for the insulating solution ($U=5$) at $N_b=5$ and $\ket{\psi_0^+}$, against the broadening, with full post-processing; poles and weights are reconstructed once and broadened afterwards. (a) $\mathcal L^{(1)}_A$ for infinitely many shots (circles) and for $10^6$ shots (squares, median and 16--84\% band); dashed line $\propto1/\eta$. (b, c) Spectral function at $\eta=0.1$ and $0.5$~eV: exact (black) and \mbox{QSE-S} with $10^6$ shots (orange). The frequency grid has spacing $\eta/2\pi$ at every $\eta$.}
\label{fig:eta}
\end{figure}

A frequency-domain reconstruction also separates the resolution from the measurement: in \mbox{QSE-S} the broadening enters only after the reconstruction, so that a single data set yields the spectrum at every $\eta$. Figure~\ref{fig:eta} shows, for \mbox{QSE-S} at $N_b=5$ with full post-processing, the error of the spectral function as $\eta$ is lowered from 0.5 to 0.05~eV (a), and the reconstructed and exact spectra at $\eta=0.1$ and 0.5~eV (b, c). As $\eta$ is reduced, $\mathcal L^{(1)}_A$ scales as $1/\eta$ below $\eta\simeq0.2$~eV, and more steeply above, where neighboring Lorentzians overlap. With $10^6$ shots it coincides with its value for infinitely many shots, so that the error is set by the positions and weights of the reconstructed poles, displaced mostly by the Trotter step already without noise (Appendix~\ref{sm:eta_res}), rather than by the statistics. TEV does not have this freedom: at $\eta=0.1$~eV it would need a window $T\simeq3/\eta$, about a hundred Trotter steps per circuit.

\subsection{Cost in shots and gates}
\label{sec:res_resources}

\begin{figure}[tb]
\centering
\includegraphics[width=\columnwidth]{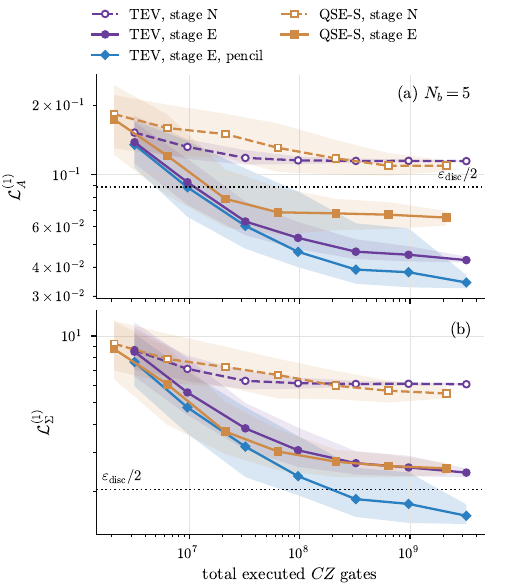}
\caption{(a) $\mathcal L^{(1)}_A$ and (b) $\mathcal L^{(1)}_\Sigma$ for the insulating solution ($U=5$) at $N_b=5$, $\eta=0.5$~eV and $\ket{\psi_0^+}$, against the total number of executed $CZ$ gates $C_{CZ}$, Eq.~\eqref{eq:cost}, for $10^4$ to $10^7$ shots per reconstruction. TEV and \mbox{QSE-S} after stage N (post-selection and normalization) and stage E (with the envelope correction); blue: TEV after stage E with the matrix pencil in place of the Fourier transform. Medians over 200 replicas, bands 16--84\%; dotted, $\varepsilon_{\rm disc}/2$.}
\label{fig:budget}
\end{figure}

What matters on a device is the cost at which a given accuracy is reached. We measure it by the number of shots and by the total number of executed $CZ$ gates,
\begin{align}
\label{eq:cost}
C_{CZ}=\sum_cN_c\,n_{CZ,c},
\end{align}
with $N_c$ the shots of circuit $c$ and $n_{CZ,c}$ its $CZ$ gates (Table~\ref{tab:sm_resources}). Figure~\ref{fig:budget} plots the error of the spectral function (a) and of the self-energy (b) at $N_b=5$ against $C_{CZ}$, each curve running over budgets from $10^4$ to $10^7$ shots, for both protocols after stage N and after stage E, and for the matrix pencil applied to the TEV data (blue).

Without the envelope correction both protocols saturate above $\varepsilon_{\rm disc}/2$: the residual damping is a bias, which no number of shots removes. With it the median of $\mathcal L^{(1)}_A$ falls below $\varepsilon_{\rm disc}/2$ with fewer than $10^5$ shots for both protocols. TEV needs about half as many shots as \mbox{QSE-S} and also fewer $CZ$ gates: the circuits of \mbox{QSE-S} are shallower, but not enough to compensate for its larger number of shots. At larger budgets \mbox{QSE-S} saturates at a higher error, set by its Trotter step and by the non-stationarity of the prepared state (Sec.~\ref{sec:res_lambda}), and the self-energy remains above $\varepsilon_{\rm disc}/2$ for both protocols at every budget, though not with the pencil on the TEV data (Sec.~\ref{sec:res_grid}).

The noise-induced part of the \mbox{QSE-S} residual is understood. The envelope correction assumes a single decay rate, whereas the moduli of the dominant poles differ (Appendix~\ref{sm:envelope}). The Toeplitz pencil, exact only for poles on the unit circle, then returns biased phases that no common $r$ can remove. In TEV the corrected sequence enters only the Fourier transform, which is linear in the data, so that the same mismatch only changes the line widths slightly. The bias lies in the estimator rather than in the data, and a Hankel matrix pencil~\cite{Hua1990}, which admits a modulus per mode, could in principle remove it.

\subsection{Self-energy}
\label{sec:res_limits}

The self-energy is the quantity that the self-consistency consumes, and the hardest to reconstruct, since Dyson's equation amplifies the errors of $G$ where $|G|$ is small. In the metallic solution, $U=1$ at $N_b=4$, the envelope correction degrades the reconstruction already without noise. The pencil compresses the closely spaced poles of the metallic spectrum into few modes of modulus below one, which the correction takes for damping, so that it inflates the late lags (Appendices~\ref{sm:scope} and~\ref{sm:u1}). With noise, the error of both protocols remains above $\varepsilon_{\rm disc}/2$ at every budget. To avoid subtracting inverse Green's functions in Dyson's equation, we use the alternative estimator $\Sigma=U\bar F/\bar G$~\cite{Bulla1998}, where $iF_\sigma(t)=\Theta(t)\,\langle\{c_\sigma(t)n_{\bar\sigma}(t),c_\sigma^\dagger\}\rangle$ is defined as $G^R_\sigma$ in Eq.~\eqref{eq:retGF} with $c_\sigma$ replaced by $c_\sigma n_{\bar\sigma}$, and $\bar F$ is its spin average (Appendix~\ref{sm:ufg}). Since $F_\sigma$ is obtained from the same bitstrings as $G$, weighted by the occupation of the other impurity qubit, it requires no further circuits. At $N_b=4$ it lowers the error on the self-energy of both protocols, and in the metallic solution it removes most of that of TEV. At $N_b=3$ it does not improve \mbox{QSE-S} (Table~\ref{tab:sm_ufg}).

On the Matsubara axis, on which the bath is fitted~\cite{Caffarel1994ED,Koch2008}, the error of both protocols on the self-energy exceeds the discretization error at every bath size, increasingly with $N_b$. \mbox{QSE-S} is two to three and a half times more accurate than TEV, whose window is too short for the lowest Matsubara frequency (Appendix~\ref{sm:matsubara}, Table~\ref{tab:sm_matsubara}).

\section{Conclusions}
\label{sec:conclusions}

In this work we have analyzed two impurity solvers, TEV and \mbox{QSE-S}, using circuits compiled for a neutral-atom processor and simulated under a gate-level noise model that includes atom loss, with finite sampling as a second source of noise.
The solvers were used to obtain the spectral function $A(\omega)$ and the self-energy $\Sigma(\omega)$.
We compared the solver error for each quantity with half the corresponding bath-discretization error, which we call the reference.
As a test case, we applied the methods to an impurity Hamiltonian derived from a classically converged DMFT calculation of La$_{2}$CuO$_{4}$.
One impurity orbital coupled to up to 5 bath sites was studied in two regimes, one insulating at $U=5$~eV and one metallic at $U=1$~eV.
We analyzed the effects of finite sampling and noise, and applied three post-processing steps: post-selection on the particle number, sum-rule normalization, and envelope correction.

For the insulating model, both solvers reconstruct the spectral function at $\eta=0.5$~eV with a median error below the reference after the three post-processing steps, at five bath sites with fewer than $10^5$ shots.
This requires the envelope correction: without it, the residual damping is a bias that no number of shots removes.
With it, at four bath sites and $10^7$ shots, the spectral error stays below the reference up to gate errors three (\mbox{QSE-S}) and four (TEV) times larger than in the noise model.
At the noise level of the model, the accuracy is thus limited mainly by the time window, the Trotter step and the reconstruction method, and less by the gate noise.

At five bath sites, TEV falls below the reference with about half as many shots as \mbox{QSE-S} and with fewer executed $CZ$ gates.
Nonetheless, \mbox{QSE-S} uses shallower circuits and yields spectra at any broadening from the same data, at the cost of a spectral error that scales as $1/\eta$ below $\eta\simeq0.2$~eV, and its Matsubara self-energy error is one-third to one-half of TEV's.
Its error, however, grows with the bath size at fixed time step and subspace size, whereas that of TEV, set by the observation window and the Trotter step, stays almost constant.
The most accurate reconstruction combines the two approaches: it applies the matrix pencil method to the longer time series measured for TEV, and brings the self-energy error below its reference at five bath sites without additional quantum measurements.
Truncated to the window of \mbox{QSE-S}, these data give a larger error even with the damping factor $r$ held fixed, whereas at equal window the data of the two protocols give comparable errors.
The information therefore lies in the observation window rather than in the circuit that measures it, and among the methods tested the matrix pencil extracts it best.

The metallic test case at $U=1$ exposes two difficulties.
The first affects any reconstruction from a finite time window: closely spaced poles cannot be resolved.
The second is specific to the envelope correction.
Even for noiseless, unitary evolution, the pencil merges closely spaced poles into fewer modes that appear damped.
The envelope correction mistakes this apparent decay for noise-induced damping and divides it out, which amplifies the reconstruction error instead of reducing it.

The self-energy remains the more demanding observable, since the inversion required in the Dyson equation amplifies the errors of $G$ where $|G|$ is small.
On the Matsubara grid used to fit the bath, the errors of both protocols exceed the reference at every bath size tested.
Accurate broadened spectra therefore establish only part of what an impurity solver must deliver.

Our results suggest several improvements to circuits and measurements.
First, the damping could be measured on mirror circuits, in which the gate sequence is applied forward and then reversed, so that any decay of the signal comes from noise, instead of being estimated from the data.
Second, the shot allocation should be determined iteratively together with the envelope correction, with which it does not commute.
Third, the evolution, sampling and reconstruction parameters should be optimized for the self-energy error rather than the spectral one.
Finally, randomized measurements and classical shadows~\cite{Huang2020Shadows,Zhao2021FermionicShadows,Naldesi2023FermionicCorrelations,Elben2023Toolbox} could reduce the measurement cost when many correlators are required, provided that the savings in shots outweigh the additional circuit depth.

On the hardware side, among the processes included in the model, the global single-qubit pulses contribute most to the damping of the signal.
The margin in gate errors found at four bath sites, a factor three to four for the spectral function, reduces to at most two for the self-energy.
Larger baths require deeper circuits, which may narrow this margin.
We will study this regime with a compilation that conserves the particle number, which would also give access to $N_b\ge6$, and with more efficient emulators.
In the longer term, a relevant milestone is the megaquop regime~\cite{Preskill2025Megaquop}, in which quantum processors are capable of executing on the order of $10^6$ reliable logical operations per circuit.
This would relax the limit on circuit depth, and with it the limits on evolution time and the bath size.
Such hardware could enable the study of impurity models beyond the single-orbital case considered here and raises the question of whether the solvers and post-processing strategies investigated so far remain beneficial at substantially lower error rates.

Larger interacting impurities remain computationally challenging for classical methods, even though efficient classical algorithms exist for certain equilibrium properties at a fixed number of impurity orbitals~\cite{Arunachalam2026,Jiang2026}.
The models studied here can still be solved classically, and how the quantum protocols scale with the size of the impurity remains to be established.
Extending the solvers to larger impurity models and to thermal states, and assessing their performance within the DMFT self-consistency loop, are therefore the natural next steps.
Ultimately, reliable and efficient quantum impurity solvers could extend the capabilities of DMFT, opening new opportunities for understanding and designing strongly correlated materials.

\section{Data availability statement}
All parameters that enter the results are given in the appendices and their tables. The exact outcome probabilities of every circuit are computed once and all budgets and replicas are drawn from them with fixed seeds (Appendix~\ref{sm:simulation}). The data that support the findings of this study are available upon reasonable request from the authors.

\begin{acknowledgments}
\label{sec:acknowledgement}
The PlanQC team thanks Sebastian W\"uster, Rick van Bijnen and Isabella Fritsche for fruitful discussions on noise models and hardware platforms, and Lukas Sieberer and Michael Kaicher for helpful discussions on fermionic systems.
This project was made possible by the DLR Quantum Computing Initiative and the Federal Ministry for Research, Technology and Space; \url{qci.dlr.de/projects/quanticom}.
The authors gratefully acknowledge the computational and data resources provided through the joint high-performance data analytics (HPDA) project “terrabyte” of the German Aerospace Center (DLR) and the Leibniz Supercomputing Center (LRZ).
\end{acknowledgments}

\newpage

\bibliographystyle{apsrev4-2} 
\bibliography{biblio}
\clearpage

\appendix
\setcounter{table}{0}
\renewcommand{\thetable}{\thesection\arabic{table}}
\makeatletter\@addtoreset{table}{section}\makeatother

\section*{Supplementary Material}
\let\addcontentsline\SMaddcontentsline
\tableofcontents
\setlength{\tabcolsep}{6pt}
\renewcommand{\arraystretch}{1.15}

\section{Impurity model}
\label{sm:model}

\subsection{Material}
La$_2$CuO$_4$ is an antiferromagnetic charge-transfer insulator with an optical gap of about 2~eV~\cite{Imada1998MetalInsulator,Uchida1991,ZSA1985}, whereas non-magnetic density functional theory gives a metal~\cite{Czyzyk1994}. In the single-orbital description of Sec.~\ref{sec:system} the charge-transfer gap appears as the gap between effective Hubbard bands, and $U$ is an effective parameter of the antibonding band~\cite{deMedici2009}. With a single orbital and a diagonal hybridization, the continuous-time hybridization-expansion solver (CT-HYB) is free of a sign problem~\cite{Gull2011CTQMC}.

\subsection{DFT+DMFT}
A density functional calculation~\cite{HohenbergKohn1964,KohnSham1965} supplies the band structure, and the states within the energy window of the antibonding band are projected onto a maximally localized Wannier function~\cite{Marzari1997,Souza2001,Marzari2012,Lechermann2006}. A local Coulomb interaction $U$ is added on the correlated orbital, with a double-counting correction for the part of the interaction already contained in the DFT result~\cite{Czyzyk1994,Karolak2010}. The calculation is one-shot: charge density and Wannier Hamiltonian are determined once and held fixed, and only the DMFT cycle~\cite{Georges1996DMFT,Anisimov1997,Lichtenstein1998,Kotliar2006RMP,Held2007} is iterated, with CT-HYB~\cite{Gull2011CTQMC} at $\beta=10$~eV$^{-1}$. Chemical potential and impurity occupation stabilize, the occupation remains close to one, as expected for a half-filled correlated orbital, and both the self-consistency residual $|G_{\rm imp}-G_{\rm loc}|$ and the change of the self-energy between iterations fall below $10^{-3}$. At $U=5$~eV the converged solution is insulating, at $U=1$~eV metallic; the two values are separate DMFT fixed points, with their own baths (Table~\ref{tab:sm_bath}). Throughout, energies are in eV and times in eV$^{-1}$, with $\hbar=1$.

\subsection{Bath discretization}
\begin{figure}[htbp]
\centering
\includegraphics[width=0.90\columnwidth]{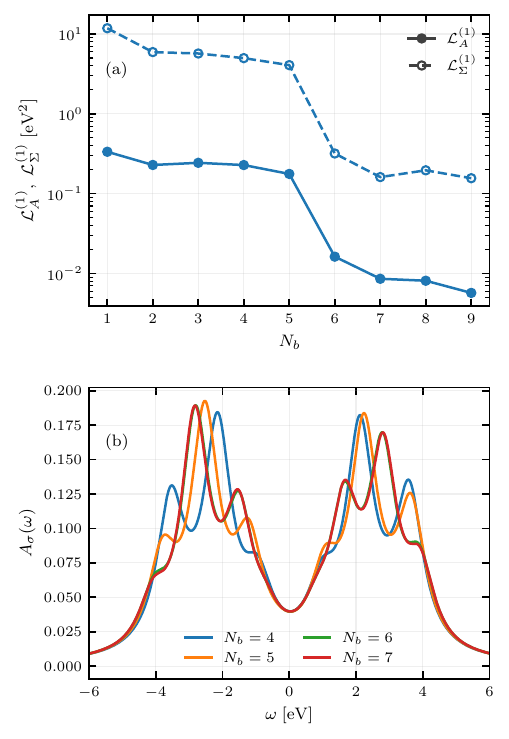}
\caption{Bath discretization. (a) Real-axis discretization error against $N_b=10$ at $\eta=0.5$, $\int|A-A_{10}|\,d\omega$ (full symbols) and $\int|\Sigma-\Sigma_{10}|\,d\omega$ (open symbols) on $|\omega|\le6$~eV, for $U=5$. (b) Zero-temperature impurity spectral functions of the finite-bath model from exact diagonalization, $U=5$, $\eta=0.5$, for several $N_b$.}
\label{fig:sm_bath}
\end{figure}

The hybridization function of the converged solution is approximated by $N_b$ non-interacting bath orbitals with energies $\epsilon_k$ and amplitudes $V_k$, $\Delta^{(N_b)}(i\omega_n)=\sum_{k=1}^{N_b}V_k^2/(i\omega_n-\epsilon_k)$, whose parameters minimize the root-mean-square deviation from the continuous hybridization on the Matsubara grid at $\beta=10$, as in exact-diagonalization solvers~\cite{Caffarel1994ED,MejutoZaera2020}, with the discretization procedure of TRIQS~\cite{TRIQS2015}, for $N_b=1$ to 10; the spin-up and spin-down fits coincide, as they must for a paramagnetic solution (the polarization of App.~\ref{sm:doublet} is that of the zero-temperature eigenstate of the finite-bath model, not of the bath). A small residual on the imaginary axis does not fix the bath poles on the real axis, and we measure the discretization error on the quantities we benchmark: the $L_1$ distance between the zero-temperature spectral functions of the model with $N_b$ sites and of the model with $N_b=10$, at the same broadening $\eta=0.5$, and the corresponding distance of the self-energies (Fig.~\ref{fig:sm_bath} and Table~\ref{tab:sm_disc}); on the Matsubara axis the same comparison is given in App.~\ref{sm:matsubara}. At $U=5$ the real-axis error drops by an order of magnitude between $N_b=5$ and 6, when the fitted bath acquires a pair of levels near $\pm0.8$~eV, the gap-edge poles that the smaller baths lack, and the Hubbard bands settle at their converged positions; at $U=1$ it is four times smaller at $N_b=4$ and decreases slowly with $N_b$. Bath discretizations designed for real-frequency or real-time observables~\cite{Koch2008,deVega2015} may reduce the error at fixed $N_b$.

\begin{table}[t]
\caption{Bath parameters (eV): impurity level $\epsilon_d-\mu$ and ground-state energy $E_0$; star energies $\epsilon_k$ and amplitudes $V_k$; chain energies $\tilde\epsilon_k$ and hoppings $\kappa_{k-1}$, with $\kappa_0$ between the impurity and the first chain site. Fit on the Matsubara axis at $\beta=10$. Impurity occupation of the ground state: $0.9999$ at $U=5$, $0.982$ at $U=1$.}
\label{tab:sm_bath}
\centering
\footnotesize
\setlength{\tabcolsep}{2.5pt}
\begin{tabular}{ccccccccc}
\hline\hline
 & & & & & \multicolumn{2}{c}{star} & \multicolumn{2}{c}{chain} \\
\cline{6-7}\cline{8-9}
$U$ & $N_b$ & $\epsilon_d-\mu$ & $E_0$ & $k$ & $\epsilon_k$ & $V_k$ & $\tilde\epsilon_k$ & $\kappa_{k-1}$ \\
\hline
5 & 3 & $-2.474$ & $-10.223$ & 1 & $-2.818$ & $0.554$ & $-0.117$ & $0.879$ \\
 &  &  &  & 2 & $-0.974$ & $-0.283$ & $-0.398$ & $2.383$ \\
 &  &  &  & 3 & $2.210$ & $0.621$ & $-1.066$ & $0.746$ \\
\hline
5 & 4 & $-2.474$ & $-10.797$ & 1 & $-2.981$ & $0.534$ & $0.082$ & $0.889$ \\
 &  &  &  & 2 & $-1.097$ & $0.322$ & $-0.055$ & $2.642$ \\
 &  &  &  & 3 & $1.112$ & $0.297$ & $-0.127$ & $1.236$ \\
 &  &  &  & 4 & $2.964$ & $0.560$ & $0.098$ & $1.238$ \\
\hline
5 & 5 & $-2.474$ & $-13.383$ & 1 & $-3.468$ & $0.458$ & $0.060$ & $0.890$ \\
 &  &  &  & 2 & $-1.516$ & $0.417$ & $-0.203$ & $2.723$ \\
 &  &  &  & 3 & $-0.388$ & $-0.084$ & $-0.641$ & $1.569$ \\
 &  &  &  & 4 & $1.247$ & $0.334$ & $0.141$ & $1.596$ \\
 &  &  &  & 5 & $3.097$ & $0.539$ & $-0.385$ & $0.269$ \\
\hline
1 & 4 & $-0.419$ & $-4.560$ & 1 & $-1.434$ & $0.467$ & $0.155$ & $0.889$ \\
 &  &  &  & 2 & $-0.311$ & $0.335$ & $-0.114$ & $1.150$ \\
 &  &  &  & 3 & $0.393$ & $0.436$ & $0.109$ & $0.830$ \\
 &  &  &  & 4 & $1.460$ & $0.520$ & $-0.042$ & $0.428$ \\
\hline\hline
\end{tabular}
\end{table}

\begin{table}[t]
\caption{Discretization error $\varepsilon_{\rm disc}$ on the real axis: distance between the exact solutions at $N_b$ and at $N_b=10$, Eq.~\eqref{eq:sm_metrics} with the solution at $N_b=10$ in place of $A_{\rm ED}$, $\Sigma_{\rm ED}$, $\eta=0.5$; $A$ dimensionless, $\Sigma$ in eV$^2$.}
\label{tab:sm_disc}
\centering
\footnotesize
\begin{tabular}{ccccc}
\hline\hline
 & \multicolumn{2}{c}{$U=5$} & \multicolumn{2}{c}{$U=1$} \\
\cline{2-3}\cline{4-5}
$N_b$ & $A$ & $\Sigma$ & $A$ & $\Sigma$ \\
\hline
3 & 0.244 & 5.70 & 0.068 & 0.208 \\
4 & 0.228 & 4.99 & 0.054 & 0.143 \\
5 & 0.177 & 4.08 & 0.037 & 0.117 \\
6 & 0.016 & 0.318 & 0.033 & 0.051 \\
7 & 0.0085 & 0.161 & n.c. & n.c. \\
\hline\hline
\end{tabular}
\end{table}

\subsection{Chain geometry}
\label{sm:chain}
The finite-bath model is the single-impurity Anderson model of Eq.~\eqref{eq:SIAM} of the main text, with $\epsilon_d-\mu$ the impurity level measured from the chemical potential of the converged DMFT solution, which includes the double-counting correction. The unitary transformation of the bath that tridiagonalizes the star, the Lanczos recursion started from the vector $(V_1,\dots,V_{N_b})/\kappa_0$ with $\kappa_0=(\sum_kV_k^2)^{1/2}$~\cite{Wilson1975,Saad2011}, gives the chain geometry
\begin{align}
\Hop={}&\sum_\sigma(\epsilon_d-\mu)\,n_\sigma+U\,n_\uparrow n_\downarrow+\sum_{k=0}^{N_b-1}\sum_\sigma\tilde\epsilon_k\,f_{k\sigma}^\dagger f_{k\sigma}\nonumber\\
&+\sum_\sigma\kappa_0\big(f_{0\sigma}^\dagger c_\sigma+{\rm h.c.}\big)\nonumber\\
&+\sum_{k=0}^{N_b-2}\sum_\sigma\kappa_{k+1}\big(f_{k+1,\sigma}^\dagger f_{k\sigma}+{\rm h.c.}\big),
\label{eq:sm_siam_chain}
\end{align}
in which the impurity is the end of a two-leg ladder, one leg per spin, with nearest-neighbour hopping along each leg and the interaction on the rung at the impurity. The two geometries are unitarily equivalent in the bath, so that ground state, impurity Green's function and self-energy are identical; they differ in the locality of the one-body terms, which decides the cost of the time evolution on qubits. The Hamiltonian conserves $N_\uparrow$ and $N_\downarrow$ separately, is invariant under the exchange of the two spin species and, being real, under time reversal; it is not particle-hole symmetric, the bath levels being asymmetric about the chemical potential and $\epsilon_d-\mu\neq-U/2$ (Table~\ref{tab:sm_bath}).

\subsection{Ground-state doublet}
\label{sm:doublet}
For the odd total particle numbers considered, the ground state is a doublet of total spin $S=\tfrac12$ at every $N_b$, and the ground manifold is twofold degenerate. Its members $\ket{\psi_0^{\pm}}$, eigenstates of total $S_z$ with eigenvalues $\pm\tfrac12$, are strongly spin polarized on the impurity. At $N_b=4$ and $U=5$, $\ket{\psi_0^+}$ has impurity occupations $\langle n_\uparrow\rangle=0.981$ and $\langle n_\downarrow\rangle=0.019$, and $\ket{\psi_0^-}$ the reverse. The spin flip exchanges the two members, so that $G_\uparrow^{(+)}=G_\downarrow^{(-)}$ and $G_\downarrow^{(+)}=G_\uparrow^{(-)}$. The spin-averaged Green's function is the same for both and equals the average over the doublet, i.e. the $T\to0^+$ limit of the thermal Green's function. Each member is prepared and measured separately. At $U=5$, the two preparations are independent, and at $U=1$, $\ket{\psi_0^-}$ is obtained as the spin flip of $\ket{\psi_0^+}$ (App.~\ref{sm:gsprep}).

\subsection{Qubit encoding}
\label{sm:encoding}
The $2(N_b+1)$ spin orbitals are mapped to qubits by the Jordan--Wigner transformation~\cite{JordanWigner1928}, $a_j=\big(\prod_{l<j}Z_l\big)\,\sigma_j^-$ with $\sigma_j^-=(X_j+iY_j)/2$, for an ordering $j$ of the orbitals along a one-dimensional path, where an occupied orbital is described as $\ket1$, so that $n_j=(\mathds{1}-Z_j)/2$.
In a hopping the strings of the two operators cancel on the qubits that precede both, and for $i<j$
\begin{align}
a_i^\dagger a_j=\sigma_i^+\Big(\prod_{i<l<j}Z_l\Big)\sigma_j^-,
\label{eq:sm_jw_hop}
\end{align}
with $\sigma_i^+=(\sigma_i^-)^\dagger$, a term of weight $j-i+1$ that depends on the ordering.
We order the chain as spin-up bath, with site $k$ on qubit $N_b-1-k$ and $k=0$ next to the impurity, spin-up impurity on qubit $N_b$, spin-down impurity on qubit $N_b+1$, spin-down bath with site $k$ on qubit $N_b+2+k$; the ancilla is an additional qubit.
With this ordering each hopping term of Eq.~\eqref{eq:sm_siam_chain} acts on a pair of adjacent qubits, so that the product in Eq.~\eqref{eq:sm_jw_hop} is empty and the Hamiltonian is local,
\begin{align}
\Hop={}&\sum_{j}\frac{\epsilon_j}{2}\big({\mathds{1}}-Z_j\big)+\frac U4\big({\mathds{1}}-Z_{N_b}\big)\big({\mathds{1}}-Z_{N_b+1}\big)\nonumber\\
&+\sum_{\langle j,j'\rangle}\frac{\kappa_{jj'}}{2}\big(X_jX_{j'}+Y_jY_{j'}\big),
\label{eq:sm_h_qubit}
\end{align}
with $\epsilon_j=\epsilon_d-\mu$ for the two impurity qubits and $\epsilon_j=\tilde\epsilon_k$ for the qubit of bath site $k$; the sum runs over the $2N_b$ nearest-neighbour pairs, and no term has weight greater than two.
A second-order Trotter step of this Hamiltonian costs $4N_b+2$ $CZ$ gates after compilation to the native set of App.~\ref{sm:circuits}; in the star geometry the hybridization to site $k$ would carry a string over $k$ qubits and the cost of a step would grow as $N_b^2$.

The impurity operators are $c_\sigma=P_\sigma\,\sigma^-_{j_\sigma}$ with $P_\uparrow=\prod_{l<N_b}Z_l$, the parity of the spin-up bath, and $P_\downarrow=\prod_{l\le N_b}Z_l$, the parity of all spin-up orbitals.
$P_\downarrow=(-1)^{\hat N_\uparrow}$ is a constant on a sector of fixed $N_\uparrow$, whereas $P_\uparrow=(-1)^{\hat N_\uparrow}Z_{N_b}$ is not, since the impurity occupation fluctuates; with $Z_{N_b}\sigma^-_{N_b}=\sigma^-_{N_b}$ one has nevertheless $c_\uparrow=(-1)^{\hat N_\uparrow}\sigma^-_{N_b}$, and both operators are $\sigma^-_{j_\sigma}$ times the parity of a conserved number.
In each channel the two insertions of a correlator therefore carry the signs $(-1)^{N}$ of the same sector, whose product is one: the Pauli operators $X$ and $Y$ of the impurity qubit replace $c_\sigma+c_\sigma^\dagger$ and $i(c_\sigma^\dagger-c_\sigma)$ in every correlator measured here.
Encodings that shorten the strings~\cite{Bravyi2002,Seeley2012,Jiang2020,Verstraete2005,Setia2019,Derby2021} are not needed in the chain, and the post-selection relies on the one-to-one correspondence between qubits and orbitals of the Jordan--Wigner encoding; such encodings would matter for a multi-orbital impurity or an off-diagonal hybridization.

\section{Impurity Green's function}
\label{sm:green}

\subsection{Definitions}
\label{sm:green_def}
The quantity benchmarked is the retarded impurity Green's function of the finite-bath model at zero temperature, Eq.~\eqref{eq:retGF} of the main text, which on the ground state reads
\begin{align}
iG^R_\sigma(t)={}&\Theta(t)\big[\langle\psi_0|c_\sigma e^{-i(\Hop-E_0)t}c_\sigma^\dagger|\psi_0\rangle\nonumber\\
&\qquad+\langle\psi_0|c_\sigma^\dagger e^{i(\Hop-E_0)t}c_\sigma|\psi_0\rangle\big],
\label{eq:sm_gt}
\end{align}
the two terms being the addition and removal channels; its transform at $z=\omega+i\eta$ and its Lehmann representation are Eqs.~\eqref{eq:ret_green_om} and \eqref{eq:Gimp_w} of the main text, a sum of simple poles with non-negative weights, which both protocols reconstruct: TEV by sampling Eq.~\eqref{eq:sm_gt} on a time grid and transforming it (App.~\ref{sm:tev}), QSE-S by extracting the poles and the weights of each channel from the overlaps of time-evolved reference states (App.~\ref{sm:qse}). The spectral function $A_\sigma(\omega)=-{\rm Im}\,G^R_\sigma(\omega)/\pi$ is, at finite $\eta$, the exact spectrum convolved with a Lorentzian of half-width $\eta$. The self-energy follows from Dyson's equation, Eq.~\eqref{eq:dyson}, with $\bar G$ the spin average of Sec.~\ref{sec:dmft} and $G_0$ of the same bath, both terms evaluated at $\omega+i\eta$; the hybridization carries no spin factor, each spin species having its own bath.

The self-consistency works on the Matsubara axis. For a finite bath the pole representation gives, without analytic continuation,
\begin{align}
G_\sigma(i\omega_n)={}&\sum_{p\in{\rm e}}\frac{w_p^{\rm e}}{i\omega_n-(E_p-E_0)}\nonumber\\
&+\sum_{p\in{\rm h}}\frac{w_p^{\rm h}}{i\omega_n+(E_p-E_0)},
\label{eq:sm_matsubara}
\end{align}
and $\Sigma(i\omega_n)$ from Eq.~\eqref{eq:dyson} with $\omega+i\eta\to i\omega_n$; the errors of the solvers on this axis are given in App.~\ref{sm:matsubara}. The benchmark is carried out on the real axis, where the self-energy is more sensitive than the Matsubara one to the positions of the poles and to the structure of the gap, which the low Matsubara frequencies average over.

Two temperatures enter the construction: CT-HYB converges at $\beta=10$~eV$^{-1}$, the benchmark is at $T=0$. The discretization error, a distance between two zero-temperature solutions, does not measure this difference, which matters only when the benchmark is related quantitatively to the original DMFT solution. For the finite-bath model the difference between the thermal Green's function at $\beta=10$ and the zero-temperature one is negligible at $U=5$, $\mathcal L^{(1)}_A\le1.2\times10^{-4}$ and $\mathcal L^{(1)}_\Sigma\le0.011$ at $N_b=4$ and 5, but not at $U=1$, where $\mathcal L^{(1)}_A=0.008$ and $\mathcal L^{(1)}_\Sigma=0.12$, above $\varepsilon_{\rm disc}/2$ for the self-energy.

\subsection{Sum rules}
\label{sm:green_sym}
The spectral function is non-negative and normalized by the anticommutator,
\begin{align}
\int d\omega\,A_\sigma(\omega)={}&\langle\psi_0|\{c_\sigma,c_\sigma^\dagger\}|\psi_0\rangle=1,\nonumber\\
\int d\omega\,\omega\,A_\sigma(\omega)={}&\langle\psi_0|\{[c_\sigma,\Hop],c_\sigma^\dagger\}|\psi_0\rangle\nonumber\\
={}&\epsilon_d-\mu+U\langle n_{\bar\sigma}\rangle,
\label{eq:sm_sumrules}
\end{align}
with $\bar\sigma$ the opposite spin. Both moments refer to the unbroadened spectral measure, the first moment of a Lorentzian not being absolutely convergent, and the first moment follows from $[c_\sigma,\Hop]=(\epsilon_d-\mu)c_\sigma+Un_{\bar\sigma}c_\sigma+\sum_kV_kd_{k\sigma}$. In the pole representation the zeroth moment splits into $\sum_pw_p^{\rm e}=1-\langle n_\sigma\rangle$ and $\sum_pw_p^{\rm h}=\langle n_\sigma\rangle$. The weights are non-negative as squared moduli. Time reversal, with $\Hop$ real, makes the matrix elements themselves real.

\subsection{Choice of the broadening}
\label{sm:eta}
A finite bath has a discrete spectrum, which a reconstruction from a finite time window or a finite subspace resolves only up to a finite resolution, so that spectra are compared at finite $\eta$, a parameter of the comparison rather than of the physics. We take $\eta=0.5$~eV. It resolves the dominant poles, whose smallest spacing among the poles of weight above $10^{-2}$ is 1.16--1.22~eV at $N_b=4$, but not the nearly degenerate pairs that the baths contain at $N_b=3$ and 5, 0.051 and 0.058~eV apart. The two families pay for the resolution differently. TEV must follow the evolution up to $T\simeq3/\eta$ for the truncation of Eq.~\eqref{eq:sm_gt} to be of order $e^{-3}$, so that a smaller $\eta$ costs circuit depth. QSE-S resolves the poles through the pencil and $\eta$ enters only after the reconstruction: for a well separated pole of weight $w$, an error $\delta E\ll\eta$ on its position shifts a Lorentzian of height $w/(\pi\eta)$ and costs, in the spectral distance $\mathcal L^{(1)}_A$ of App.~\ref{sm:metrics},
\begin{align}
\delta \mathcal L^{(1)}_A\simeq{}&|\delta E|\int d\omega\,\Big|\frac{\partial}{\partial\omega}\frac{w\,\eta/\pi}{\omega^2+\eta^2}\Big|\nonumber\\
={}&\frac{2w\,|\delta E|}{\pi\eta},
\label{eq:sm_eta_bound}
\end{align}
whereas an error $\delta w$ on its weight costs $|\delta w|$ independently of $\eta$. At $N_b=5$ the error is dominated by the bias of the poles rather than by their statistical error (Sec.~\ref{sec:res_grid} and App.~\ref{sm:eta_res}). Spectra are evaluated on a frequency grid of spacing $\eta/2\pi$ at every $\eta$, 152 points on $|\omega|\le6$~eV at $\eta=0.5$ and 0.008~eV spacing at $\eta=0.05$.

\section{Time-domain solver}
\label{sm:tev}

\subsection{Circuit}
\label{sm:tev_circuit}

The four correlators $M_{BA}(t_k)$ in Eq.~\eqref{eq:M_re} follow from Eq.~\eqref{eq:sm_gt} using the local representation $c_\sigma=(X+iY)/2$ within the correlators and the identity $\langle\{P_B(t),P_A\}\rangle=2\,{\rm Re}\langle P_B(t)P_A\rangle$ for Hermitian $P_A$ and $P_B$. The time-evolved operator is $P_B(t_k)=\Uop_{\rm ST}^{-mk}P_B\Uop_{\rm ST}^{mk}$, where $mk$ Trotter steps of length $\Delta t_{\rm ST}=\delta t/m$ generate the evolution (App.~\ref{sm:trotter}).

Each correlator is measured using a Hadamard test with a single ancilla~\cite{Somma2002,Roncaglia2003,Jaderberg2020}. A Hadamard gate initializes the ancilla in $(\ket0+\ket1)/\sqrt2$. The state preparation $\mathcal V$ and time evolution $\Uop_{\rm ST}^{mk}$ act unconditionally on the system register. The Pauli operators $P_A$ and $P_B$ act on the impurity qubit before and after the evolution, respectively, conditioned on the ancilla being in $\ket1$.
The joint state is then $(\ket0_{\rm a}\ket{\Phi_0}+\ket1_{\rm a}\ket{\Phi_1})/\sqrt2$, with
\begin{align}
\ket{\Phi_0}={}&\Uop_{\rm ST}^{mk}\mathcal V\ket{0},\qquad\ket{\Phi_1}=P_B\,\Uop_{\rm ST}^{mk}\,P_A\,\mathcal V\ket{0},
\label{eq:sm_tev_branches}
\end{align}
Measuring the ancilla in the $X$ basis, implemented by a final Hadamard gate followed by computational-basis readout, yields $\langle X_{\rm a}\rangle={\rm Re}\langle\Phi_0|\Phi_1\rangle=M_{BA}(t_k)$. Thus, only the Pauli insertions require controlled operations, rather than the time evolution or state preparation.

The first Pauli insertion generates components in the sectors with particle numbers $N_\sigma\pm1$. The second insertion maps these components either back to the initial particle-number sector or to the sectors with $N_\sigma\pm2$. Only the component in the initial sector contributes to the overlap with $\ket{\Phi_0}$. The post-selection described in App.~\ref{sm:postsel} therefore discards components that do not contribute to the signal in the ideal circuit.

\subsection{Time grid and window}
\label{sm:tev_grid}

The sampling interval $\delta t$ and the finite observation window $T=K\delta t$ introduce two sources of reconstruction error. Sampling at $t_k=k\,\delta t$, $k=0,\dots,K$, aliases spectral contributions at $|\omega|>\pi/\delta t$. For $\delta t=0.3$, the exact spectrum of $\Hop$ carries a total weight of less than $3\times10^{-6}$ beyond this frequency range.

The finite observation window truncates the damped signal $g(t)=G^R(t)e^{-\eta t}$ (App.~\ref{sm:filon}), with a residual damping factor of $e^{-\eta T}=5\times10^{-2}$ at $T=6$ and $\eta=0.5$. In the frequency domain, this truncation convolves the spectrum with a kernel of characteristic width $2\pi/T$. Although the total integrated spectral weight is preserved, as fixed by $g(0)$, part of the weight is redistributed into tails extending beyond the frequency range $|\omega|\leq\omega^*=6$~eV used in the error metrics (App.~\ref{sm:metric_defs}). This truncation error is also present in the noiseless simulations, which use the same observation window. A further contribution arises from the Trotter approximation, whose error accumulates with evolution time and leads to shifts of the spectral poles rather than their broadening (App.~\ref{sm:trotter}).

The reconstruction remains sensitive to the length of the observation window. Restricting the data from the same circuits to $t_k\leq4.8$ increases the noiseless $\mathcal L^{(1)}_A$ from 0.038 to 0.060 for $N_b=4$ and from 0.033 to 0.086 for $N_b=5$. The corresponding noisy results differ from the noiseless values by less than 0.01. In contrast to QSE-S (App.~\ref{sm:nsub}), the estimate $\hat r$ of the envelope damping factor $r$ (App.~\ref{sm:envelope}) is insensitive to the window length for $T\geq3.9$, varying by less than 0.01.

\subsection{Transform}
\label{sm:filon}

The retarded Green's function on the real-frequency axis is obtained by Fourier transforming the damped time-domain signal $g(t)=G^R(t)e^{-\eta t}$ over the finite observation window, $G^R(\omega)\simeq\int_0^Tdt\,e^{i\omega t}g(t)$.
We evaluate this integral using Filon quadrature~\cite{Filon1928}.
A not-a-knot cubic spline interpolates the measured values $g(t_k)$, with the polynomial $p_k(t)=\sum_{n=0}^3a_{kn}(t-t_k)^n$ on each interval $[t_k,t_{k+1}]$.
The oscillatory factor is integrated analytically against each polynomial,
\begin{align}
G^R(\omega)\simeq{}&\sum_{k=0}^{K-1}e^{i\omega t_k}\sum_{n=0}^{3}a_{kn} I_n(\omega),\nonumber\\
I_n(\omega)={}&\int_0^{\delta t}ds\,s^n\,e^{i\omega s},
\label{eq:sm_filon}
\end{align}
where $I_0=(e^{i\omega\delta t}-1)/(i\omega)$ and $I_n=\big[\delta t^ne^{i\omega\delta t}-nI_{n-1}\big]/(i\omega)$ for $n\ge1$. We use these expressions for $|\omega|\delta t\ge1$ and evaluate the integrals through their Taylor expansion for smaller arguments to avoid numerical cancellation.

The quadrature error arises solely from the spline interpolation of $g(t)$ and is bounded by a term of order $T\delta t^4\max|g^{(4)}|$, independent of $\omega$. In contrast, conventional quadratures such as the trapezoidal rule sample the full oscillatory integrand. Their error bounds depend on $\omega$, and the resulting transform is artificially periodic with period $2\pi/\delta t$. Filon quadrature avoids this periodicity but does not recover spectral information lost through undersampling. Since the spline interpolation is linear in the sampled data, the transform takes the form of Eq.~\eqref{eq:ft}, $G^R(\omega)\simeq\sum_kc_k(\omega)G^R(t_k)e^{-\eta t_k}$. The weights $c_k(\omega)$ enter the shot allocation described in App.~\ref{sm:alloc}.

\section{Frequency-domain solver}
\label{sm:qse}

\subsection{Subspace expansion with the Hamiltonian}
\label{sm:qseh}

Quantum subspace expansion (QSE)~\cite{McClean2017QSE} approximates the eigenstates in the particle-addition and particle-removal sectors by Ritz vectors within a reduced subspace.
In its real-time formulation~\cite{Stair2020,Klymko2022,CortesGray2022,Jamet2022,Yoshioka2025}, the subspace of each channel is spanned by the time-evolved reference states $\ket{\phi_k}=\Uop^k\ket{\chi}$, $k=0,\dots,n_{\rm sub}-1$.
The reference states are $\ket{\chi_{\rm e}}=c_\sigma^\dagger\ket{\psi_0}$ and $\ket{\chi_{\rm h}}=c_\sigma\ket{\psi_0}$ for the addition and removal channels, respectively.
The propagator $\Uop\propto\Uop_{\rm ST}^{\,m}$ describes evolution over one time step $\Delta t=m\,\Delta t_{\rm ST}$, rephased as in the main text.

For each channel, QSE-H solves the generalized eigenvalue problem $\mathbf H\mathbf c_p=\widetilde E_p\,\mathbf S^{(0)}\mathbf c_p$, with matrix elements $S^{(0)}_{ij}=\langle\phi_i|\phi_j\rangle$ and $H_{ij}=\langle\phi_i|\Hop|\phi_j\rangle$.
For eigenvectors normalized with respect to $\mathbf S^{(0)}$, the spectral weights are $w_p=|\mathbf c_p^\dagger\mathbf S^{(0)}\mathbf e_0|^2$, with $\mathbf e_0=(1,0,\dots,0)^T$.
Unlike QSE-S, the Ritz values $\widetilde E_p$ correspond to total energies rather than excitation energies.
Determining the spectral pole positions therefore requires the ground-state energy $E_0$, obtained either from quantum measurements or from the classical calculation used for state preparation~\cite{Jamet2023}.

In the general case, the matrix elements involve two independently evolved reference states.
Our implementation prepares these states on the two branches of the interferometer using controlled state-preparation circuits, $\mathcal V^{(Q)}\ket0=Q\ket{\psi_0}$~\cite{Yoshioka2025}.
At $N_b=4$, the QSE-H circuits contain an average of 1147 $CZ$ gates, of which 93\% are associated with controlled state preparation, compared with 147 $CZ$ gates for QSE-S.

If $\ket{\psi_0}$ is stationary under $\Uop$ and the propagator commutes with $\Hop$, the matrix elements can instead be expressed in the Heisenberg picture.
They can then be measured using the QSE-S circuits, replacing $P_B$ with $P_BP_g$ for each Pauli string $P_g$ in the decomposition of $\Hop$.
These conditions hold for exact evolution and are satisfied approximately under Trotterized evolution.
This variant avoids controlled state preparation but is not included in the benchmark.

\subsection{Subspace expansion with the propagator}
\label{sm:qses}
QSE-S diagonalizes the projection of the propagator over one step instead of that of $\Hop$, the matrix pencil of Eq.~\eqref{eq:qses_pencil}~\cite{Hua1990,Klymko2022,Shen2023ODMD,Ding2024ESPRIT}, and reads the excitation energies from the phases of $\zeta_p$. Both matrices depend only on $j-i$, so that QSE-S needs a single sequence of $n_{\rm sub}+1$ overlaps per channel, Eq.~\eqref{eq:Sigma_k}, measured in the Heisenberg form by the circuits of App.~\ref{sm:qse_circuit}, with $S_{-k}=\overline{S_k}$; $\mathbf S^{(0)}$ is Hermitian, $\mathbf S^{(1)}$ in general is not. If $\ket{\psi_0}$ is an eigenstate of the implemented step, $\Uop_{\rm ST}^m\ket{\psi_0}=e^{-iE_0'\Delta t}\ket{\psi_0}$, with $E_0'=E_0$ for the exact evolution and the quasienergy of $\ket{\psi_0}$ under $\Hop_{\rm eff}$ for the Trotterized one, the Heisenberg form equals $\langle\chi|\Uop^k|\chi\rangle$ with $\Uop=e^{iE_0'\Delta t}\,\Uop_{\rm ST}^m$, the rephasing of the main text, and
\begin{align}
S_k^{\rm e,h}={}&\sum_{p=1}^{P}\tilde w_p^{\rm e,h}\,\big(\zeta_p^{\rm e,h}\big)^k,\nonumber\\
\zeta_p={}&e^{-i\varepsilon_p\Delta t},
\label{eq:sm_sk_sum}
\end{align}
with $P$ the number of poles of the channel, $\varepsilon_p^{\rm e,h}=E_p^{N\pm1}-E_0'$ the excitation energies of the effective Hamiltonian $\Hop_{\rm eff}$ that generates the step, and $\tilde w_p^{\rm e,h}\ge0$ the weights of $\ket{\chi_{\rm e,h}}$ on its eigenstates, $\sum_p\tilde w_p^{\rm e}+\sum_p\tilde w_p^{\rm h}=1$. The pencil returns these energies as phases, without $E_0$, when $P\le n_{\rm sub}$ and the full rank is retained, and otherwise Ritz values whose moduli can differ from one. The reconstructed Green's function is Eq.~\eqref{eq:Gimp_w} with the poles and weights of App.~\ref{sm:recon}, averaged over the two spins. The broadening enters only here. Stage N of App.~\ref{sm:pp} imposes $S_0^{\rm e}+S_0^{\rm h}=1$ on the data, and the reconstruction can change the final zeroth moment slightly (Table~\ref{tab:sm_env}).

\subsection{Circuit and insertion pairs}
\label{sm:qse_circuit}
As in TEV, the overlaps are measured using a Hadamard test in which state preparation and time evolution act on both branches of the interferometer, and only the Pauli insertions are controlled~\cite{Yoshioka2025}.
The operator $P_A\in\{X,Y\}$ acts on the impurity qubit before the evolution, conditioned on the ancilla being in $\ket1$, whereas $P_B\in\{X,Y\}$ acts after the evolution, conditioned on $\ket0$.
Before the final ancilla basis rotation, the joint state is $(\ket0_{\rm a}\ket{\Phi_a}+\ket1_{\rm a}\ket{\Phi_b})/\sqrt2$, with
\begin{align}
\ket{\Phi_a}={}&P_B\,\Uop_{\rm ST}^{mk}\,\mathcal V\ket0,\qquad\ket{\Phi_b}=\Uop_{\rm ST}^{mk}\,P_A\,\mathcal V\ket0,\nonumber\\
\langle X_{\rm a}\rangle+i\langle Y_{\rm a}\rangle={}&\langle\psi_0|P_B(t_k)\,P_A|\psi_0\rangle,
\label{eq:sm_qses_branches}
\end{align}
where the real and imaginary parts of the overlap are obtained by measuring the ancilla in the $X$ and $Y$ bases, respectively.

Each Pauli insertion generates a superposition of components in the particle-addition and particle-removal sectors of species $\sigma$.
The two channels are therefore distinguished by the particle number of the system register at readout.
With $N^0_\sigma$ denoting the number of particles of species $\sigma$ in $\ket{\psi_0}$, the measurement outcomes in the sectors $N^0_\sigma+1$ and $N^0_\sigma-1$ contribute to $S^{\rm e}_k$ and $S^{\rm h}_k$, respectively.
Both channels are read from the same histogram and keep their relative weight.

Within each particle-number sector, the insertion pair $(P_B,P_A)$ yields the overlap $C^{\rm e,h}_{BA}S^{\rm e,h}_k$.
For the local representation $c_\sigma=(X+iY)/2$ within the correlators, the coefficients are $C_{XX}=C_{YY}=1$, $C^{\rm e}_{XY}=-C^{\rm e}_{YX}=i$, and $C^{\rm h}_{XY}=-C^{\rm h}_{YX}=-i$.
We remove these phase factors and average the estimates from the four insertion pairs with equal weights,
\begin{align}
\widehat S^{\rm e,h}_k=\frac14\sum_{P_A,P_B\in\{X,Y\}}\overline{C^{\rm e,h}_{BA}}\;\widehat m^{\rm e,h}_{P_BP_A}(t_k),
\label{eq:sm_qses_pairs}
\end{align}
where $\widehat m^{\rm e,h}_{P_BP_A}$ denotes the sector-resolved contribution to the post-selected ancilla expectation value defined in Eq.~\eqref{eq:sm_postsel}.
Each sampled time point requires 16 circuits, corresponding to four insertion pairs, two ancilla measurement bases and two spin components.

\subsection{Time step, resolution and conditioning}
\label{sm:pencil}
\label{sm:time_grid}
For the sequence of Eq.~\eqref{eq:sm_sk_sum} the Toeplitz matrices factorize as $\mathbf S^{(0)}=\mathbf V^\dagger\mathbf W\mathbf V$ and $\mathbf S^{(1)}=\mathbf V^\dagger\mathbf W\mathbf Z\mathbf V$, with $V_{pk}=\zeta_p^k$, $\mathbf W={\rm diag}(\tilde w_p)$ and $\mathbf Z={\rm diag}(\zeta_p)$~\cite{Hua1990,Mandelshtam1997}. The factorization requires $|\zeta_p|=1$: for damped poles the Hermitian completion $S_{-k}=\overline{S_k}$ is not $\sum_p\tilde w_p\zeta_p^{-k}$, the matrices lose the form $\mathbf V^\dagger\mathbf W\mathbf V$, and the eigenvalues of the pencil are no longer the $\zeta_p$ (App.~\ref{sm:envelope}). The rank of $\mathbf S^{(0)}$ cannot exceed $P$, and its eigenvalues are small for poles of small weight or with phases poorly separated over the window. The time step fixes the accessible frequency range: the phases are unambiguous for $\max_p|\varepsilon_p|\Delta t<\pi$, i.e.\ $|\varepsilon_p|<10.5$~eV at $\Delta t=0.3$. The window $n_{\rm sub}\Delta t=3$~eV$^{-1}$ fixes the Rayleigh limit $2\pi/(n_{\rm sub}\Delta t)\simeq2$~eV, larger than the spacing of the dominant poles: the pencil separates them below this limit, a super-resolution whose sensitivity to perturbations of the data grows rapidly as the separation decreases~\cite{Moitra2015}, and the nearly degenerate pairs of App.~\ref{sm:eta} are not resolved. The pencil is reduced by canonical orthogonalization~\cite{Lowdin1950,Lehtola2019}: with $\mathbf S^{(0)}=\mathbf Q\,{\rm diag}(s_a)\,\mathbf Q^\dagger$, the eigenvectors with $s_a>\tau s_{\max}$ are retained,
\begin{align}
\mathbf X={}&\mathbf Q_{\rm keep}\,{\rm diag}(s_a^{-1/2}),\qquad\mathbf X^\dagger\mathbf S^{(0)}\mathbf X={\mathds{1}},\nonumber\\
\mathbf K={}&\mathbf X^\dagger\mathbf S^{(1)}\mathbf X,
\label{eq:sm_canonical}
\end{align}
and the poles are the eigenvalues of $\mathbf K$, a non-Hermitian matrix. A perturbation of $\mathbf S^{(1)}$ enters $\mathbf K$ amplified by at most $1/s_{\min,{\rm keep}}$, up to $10^2$ for $\tau=10^{-2}$, which is what the cut controls~\cite{Epperly2022QSD,Lee2023KrylovSampling,Kirby2024KrylovErrors}; a perturbation of $\mathbf S^{(0)}$ enters also through $\mathbf X$ and can change the retained rank. When the subspace is not invariant $\mathbf K$ is non-normal and its eigenvalues are more sensitive to perturbations than those of a Hermitian problem~\cite{StewartSun1990}.

\subsection{Stationarity}
\label{sm:stationarity}
Eq.~\eqref{eq:sm_sk_sum} assumes that $\ket{\psi_0}$ is an eigenstate of the implemented step. The exact ground state of $\Hop$ is not,
\begin{align}
\big\|\Uop_{\rm ST}^{mk}\ket{\psi_0}-e^{-iE_0t_k}\ket{\psi_0}\big\|\le{}&t_k\,\big\|(\Hop_{\rm eff}-\Hop)\ket{\psi_0}\big\|\nonumber\\
={}&O(t_k\Delta t_{\rm ST}^2),
\label{eq:sm_stationarity_bound}
\end{align}
and the prepared state is not the ground state. With $\sqrt{F_0}\ket{\psi_0}+\sqrt{1-F_0}\ket\xi$, $F_0$ the preparation fidelity, the sequence acquires the term $(1-F_0)S_k[\xi]$ and cross terms of order $\sqrt{1-F_0}$, which contain transitions from excited states of the initial sector: since the ground state is evolved as well, its non-stationary part adds frequencies that do not belong to the Green's function, with coefficients of either sign, so that the sequence is no longer of the form of Eq.~\eqref{eq:sm_sk_sum} and the Toeplitz matrix of the measured sequence is not positive semidefinite. Without noise its smallest eigenvalue at $N_b=4$, over channels, spins and members, is $-3.5\times10^{-3}$ of the largest, against $10^{-10}$ with the exact ground state and the exact evolution, the Trotter error and the preparation contributing comparably. At $N_b=5$, in the dominant channels, it reaches $-1.0\times10^{-2}$ to $-1.5\times10^{-2}$ at $n_{\rm sub}=10$, the level of the cut $\tau$, against $-2\times10^{-3}$ to $-5\times10^{-3}$ at $n_{\rm sub}=8$. The reconstruction keeps non-negative weights (App.~\ref{sm:recon}), a regularization whose bias is part of the noiseless benchmark.

A noiseless control isolates this mechanism. We replace the prepared state by the eigenvector of the Trotter step, in the sector of the ground state, with the largest overlap with $\ket{\psi_0}$, $|\langle\psi_0|\psi_F\rangle|^2=0.9988$, 0.9991 and 0.9963 at $N_b=3$, 4 and 5. This state is stationary under the implemented propagator. For infinitely many shots and after the envelope correction (stage E of App.~\ref{sm:stages}), it lowers $\mathcal L^{(1)}_A$ of QSE-S from 0.046 to 0.031 at $N_b=5$ ($\mathcal L^{(1)}_\Sigma$ from 1.65 to 1.18) and from 0.018 to 0.016 at $N_b=3$, whereas at $N_b=4$ it does not lower it (0.032 and 0.035). The corresponding TEV errors remain essentially unchanged. At $N_b=5$ about half of the gain comes from the estimate of $r$, which reads the dephasing of the non-stationary state as decay ($\hat r=0.991$ with the ground state and the Trotter evolution, 0.998 with the stationary state).

\section{Circuits, state preparation and noise}
\label{sm:circuits}

\subsection{Ground-state preparation by CVD}
\label{sm:gsprep}
The ground state is prepared by a brickwall circuit of two-qubit unitaries obtained from its matrix-product-state (MPS) representation by classical variational disentanglement (CVD)~\cite{Mansuroglu2026CVD}, which minimizes the bipartite von Neumann entropy across the bonds; for related constructions see Refs.~\cite{Szoldra2026scalableMPS,Jaderberg2026MPS}. Each brickwall layer applies a two-qubit gate to the bonds $(1,2),(3,4),\dots$ and then to $(2,3),(4,5),\dots$, so that a layer contains $N_q-1$ gates, with $N_q=2(N_b+1)$, and the circuit $L(N_q-1)$. The layers are built greedily: each gate is applied to the MPS before the next one is optimized. The gate ansatz has nine real parameters, $G(\boldsymbol\theta)=e^{-i(\theta_1 XX+\theta_2 YY+\theta_3 ZZ)}\,\big(e^{-i\boldsymbol\theta_{4:6}\cdot\boldsymbol\sigma}\otimes e^{-i\boldsymbol\theta_{7:9}\cdot\boldsymbol\sigma}\big)$, chosen to minimize the von Neumann entropy $S=-\sum_k p_k\ln p_k$, where $p_k=s_k^2/\sum_l s_l^2$ and $s_k$ are the singular values of the two-site tensor obtained after applying the gate (optimizer settings in Table~\ref{tab:sm_prep}). After $L$ layers the state is truncated to the product state of largest overlap with it, and single-qubit gates $V_i\ket{\phi_i}=\ket{0}$ map it to $\ket{0}^{\otimes N_q}$; with the full disentangler $W=V_{\rm loc}\,W_L\cdots W_1$, the ground state is prepared as $\ket{\psi_0}\approx W^\dagger\ket{0}^{\otimes N_q}$, i.e.\ $\mathcal V=W^\dagger$; the loss in the truncation is contained in the fidelities of Table~\ref{tab:sm_prep}.

The ansatz $G(\boldsymbol\theta)$ does not conserve the particle number, and the prepared state is not projected on the sector of $\ket{\psi_0}$; its weight outside the sector is removed by the post-selection of App.~\ref{sm:postsel}, whereas the weight on excited states of the sector is indistinguishable from the signal and enters as an error on the weights and as additional frequencies (App.~\ref{sm:stationarity}). The circuit is compiled to the native gates and simulated with the same noise as the rest of the protocol. To separate preparation errors from protocol errors, we use the two doublet members differently at the two interaction strengths. At $U=5$, the two members of the doublet are prepared by independent optimizations, so that their difference tests the preparation as well. At $U=1$, $\ket{\psi_0^-}$ is obtained from $\ket{\psi_0^+}$ by exchanging the spin-up and spin-down halves of the register, and the difference tests only the protocol. At $N_b=6$ the optimization does not converge in the correct particle-number sector. Together with the cost of the noisy simulation (App.~\ref{sm:simulation}), this sets $N_b=5$ as the largest bath size studied. The drift of the particle number could be avoided by a number-conserving ansatz, which we did not implement here.

\begin{table}[t]
\caption{Ground-state preparation by CVD: brickwall layers $L$, sector, fidelity with the exact ground state, $CZ$ gates of the preparation after native compilation, weight of the noiseless prepared state outside its sector. At $U=1$, member $-$ is the spin flip of member $+$. Optimizer: Adam, learning rate 0.05, at most 800 iterations per gate, early stop when the cost changes by less than $10^{-8}$, lowest-cost parameters kept.}
\label{tab:sm_prep}
\centering
\footnotesize
\setlength{\tabcolsep}{3pt}
\begin{tabular}{cccccccc}
\hline\hline
$U$ & $N_b$ & $L$ & member & $(N_\uparrow,N_\downarrow)$ & fidelity & $CZ$ & out of sector \\
\hline
5 & 3 & 3 & $+$ & $(3,2)$ & 0.99915 & 63 & $6.4\times10^{-6}$ \\
 & & & $-$ & $(2,3)$ & 0.99915 & 63 & $5.3\times10^{-6}$ \\
 & 4 & 2 & $+$ & $(3,2)$ & 0.99940 & 53 & $1.5\times10^{-4}$ \\
 & & & $-$ & $(2,3)$ & 0.99986 & 54 & $5.0\times10^{-5}$ \\
 & 5 & 3 & $+$ & $(4,3)$ & 0.99916 & 99 & $9.3\times10^{-5}$ \\
 & & & $-$ & $(3,4)$ & 0.99969 & 99 & $9.8\times10^{-5}$ \\
\hline
1 & 4 & 3 & $+$ & $(3,2)$ & 0.99949 & 81 & $1.1\times10^{-4}$ \\
 & & & $-$ & $(2,3)$ & 0.99949 & 81 & $1.1\times10^{-4}$ \\
\hline\hline
\end{tabular}
\end{table}

\subsection{Time evolution}
\label{sm:trotter}
The evolution $\Uop_{\rm ST}$, common to TEV and to both subspace expansions, is the second-order (symmetric) Trotter step of the chain Hamiltonian, Eq.~\eqref{eq:sm_h_qubit}~\cite{Strang1968,Suzuki1976},
\begin{align}
\Uop_{\rm ST}={}&e^{-i\Hop_{\rm even}\Delta t_{\rm ST}/2}\,e^{-i\Hop_{\rm odd}\Delta t_{\rm ST}}\nonumber\\
&\times e^{-i\Hop_{\rm even}\Delta t_{\rm ST}/2},
\label{eq:sm_strang}
\end{align}
where $\Hop_{\rm even}$ and $\Hop_{\rm odd}$ collect the two-site terms on alternating bonds of the two legs, the single-site terms being distributed among them, and each two-site factor is implemented as an exact two-qubit gate. Every factor conserves $N_\uparrow$ and $N_\downarrow$, although the native pulses into which it is compiled do not. The time sample of TEV and the step of QSE-S are reached by $mk$ Trotter steps, $\delta t=\Delta t=m\,\Delta t_{\rm ST}$, the circuit for $t_k$ being independent of that for $t_{k-1}$; the working points use $m=1$ and $\Delta t_{\rm ST}=0.3$, the halved step $m=2$ and $\Delta t_{\rm ST}=0.15$ on the same grid. The difference between $\Hop_{\rm eff}$ and $\Hop$ is part of the noiseless error (App.~\ref{sm:floor}). The deepest circuit of each protocol contains the $CZ$ gates of the preparation, those of the $mK$ steps of the longest time and four for the two controlled insertions (Table~\ref{tab:sm_resources}).

\begin{table*}[t]
\caption{Resources and post-selection per point, member $+$, noisy simulation. $CZ$ gates of the deepest circuit with one ($m=1$) and two ($m=2$) Trotter steps per sample, and mean over the circuits ($m=1$); layers of $CZ$ gates and of global pulses of the deepest circuit; lost weight as a fraction of all shots; accepted weight as a fraction of the non-lost shots; decay $\nu$ per step of the non-lost weight and largest deviation from $b\,\nu^k$. TEV uses 168 circuits per point, QSE-S 176.}
\label{tab:sm_resources}
\centering
\footnotesize
\setlength{\tabcolsep}{4pt}
\begin{tabular}{llccccccccc}
\hline\hline
 & & \multicolumn{3}{c}{$CZ$} & \multicolumn{2}{c}{layers} & & & & \\
\cline{3-5}\cline{6-7}
$N_b$ & protocol & max, $m=1$ & max, $m=2$ & mean & $CZ$ & pulses & lost & accepted & $\nu$ & dev.\ from $b\nu^k$ \\
\hline
3 & QSE-S & 207 & n.c. & 137 & 84 & 126 & 0.096 & 0.732 & 0.98955 & $3.7\times10^{-3}$ \\
 & TEV & 347 & n.c. & 207 & 124 & 206 & 0.141 & 0.546 & 0.98958 & $3.6\times10^{-3}$ \\
\hline
4 & QSE-S & 237 & 417 & 147 & 74 & 112 & 0.103 & 0.727 & 0.98660 & $1.6\times10^{-3}$ \\
 & TEV & 417 & 777 & 237 & 114 & 192 & 0.159 & 0.526 & 0.98663 & $2.0\times10^{-3}$ \\
\hline
5 & QSE-S & 323 & 543 & 213 & 153 & 126 & 0.142 & 0.648 & 0.98365 & $1.1\times10^{-3}$ \\
 & TEV & 543 & 983 & 323 & 233 & 206 & 0.207 & 0.456 & 0.98369 & $1.5\times10^{-3}$ \\
\hline\hline
\end{tabular}
\end{table*}

\subsection{Native gates and noise model}
\label{sm:noise}
The native gate set and the compilation rules are those of Sec.~\ref{sec:hardware}; every layer of single-qubit gates costs two global $R_X(\pm\pi/2)$ pulses, and every two-qubit gate is decomposed into $CZ$ gates and single-qubit rotations. In the gate-level analysis of the platform the error of the $R_Z$ rotations is dominated by motional heating through the inhomogeneity of the addressing beam and can be kept below $10^{-4}$, while spontaneous emission from the auxiliary state and intensity noise contribute below $10^{-6}$; these errors are diagonal, belong to the dephasing class, and at the bound of $10^{-4}$ would raise the single-qubit error per layer by less than the factor of two covered by App.~\ref{sm:lambda}. The $R_Z$ rotations are treated as noise free.

Each $R_X$ pulse and each $CZ$ is followed by a Kraus channel, $\rho\to\sum_mK_m\rho K_m^\dagger$, of the gate-level model at its lowest error level. For the pulse the dominant processes are motional heating by photon recoil and laser frequency noise; for the $CZ$, laser frequency noise, photon recoil, the finite lifetime of the Rydberg state and decay into untrapped Rydberg states. The channel of a global pulse is applied to every qubit independently, as a product of single-qubit channels; errors correlated across the register, such as a common fluctuation of the drive, are not included. 
The $CZ$ channel is not trace preserving, $\sum_mK_m^\dagger K_m\le\mathds{1}$: the missing trace is the probability that an atom leaves the computational subspace or is lost, after which it no longer takes part in the circuit and is flagged as lost at readout (App.~\ref{sm:postsel}). 

In the Pauli basis, the gate's error channel reads $\rho\mapsto\sum_{P,Q}\chi_{PQ}\,P\rho Q$. The simulation uses the equivalent Kraus representation. For diagnostics we use the diagonal of the process matrix, i.e.\ the Pauli-twirled channel,
\begin{align}
p_P=\chi_{PP}=\frac{1}{d^2}\sum_i|{\rm Tr}(PK_i)|^2,
\label{eq:sm_pauli_shares}
\end{align}
with dimension $d=2$ for $R_X$ and $d=4$ for $CZ$.
Table~\ref{tab:sm_channels} lists the process infidelity $1-F_{\rm pro}$, with $F_{\rm pro}=\chi_{\mathds{1}\mathds{1}}$, and the average gate infidelity $1-F_{\rm avg}$, with $F_{\rm avg}=(dF_{\rm pro}+1-p_{\rm loss})/(d+1)$ for a channel of loss probability $p_{\rm loss}$~\cite{Nielsen2002,HorodeckiFidelity1999}.

Pauli terms containing $X$ or $Y$ are classified as number-changing errors. All other nonidentity Pauli terms are classified as dephasing. For each class, we sum the weights $p_P$ and divide by $1-F_{\rm pro}$. The loss share is $p_{\rm loss}/(1-F_{\rm pro})$. These shares are listed in Table~\ref{tab:sm_channels}. The values reported in the literature (Sec.~\ref{sec:hardware}) are obtained with different protocols and are compared with $F_{\rm avg}$ only in order of magnitude. Inhomogeneity of the Rabi frequency between tweezers, idling errors and crosstalk are not included, and readout errors are treated in App.~\ref{sm:readout}.

\begin{table}[t]
\caption{Noise channels of the dominant Kraus operator. Shares of the process infidelity; $\lambda_{\max}$, largest scale factor of Eq.~\eqref{eq:sm_lambda} with a completely positive, trace non-increasing channel.}
\label{tab:sm_channels}
\centering
\footnotesize
\begin{tabular}{lcc}
\hline\hline
 & $CZ$ & $R_X(\pi/2)$ \\
\hline
$1-F_{\rm avg}$ & $1.20\times10^{-3}$ & $3.85\times10^{-4}$ \\
$1-F_{\rm pro}$ & $1.31\times10^{-3}$ & $5.77\times10^{-4}$ \\
loss probability & $7.5\times10^{-4}$ & 0 \\
\hline
share: loss & 0.57 & 0 \\
share: number-changing & 0 & 0.76 \\
share: dephasing & 0.43 & 0.24 \\
\hline
$\lambda_{\max}$ & 594 & 1723 \\
\hline\hline
\end{tabular}
\end{table}

\subsection{Simulation and statistics}
\label{sm:simulation}
Every circuit is simulated exactly as an unnormalized density matrix propagated through the channels (Qiskit Aer~\cite{Qiskit2024}), for up to 13 qubits. Its trace decreases at every lossy gate, and the output of each circuit is the probability $P(x)$ of every outcome $x$ of ancilla and register, with $1-\sum_xP(x)$ the lost weight. The exact outcome probabilities of every circuit are computed once, and finite sampling is added on top of them by multinomial draws that include the lost outcome, with fixed seeds, so that every budget, every replica and every post-processing variant uses the same simulated circuits. The noiseless reference uses the same compilation with identity channels. A noisy run of all circuits of one point took up to 7--17~h at $N_b=5$.

\section{Post-selection and readout}
\label{sm:postsel}

\subsection{Post-selection}
\label{sm:postsel_scheme}
The selection of Sec.~\ref{sec:parity} discards, even without noise, the weight of the prepared state outside its sector (Table~\ref{tab:sm_prep}) and, in TEV, the components with two particles more or fewer, which do not interfere with the reference branch. With noise it removes every error whose net effect at readout is a lost atom or a change of $(N_\uparrow,N_\downarrow)$. Errors that leave the particle numbers unchanged pass it: dephasing, which damps and shifts the sequences and is the object of the post-processing of App.~\ref{sm:pp}; two compensating flips, or a flip undone by a later gate; a flip of the ancilla, which the register does not see (App.~\ref{sm:readout}); and the coherent errors of the ideal circuit, the Trotter and preparation errors within the sector.

Conditioning on the accepted shots is not free of bias with respect to the ideal correlator, since an error that changes the particle numbers can leave the interference read by the ancilla partly intact, and discarding it removes signal together with noise. We measure the share of the signal carried by the rejected shots as the projection of their ancilla signal on that of all non-lost shots, ${\rm Re}\sum\overline{S_{\rm all}}S_{\rm rej}/\sum|S_{\rm all}|^2$, with the sums over steps, spins and channels: at exact probabilities and $\lambda=1$ it is 13--27\% from $N_b=3$ to 5 for both protocols, almost entirely from shots in which a single $N_\sigma$ is wrong, and it grows with the noise, to 45--48\% at $\lambda=6$ and $N_b=4$. The average ancilla signal of the rejected shots follows the ideal correlator step by step, with a correlation of 0.99 in QSE-S and 0.90 in TEV at $N_b=5$. The model assigns no signal to the shots with a lost atom, 10--21\% of the total at $\lambda=1$, since the lost branch is removed from the simulation. On a device an atom lost after the second insertion would still carry its interference.

\subsection{Post-selected estimator}
\label{sm:postsel_est}
Let a circuit be executed with $N_c$ shots, of which $N_{\rm lost}$ show a lost atom and $N_{\rm nl}=N_c-N_{\rm lost}$ do not. Among the latter, $n_{\pm}^{\rm in}$ shots lie in the accepted sector with ancilla outcome $\pm1$, and $n^{\rm out}=N_{\rm nl}-n_+^{\rm in}-n_-^{\rm in}$ lie outside it. The elementary estimate is
\begin{align}
M={}&\frac{n_+^{\rm in}-n_-^{\rm in}}{N_{\rm nl}}=\frac{\sum_xP(x)\,s(x)\,\mu(x)}{\sum_xP(x)},
\label{eq:sm_postsel}
\end{align}
with $s(x)=\pm1$ the ancilla sign, $\mu(x)\in\{0,1\}$ the indicator of the accepted sector and, on the right, the exact probabilities of the non-lost outcomes, which the empirical frequencies replace for finite shots. The shots outside the sector enter as zeros in the numerator and are counted in the denominator, and the loss that occurred before readout is removed by the division by $N_{\rm nl}$ rather than $N_c$. The denominator is common to the two QSE-S channels, which are read from the same shots in two different sectors: dividing each channel by its own accepted count would lose the relative weight required by the sum rule. In TEV the same definition is used, and the overall scale is fixed by the zero-lag normalization of App.~\ref{sm:stages}. $M$ is a consistent estimate of the right-hand side, which differs from the ideal correlator by the effects described above. The non-lost weight decays with the step as a single exponential $b\,\nu^k$ (Table~\ref{tab:sm_resources}), with a standard deviation of $\nu$ between measurement settings of at most $1.1\times10^{-4}$, so that a common factor $b\,\nu^k$ is absorbed by the normalization and the envelope.

\subsection{Readout errors}
\label{sm:readout}
Readout errors are not included in the noise model. We model them as independent flips, which report 1 for a qubit in $\ket0$ with probability $p_0$ and 0 for a qubit in $\ket1$ with probability $p_1$. A flip of a register qubit changes $N_\uparrow$ or $N_\downarrow$, and the shot is discarded. Every configuration of a sector has the same numbers $n_0$ and $n_1$ of empty and occupied orbitals, $n_0+n_1=2(N_b+1)$, and survives the readout with the same probability
\begin{align}
q=(1-p_0)^{n_0}(1-p_1)^{n_1},
\label{eq:ro_survival}
\end{align}
independent of the step; at $N_b=5$, $n_0+n_1=12$, and $p_0=p_1=1$--3\% give $f=1/[q\,(1-p_0-p_1)^2]=1.2$--1.6. In TEV the factor is absorbed by the normalization $f_0$; in QSE-S the two channels differ in $n_1$ by two, $q_{\rm e}/q_{\rm h}\simeq1-2(p_1-p_0)$, and each channel is divided by its own $q$ once $p_0$ and $p_1$ are calibrated~\cite{Bravyi2021,Nation2021}. Within the accepted sector only two compensating flips escape, at second order; a shot that noise has already moved out of the sector can instead be brought back by a single flip, at first order, which raises the accepted fraction above $q$ (Table~\ref{tab:sm_readout}): at exact probabilities with $p_0=7\times10^{-3}$, $p_1=2\times10^{-3}$ (set L), shots brought into the sector by a single flip are 0.6\% of the accepted weight in QSE-S and 0.9\% in TEV; with $p_0=p_1=2\times10^{-2}$ (set P) they are 2.7\% and 3.9\%. A flip of the ancilla changes the sign of the outcome and is invisible to the post-selection; for $p_0\neq p_1$ it adds an offset nearly independent of the step, which the reconstruction reads as a spurious pole at zero frequency. A random $X$ gate on the ancilla before its measurement, undone in the classical record~\cite{vandenBerg2022}, symmetrizes the channel: the offset vanishes and every correlator is multiplied by $1-p_0-p_1$, which the normalization absorbs. The shots for a given statistical error are then multiplied by the factor $f$. We verified this on the stored probabilities at $N_b=4$, for both members and both protocols, with misidentification probabilities of the order of those of the state-resolved detection of ${}^{88}$Sr tweezers measured on the fine-structure qubit~\cite{tao2025universal} and with flip probabilities of $2\times10^{-2}$ on every qubit (Table~\ref{tab:sm_readout}): accepted fraction and $f_0$ follow the predictions, and with finite shots the 84th percentile of $\mathcal L^{(1)}_A$ at budget $N_{\rm shots}$ agrees within the bootstrap intervals with that without readout at $N_{\rm shots}/f$.

\begin{table*}[t]
\caption{Readout at exact probabilities, $N_b=4$, member $+$. Set L: $p_0=7\times10^{-3}$, $p_1=2\times10^{-3}$; set P: $p_0=p_1=2\times10^{-2}$. Accepted fraction and $f_0$ relative to their values without readout errors (subscript 0), against the prediction $q$ ($q_{\rm e}$ and $q_{\rm h}$ for the two channels of QSE-S); cost factor $f$, computed with the measured accepted fraction; change of $\mathcal L^{(1)}_A$ and $\mathcal L^{(1)}_\Sigma$ with symmetrization of the ancilla and division by $q$.}
\label{tab:sm_readout}
\centering
\footnotesize
\setlength{\tabcolsep}{3pt}
\begin{tabular}{llcccccccc}
\hline\hline
 & & & \multicolumn{2}{c}{$q$} & & & & \\
\cline{4-5}
set & point & kept/kept$_0$ & $q_{\rm e}$ & $q_{\rm h}$ & $f_0/f_{0,0}$ & $f$ & $\Delta\mathcal L^{(1)}_A$ & $\Delta\mathcal L^{(1)}_\Sigma$ \\
\hline
L & QSE-S & 0.962 & 0.961 & 0.951 & 0.946 & 1.06 & $+0.0005$ & $+0.015$ \\
 & TEV & 0.964 & 0.956 & -- & 0.944 & 1.06 & $-3\times10^{-5}$ & $+0.002$ \\
\hline
P & QSE-S & 0.844 & 0.817 & 0.817 & 0.793 & 1.29 & $+0.0002$ & $+0.011$ \\
 & TEV & 0.852 & 0.817 & -- & 0.793 & 1.27 & $-4\times10^{-5}$ & $-0.010$ \\
\hline\hline
\end{tabular}
\end{table*}

\section{Post-processing}
\label{sm:pp}

\subsection{Stages}
\label{sm:stages}
The Green's-function estimates are evaluated in successive stages, each including the preceding ones: R uses all shots without post-selection; P applies Eq.~\eqref{eq:sm_postsel}; N divides the sequences $\tilde x_k$ of Eq.~\eqref{eq:correction} of each spin by their measured weight at zero lag,
\begin{align}
f_0={}&\mathrm{Re}(\tilde S_0^{\rm e}+\tilde S_0^{\rm h})\quad\text{(QSE-S, both channels)},\nonumber\\
f_0={}&\mathrm{Re}\,\tilde x_0 \quad\text{(TEV)},
\label{eq:sm_f0}
\end{align}
which imposes the sum rule of Eq.~\eqref{eq:sm_sumrules} under the assumption of a multiplicative signal loss at zero lag. E divides further by $r^k$, with $r$ from App.~\ref{sm:envelope}, and gives the mitigated estimate of the main text.

In the protocol the stages are applied in the order P, N, E. Figure~\ref{fig:stages} of the main text applies N and E to all shots first and adds P last, since post-selection alone lowers the spectral weight and would be judged on a spectrum with the wrong weight. The last point of both orders is the same, the full procedure on the post-selected data with $f_0$ and $r$ re-estimated on them; the intermediate points depend on the order, since $\hat r$ is re-estimated at each stage. Table~\ref{tab:sm_stages_order} gives the errors in the order of the protocol: post-selection alone raises $\mathcal L^{(1)}_A$ by a factor 1.5--2.0 over the raw estimate, the normalization brings it back to between $-20\%$ and $+7\%$ of the raw value, and the envelope correction lowers it by a factor 1.6--2.7.

\begin{table}[t]
\caption{Error after each stage in the order of the protocol, member $+$, $10^7$ shots per reconstruction, uniform allocation: medians over 200 replicas of $\mathcal L^{(1)}_A$ and $\mathcal L^{(1)}_\Sigma$. R: all shots; P: post-selected; PN: with the sum-rule normalization; PNE: with the envelope correction.}
\label{tab:sm_stages_order}
\centering
\footnotesize
\setlength{\tabcolsep}{2.5pt}
\begin{tabular}{llcccccccc}
\hline\hline
 & & \multicolumn{4}{c}{$\mathcal L^{(1)}_A$} & \multicolumn{4}{c}{$\mathcal L^{(1)}_\Sigma$ (eV$^2$)} \\
\cline{3-6}\cline{7-10}
$N_b$ & & R & P & PN & PNE & R & P & PN & PNE \\
\hline
3 & QSE-S & 0.077 & 0.154 & 0.062 & 0.024 & 4.19 & 8.12 & 3.02 & 1.19 \\
 & TEV & 0.113 & 0.173 & 0.104 & 0.040 & 6.01 & 9.34 & 5.02 & 2.21 \\
\hline
4 & QSE-S & 0.084 & 0.131 & 0.070 & 0.043 & 4.27 & 6.82 & 3.79 & 1.48 \\
 & TEV & 0.102 & 0.155 & 0.107 & 0.041 & 5.33 & 8.36 & 5.44 & 1.75 \\
\hline
5 & QSE-S & 0.102 & 0.205 & 0.109 & 0.065 & 5.29 & 12.72 & 5.51 & 2.54 \\
 & TEV & 0.123 & 0.221 & 0.115 & 0.043 & 6.66 & 12.83 & 6.06 & 2.43 \\
\hline\hline
\end{tabular}
\end{table}

\subsection{Envelope}
\label{sm:envelope}
For a finite system under unitary evolution the poles of $S_k^{\rm e,h}$ and $G^R(t_k)$ are phases of quasienergy differences of the implemented step, $|\zeta_p|=1$, even with Trotter error or imperfect state preparation (the latter adds frequencies with weights of either sign, App.~\ref{sm:stationarity}). Incoherent noise damps the signal, as observed for repeated unitaries in phase estimation~\cite{OBrien2019} and quantum Krylov methods~\cite{Kirby2024KrylovErrors}. We model the measured sequence as $\widetilde S_k=f_0r^k S_k$ and choose $r$ as the value that brings the poles of the corrected sequence closest to the unit circle,
\begin{align}
r={}&\operatorname*{arg\,min}_{r'}\sum_{s=\uparrow,\downarrow}C_s(r'),\nonumber\\
C_s(r')={}&\frac{\sum_p|a_p|\,\big|\ln|\zeta_p(r')|\big|}{\sum_p|a_p|},
\label{eq:sm_crit2}
\end{align}
where $\zeta_p(r')$ and $a_p$ are the poles and least-squares weights of the pencil of App.~\ref{sm:pencil}, with $\tau=10^{-2}$, applied to the sequence $\widetilde S_k/(f_0r'^k)$ of spin $s$: in QSE-S the dominant channel of the spin, $n_{\rm sub}+1=11$ steps and a pencil of dimension 10; in TEV the sequence $iG^R(t_k)$, $K+1=21$ points and a pencil of dimension 20. The dimension of the pencil is fixed, but the rank retained by the cut depends on $r'$, and $C_s$ is normalized to the retained weight (App.~\ref{sm:nsub}). The two spins are combined by summing their curves $C_s$, so that $r$ is common to both; $r'$ runs over $[0.500,1.050]$ in steps of $10^{-3}$. The correction amplifies statistical errors by $r^{-k}/f_0$, 2.1 at the last QSE-S step and 3.6 at the last TEV point at $N_b=4$, while a relative uncertainty $\delta r/r$ grows as $k\,\delta r/r$.

With noise the dominant modes are not damped equally. At exact probabilities with noise, $N_b=4$ and $\lambda=1$, the pencil applied to the uncorrected sequence of the dominant channel of each spin (the removal channel for the majority spin, the addition channel for the minority one) returns moduli per step of 0.92 (QSE-S) and 0.95--0.96 (TEV) for the mode at $\pm2.1$~eV, 0.94 and 0.94--0.95 at $\pm3.6$~eV, and 0.86--0.88 and 0.90--0.93 for the gap-edge mode at $\pm0.85$~eV, for both members, against $1.000\pm0.002$ without noise. The weighted minimum of Eq.~\eqref{eq:sm_crit2} is a compromise between these moduli: a common $r$ under-corrects the gap edge and, at stronger noise, over-corrects the main TEV peaks, whose moduli at $\lambda=4$ exceed $r$ by 4\% per step, an over-correction by a factor of about two at the last point, which raises their weights after stage E from 0.51 to 0.65--0.68. With finite shots the minima of Eq.~\eqref{eq:sm_crit2} are nearly degenerate at $\lambda\ge4$, and the statistical error moves the choice of TEV towards $\hat r\simeq0.82$--0.83 in 85\% of the replicas, against 0.795 (at $\lambda=4$) for infinitely many shots (App.~\ref{sm:lambda}). In TEV the mismatch between $\hat r$ and the modulus of a mode only changes the width of its line, by 10--15\% at $N_b=4$; in QSE-S it enters the Toeplitz pencil, which is exact only for unit moduli (App.~\ref{sm:pencil}), and biases the phases, which is the residual of QSE-S discussed in Sec.~\ref{sec:res_resources}.

\begin{table}[t]
\caption{Moments with noise, $N_b=4$, stage E, median over 200 replicas at $10^7$ shots (QSE-S with uniform allocation, TEV with $N_k\propto g_k$), for both members: pole moments $M_0$, $M_1$ (QSE-S) and moments $M_0^{\rm w}$, $M_1^{\rm w}$ of $A(\omega)$ on $|\omega|\le\omega^*$. Columns refer to the majority (maj.) and minority (min.) spin, $\uparrow$ and $\downarrow$ for member $+$, $\downarrow$ and $\uparrow$ for member $-$; the exact values are the same for both members.}
\label{tab:sm_env}
\centering
\footnotesize
\setlength{\tabcolsep}{3pt}
\begin{tabular}{lcccccccc}
\hline\hline
 & \multicolumn{2}{c}{$M_0$} & \multicolumn{2}{c}{$M_1$} & \multicolumn{2}{c}{$M_0^{\rm w}$} & \multicolumn{2}{c}{$M_1^{\rm w}$} \\
\cline{2-3}\cline{4-5}\cline{6-7}\cline{8-9}
 & maj. & min. & maj. & min. & maj. & min. & maj. & min. \\
\hline
exact & 1 & 1 & $-2.378$ & 2.429 & 0.933 & 0.932 & $-2.07$ & 2.11 \\
\hline
QSE-S $+$ & 0.991 & 0.992 & $-2.29$ & 2.37 & 0.925 & 0.925 & $-2.00$ & 2.07 \\
QSE-S $-$ & 0.992 & 0.993 & $-2.29$ & 2.32 & 0.925 & 0.926 & $-2.00$ & 2.03 \\
TEV $+$ & -- & -- & -- & -- & 0.918 & 0.920 & $-1.95$ & 2.01 \\
TEV $-$ & -- & -- & -- & -- & 0.916 & 0.914 & $-1.93$ & 1.97 \\
\hline\hline
\end{tabular}
\end{table}

\subsection{Reconstruction}
\label{sm:recon}
The reconstruction of one replica proceeds as follows; the threshold is $\tau=10^{-2}$ throughout.
\begin{enumerate}
\item From the post-selected estimates, Eqs.~\eqref{eq:sm_postsel} and \eqref{eq:sm_qses_pairs}, form for each spin $s$ the sequences $S_k^{s,{\rm e}}$ and $S_k^{s,{\rm h}}$, $k=0,\dots,10$ (QSE-S), or $iG^R_s(t_k)$, $k=0,\dots,20$ (TEV).
\item Compute $f_0^s$ from Eq.~\eqref{eq:sm_f0} and $r$ from Eq.~\eqref{eq:sm_crit2}, and divide every sequence of spin $s$ by $f_0^sr^k$.
\item TEV: transform $g(t)=G^R(t)e^{-\eta t}$ of each spin by Eq.~\eqref{eq:sm_filon} and average the two spins.
\item QSE-S, for each spin and channel: build the Hermitian Toeplitz matrix $\mathbf S^{(0)}_{ij}=S_{j-i}$, with $S_{-k}=\overline{S_k}$, and the shifted, non-Hermitian $\mathbf S^{(1)}_{ij}=S_{j-i+1}$, both of dimension 10.
\item Diagonalize $\mathbf S^{(0)}$, retain the eigenvectors with eigenvalue above $\tau$ times the largest, and obtain the poles $\zeta_p$ as the eigenvalues of $\mathbf K$, Eq.~\eqref{eq:sm_canonical}.
\item Fit the complex weights $a_p$ by least squares of all 11 steps to $\sum_pa_p\zeta_p^k$, with the unprojected $\zeta_p$, so that the residual damping of each mode is absorbed by its own modulus rather than by its weight; take $w_p=\max({\rm Re}\,a_p,0)$.
\item Project the poles on the unit circle, $\varepsilon_p=-\arg \zeta_p/\Delta t$, and evaluate Eq.~\eqref{eq:Gimp_w} with the weights of step 6, without renormalizing them; average the two spins.
\item Obtain $\Sigma$ from Eq.~\eqref{eq:dyson} with the spin-averaged $\bar G$.
\end{enumerate}
The final zeroth moment is therefore $\sum_pw_p$, which differs from one by the clipping of step 6 and the truncation of step 5 (Table~\ref{tab:sm_env}); positivity of $A(\omega)$ and normalization are checked separately (App.~\ref{sm:diagnostics}), as neither reconstruction enforces both. With noise, nearly all eigenvalues of the raw $\mathbf S^{(0)}$ exceed the relative cutoff; after stage E, at exact probabilities, three or four directions remain for member $+$ and four to six for member $-$. Without noise a gap follows the first two or three eigenvalues, and all noiseless replicas retain rank three at $10^7$ shots. This is the number of poles of the signal: in the exact solution each dominant channel has three poles of weight above $10^{-2}$ at $N_b=4$ and at $N_b=5$, where one of them is a pair 0.06~eV apart, and they carry 96--99\% of the weight of the channel. The truncation thus removes mainly directions filled by noise and by the non-stationarity of the initial state rather than resolved poles; the subspace size sets the window over which the poles are separated and $r$ is estimated (App.~\ref{sm:nsub}), not the rank. With the exact ground state and the exact evolution, the same reconstruction, with the same subspace and the same cut, lies within $\mathcal L^{(1)}_A=0.004$ of the exact spectrum at $N_b=4$ and within 0.010 at $N_b=5$ [column (i) of Table~\ref{tab:sm_floor}], against 0.042 and 0.065 with noise for infinitely many shots: what the truncation and the finite subspace give up is at most a tenth to a sixth of the error. With finite shots the retained rank decreases with the budget, from five at $10^5$ shots to three or four at $10^7$ (Table~\ref{tab:sm_cond}), as fewer directions filled by the statistical noise exceed the cut.

\begin{table*}[t]
\caption{Cut $\tau$ of the canonical orthogonalization, QSE-S, $N_b=4$, uniform allocation: 84th percentile over 200 replicas of $\mathcal L^{(1)}_A$ and $\mathcal L^{(1)}_\Sigma$ with noise, stage E, and retained rank of the dominant channel at $10^7$ shots, median over the replicas and the two spins; the working value is $\tau=10^{-2}$.}
\label{tab:sm_cond}
\centering
\footnotesize
\setlength{\tabcolsep}{4pt}
\begin{tabular}{llccccccc}
\hline\hline
 & & \multicolumn{3}{c}{$\mathcal L^{(1)}_A$} & \multicolumn{3}{c}{$\mathcal L^{(1)}_\Sigma$} & \\
\cline{3-5}\cline{6-8}
$\tau$ & member & $10^5$ & $10^6$ & $10^7$ & $10^5$ & $10^6$ & $10^7$ & rank \\
\hline
$3\times10^{-3}$ & $+$ & 0.144 & 0.049 & 0.042 & 6.61 & 1.96 & 1.44 & 7 \\
 & $-$ & 0.151 & 0.053 & 0.045 & 7.18 & 2.12 & 1.57 & 8 \\
\hline
$10^{-2}$ & $+$ & 0.131 & 0.056 & 0.045 & 6.33 & 2.12 & 1.57 & 3 \\
 & $-$ & 0.155 & 0.062 & 0.051 & 7.60 & 2.41 & 1.79 & 4 \\
\hline
$3\times10^{-2}$ & $+$ & 0.169 & 0.059 & 0.046 & 8.08 & 2.10 & 1.49 & 3 \\
 & $-$ & 0.167 & 0.062 & 0.051 & 8.09 & 2.31 & 1.73 & 3 \\
\hline\hline
\end{tabular}
\end{table*}

\subsection{Scope of the correction}
\label{sm:scope}
The correction acts on the moduli of the poles, not on their positions: shifts from coherent errors or from the Trotter step add to the error. The identification of $\hat r$ with a decay rate requires conditions that the data do not guarantee: that the remaining errors are incoherent and that the damping is approximately exponential, as the decay of the non-lost weight is to a few $10^{-3}$ (Table~\ref{tab:sm_resources}), and common to all modes, which holds only approximately (App.~\ref{sm:envelope}).
Poles of modulus below one also arise from the compression of the problem, for a perfectly unitary evolution: the one-dimensional pencil $\zeta_{\rm eff}=S_1/S_0$ of a sequence with two frequencies $\omega_1$ and $\omega_2$ of equal weight returns
\begin{align}
\zeta_{\rm eff}={}&\frac{e^{-i\omega_1\Delta t}+e^{-i\omega_2\Delta t}}{2},\nonumber\\
|\zeta_{\rm eff}|={}&\Big|\cos\frac{(\omega_1-\omega_2)\Delta t}{2}\Big|<1,
\end{align}
which reads the unresolved beating as damping; rank truncation and sampling noise act in the same way. The correction is reliable when the retained rank resolves the dominant poles, as in the insulating configuration, where the noiseless $\hat r$ is 0.999 at $N_b=4$ and 0.991 at $N_b=5$; it fails when many closely spaced poles are compressed into few modes, as in the metallic configuration studied (App.~\ref{sm:u1}).

\subsection{Subspace size}
\label{sm:nsub}
The steps $k\le n_{\rm sub}$ of the stored circuits give the reconstruction at smaller subspace sizes without further simulation (Table~\ref{tab:sm_nsub}). Without noise the error at $N_b=4$ stays below 0.052 from $n_{\rm sub}=7$, and at $N_b=5$ it is 0.025 at $n_{\rm sub}=8$ and 0.046 at 10. With noise it depends on the window: for member $+$ at $N_b=4$ the error for infinitely many shots is 0.18--0.23 at $n_{\rm sub}=7$ to 9, against 0.042 at 10, and at $N_b=5$ it lies between 0.057 and 0.074 for $n_{\rm sub}=8$ to 10 and both members. Two effects contribute. With $r$ fixed at its value at $n_{\rm sub}=10$ the error decreases smoothly with the window, so that a damped sequence requires a longer window than the noiseless one. The remainder comes from the estimate of $r$: dividing by a smaller $r'^k$ amplifies the late steps and reorganizes the spectrum of $\mathbf S^{(0)}$, and Eq.~\eqref{eq:sm_crit2} has a second minimum, at $\hat r\simeq0.87$--0.90, at which the weakest of the three modes of the dominant channel falls below the cut $\tau$ and the two remaining poles lie on the unit circle; since $C_s$ is normalized to the retained weight, the loss of a mode is not penalized. This minimum is the global one up to $n_{\rm sub}=9$ at $N_b=4$ (up to 8 for member $-$). At $N_b=5$ the estimate is stable, $\hat r=0.917$--0.921, from $n_{\rm sub}=8$, and collapses to 0.698 at $n_{\rm sub}=7$, where the window no longer separates the poles of the dominant channel (Table~\ref{tab:sm_nsub}).

With finite shots the second minimum is selected in a fraction of the replicas: at $N_b=5$ and $n_{\rm sub}=8$ in 38--58\% of them at $10^6$ shots and in 2--8\% at $10^7$; at the working point $n_{\rm sub}=10$ in 8--9\% at $N_b=4$ and $10^6$ shots, with $\hat r\simeq0.87$ and $\mathcal L^{(1)}_A\simeq0.16$ against 0.05 for the others, in at most 4\% elsewhere and in none at $10^7$, so that medians and 16--84\% ranges are not affected. With $r$ fixed at its value for infinitely many shots the bimodality disappears. The working point was selected without noise; with noise the choice of the window matters, and a criterion that penalizes the loss of rank is left open.

\begin{table}[t]
\caption{QSE-S against the subspace size, exact probabilities with noise, member $+$: $\hat r$ of Eq.~\eqref{eq:sm_crit2} and $\mathcal L^{(1)}_A$ with $\hat r$, with $r$ fixed at its value at $n_{\rm sub}=10$, and after stage N only.}
\label{tab:sm_nsub}
\centering
\footnotesize
\begin{tabular}{cccccc}
\hline\hline
 & & & \multicolumn{3}{c}{$\mathcal L^{(1)}_A$} \\
\cline{4-6}
$N_b$ & $n_{\rm sub}$ & $\hat r$ & with $\hat r$ & fixed $r$ & stage N \\
\hline
4 & 7 & 0.899 & 0.228 & 0.134 & 0.196 \\
 & 8 & 0.892 & 0.207 & 0.095 & 0.162 \\
 & 9 & 0.884 & 0.183 & 0.062 & 0.107 \\
 & 10 & 0.938 & 0.042 & 0.042 & 0.070 \\
\hline
5 & 7 & 0.698 & 0.591 & 0.108 & 0.183 \\
 & 8 & 0.921 & 0.062 & 0.069 & 0.137 \\
 & 9 & 0.917 & 0.071 & 0.071 & 0.140 \\
 & 10 & 0.917 & 0.065 & 0.065 & 0.108 \\
\hline\hline
\end{tabular}
\end{table}

\subsection{Shot allocation}
\label{sm:alloc}
A budget of $N_{\rm shots}$ shots per reconstruction, i.e.\ per protocol, bath size and doublet member, is distributed over the circuits. $N_k$ denotes the shots assigned to the circuits at time $t_k$, split equally among their measurement settings and the two spins. The results of the main text use a uniform allocation for both protocols. If every sample is estimated from $N_k$ shots with a variance per shot $\sigma^2$ independent of $t_k$, the variance of the uncorrected spectral function integrated over the window is $\sigma^2\sum_kg_k^2/N_k$, with, for TEV,
\begin{align}
g_k^2={}&\frac12\int_{-\omega^*}^{\omega^*}d\omega\,\bigg[\bigg|\frac{\partial A(\omega)}{\partial\,{\rm Re}\,G^R(t_k)}\bigg|^2\nonumber\\
&+\bigg|\frac{\partial A(\omega)}{\partial\,{\rm Im}\,G^R(t_k)}\bigg|^2\bigg],
\label{eq:sm_tev_alloc}
\end{align}
minimal at fixed $\sum_kN_k=N_{\rm shots}$ for the Neyman allocation $N_k\propto g_k$~\cite{Neyman1934}. The sensitivities contain the factor $e^{-\eta t_k}$ of Eq.~\eqref{eq:ft}. In TEV, on the same replicas after stage N, $N_k\propto g_k$ narrows the 16--84\% range, at $N_b=5$ and $N_{\rm shots}=10^4$ from 0.050 to 0.033, and lowers the median at small budgets. After stage E the medians at $10^7$ shots coincide within $10^{-3}$, 0.0428 (uniform) and 0.0433 ($N_k\propto g_k$) at $N_b=5$ and 0.0413 and 0.0414 at $N_b=4$, and at $N_b=5$ the 84th percentile is slightly larger with the Neyman allocation. The allocation removes shots from the late times, from which $r$ is estimated, so that the distribution of $\hat r$ broadens and, at small budgets, moves towards one. An allocation that accounts for the amplification $r^{-k}$ of stage E with the value of $r$ for infinitely many shots lowers the median of $\mathcal L^{(1)}_A$ by 4--7\% at $10^5$ shots, within the 16--84\% range, and coincides with the uniform one from $10^6$. In QSE-S the Neyman allocation was tested only without the envelope correction, where the bias dominates and the gain does not appear in $\mathcal L^{(1)}_A$.

\subsection{Choice of the working points and of the post-processing}
\label{sm:protocol}
The working points were selected on exact noiseless results as the least expensive configurations with $\mathcal L^{(1)}_A$ below 0.05, for QSE-S also at the two preceding points of the grid, $n_{\rm sub}=7$ and 8, so that the choice does not hinge on a single subspace size. The post-processing was developed on $N_b=3$ and applied unchanged to $N_b=4$ and 5. Variants of each of its ingredients, among them a data-driven $\tau$, a variance rule for stage E, a continuous shrinkage of the envelope, $r$ per spin, an unnormalized estimator and non-negative least squares, were compared on the same 200 replicas per budget and would have been adopted only for a reduction of more than 10\% in the 84th percentile of $\mathcal L^{(1)}_A$ or $\mathcal L^{(1)}_\Sigma$ at every budget from $3\times10^4$, with at most 1\% failed replicas and at most 5\% degradation of the noiseless control; none met this condition. The working configuration is therefore the simplest one: $\tau=10^{-2}$ in Eq.~\eqref{eq:sm_crit2} and in the reconstruction, stage E always active and $r$ common to the two spins.

\section{Error metrics}
\label{sm:metrics}

\subsection{Exact reference}
\label{sm:reference}
Every reconstruction is compared with the exact zero-temperature Green's function of the same finite-bath Hamiltonian, in the same particle-number sector and for the same member of the doublet, broadened with the same $\eta$ on the same frequency grid. The ground state is obtained by exact diagonalization (ED) in the sector of each member, and the addition and removal channels by diagonalization in the sectors with one particle more or fewer. Up to $N_b=5$ every sector has dimension at most 400 and is diagonalized in full; larger sectors use the Lanczos eigensolver with tolerance $10^{-12}$, and the doublet is identified with a tolerance of $10^{-8}$ on the energy. The poles and weights, hence $G$ and $\Sigma$, come from the full diagonalization of the $N\pm1$ sectors; the spectral function on the grid is evaluated by Lanczos continued fractions with at most 400 steps, which is exact at these sizes. An independent implementation reproduces the ground-state energies of Table~\ref{tab:sm_bath} and the discretization errors of Table~\ref{tab:sm_disc} to all digits shown, and the same reference with the exact propagator in place of the Trotter step reproduces the correlators built from the bare impurity Pauli operators to within $10^{-13}$.

\subsection{Metrics}
\label{sm:metric_defs}
Spectra are compared at $\eta=0.5$~eV for reconstruction and reference alike, on 152 points in the window $|\omega|\le\omega^*$, $\omega^*=6$~eV, through the $L_1$ distances of the main text,
\begin{align}
\mathcal L^{(1)}_A={}&\int_{-\omega^*}^{\omega^*}d\omega\,\big|A(\omega)-A_{\rm ED}(\omega)\big|,\nonumber\\
\mathcal L^{(1)}_\Sigma={}&\int_{-\omega^*}^{\omega^*}d\omega\,\big|\Sigma(\omega)-\Sigma_{\rm ED}(\omega)\big|,
\label{eq:sm_metrics}
\end{align}
with the subscript ED for the exact solution at the same $N_b$ (solver error) and, in Table~\ref{tab:sm_disc}, the solution at $N_b=10$ in place of it (discretization error); the first is dimensionless, the second in eV$^2$. For two normalized, non-negative spectral functions $\tfrac12\mathcal L^{(1)}_A$ evaluated on the whole axis is the total-variation distance, the largest difference of the weights that the two assign to any set of frequencies, and on the window it is a lower bound to it, so that $\mathcal L^{(1)}_A=0.06$ corresponds to at least 3\% of the spectral weight misplaced; the distance is bounded by 2. The window misses the Lorentzian tails, 5\% of the weight of a peak at the origin, equally for reconstruction and reference. Since $\delta\Sigma\simeq\delta G/G^2$ at fixed $G_0$, $\mathcal L^{(1)}_\Sigma$ weighs the regions where $G$ is small, the gap and the zeros of $G$, which $\mathcal L^{(1)}_A$ underweights, and an improvement of $\mathcal L^{(1)}_A$ does not imply one of $\mathcal L^{(1)}_\Sigma$. As diagnostics we report the zeroth and first moments of Eq.~\eqref{eq:sm_sumrules}, the negative weight of $A$, the sign of ${\rm Im}\,\Sigma$ and the sum of the weights after truncation (App.~\ref{sm:diagnostics}).

\subsection{Reference scale and statistics}
\label{sm:thresholds}
The discretization error $\varepsilon_{\rm disc}$ of Table~\ref{tab:sm_disc} sets the reference scale, and half of it is drawn in the figures. If the solver error lies below it, the triangle inequality places the distance of the reconstruction from the solution at $N_b=10$ between $\varepsilon_{\rm disc}/2$ and $3\varepsilon_{\rm disc}/2$: the solver error is then small compared with that of the bath at the same $N_b$, which is all the comparison says. It is not a convergence criterion: whether a solver error is acceptable is decided by the self-consistency, which is not addressed here. Statistics are taken over 200 multinomial replicas per budget, shared between all variants at the same budget and generated with fixed seeds (App.~\ref{sm:simulation}); we report medians and 16--84\% ranges, and the 84th percentile only where a table states it. A replica in which the reconstruction fails, with no retained direction or no circuit with accepted shots, counts as $+\infty$. A statistical error can lower the error of a biased estimator when it weakens a correction that overshoots, so that the median at a finite budget can lie below the value for infinitely many shots.

\section{Additional results}
\label{sm:results}

\subsection{Doublet members}
\label{sm:tables}
The two members of the doublet give consistent results. For infinitely many shots with noise, the error of QSE-S differs between them by 20\% in $\mathcal L^{(1)}_A$ at $N_b=4$ (0.042 and 0.050), a difference that arises from $\hat r$ and the pencil, being 4\% after stage N, and that separates the 16--84\% ranges at $10^7$ shots; at $N_b=5$ the difference is 13\% and the ranges overlap at every budget from $10^4$ to $10^7$, as they do for TEV at every bath size. Without noise the members differ by at most 0.003 in $\mathcal L^{(1)}_A$ and 0.13 in $\mathcal L^{(1)}_\Sigma$.

\subsection{Diagnostics}
\label{sm:diagnostics}
Table~\ref{tab:sm_env} reports the moments with noise at $N_b=4$ and $10^7$ shots: the pole moments $M_0=\sum_pw_p$ and $M_1=\sum_pw_p\varepsilon_p$ of QSE-S, and the moments $M_n^{\rm w}=\int_{|\omega|\le\omega^*}d\omega\,\omega^nA(\omega)$ of the spectral function on the window. Both moments are low for both protocols: the residual damping not removed by the single-rate envelope broadens the lines and moves weight into the tails outside the window, which lowers $M_0^{\rm w}$ and $|M_1^{\rm w}|$. The TEV spectral function has no negative weight; the QSE-S weights are non-negative by construction, and the weight removed by the truncation is below $4\times10^{-4}$. Positivity of $A$ does not guarantee that an approximate $G$ yields a causal self-energy through Eq.~\eqref{eq:dyson}. At $N_b=5$, with uniform allocation and $10^7$ shots, the frequency-by-frequency median and 16th percentile of $-{\rm Im}\,\Sigma$ over the replicas are positive on the whole window for both protocols, with a minimum of 0.11~eV against 0.125~eV for the exact solution; replica by replica, no reconstruction at $U=5$ has $-{\rm Im}\,\Sigma<-10^{-3}$~eV on the grid with Dyson's equation, at any bath size and for either protocol, and one in 200 with $U\bar F/\bar G$ (QSE-S, $N_b=5$). At $U=1$, where the exact $-{\rm Im}\,\Sigma$ has a minimum of 0.006~eV on the grid, every replica violates the bound with Dyson's equation. In QSE-S the noiseless self-energy is causal up to stage N, and stage E lowers its minimum to $-0.08$~eV, without and with noise, a further consequence of the compression discussed in App.~\ref{sm:scope}. In TEV it is negative already without noise and without correction, $-0.09$~eV near the edge of the frequency window, and stage E lowers it to $-0.24$~eV with noise. With $U\bar F/\bar G$ QSE-S is causal and TEV violates the bound by at most 0.02~eV.

\subsection{Noiseless floor and Trotter step}
\label{sm:floor}
To separate the sources of the noiseless error we evaluate the reconstruction at exact probabilities removing one ingredient at a time: (i) exact ground state and exact evolution, (ii) prepared state and exact evolution, (iii) prepared state and Trotter evolution, the noiseless reference of the main text, (iv) the same with noise (Table~\ref{tab:sm_floor}). The differences between adjacent columns are a diagnostic by removal of ingredients, not an additive decomposition of the error, since the contributions can partly cancel. The preparation changes little from (i) to (ii); the Trotter step changes most from (ii) to (iii), more for QSE-S than for TEV, consistently with the non-stationarity of the prepared state under the implemented propagator, which enters the pencil once it reaches the level of the cut $\tau$ (App.~\ref{sm:stationarity}); at $N_b=4$ the finite window and the transform alone, column (i) for TEV, leave an error comparable with that of the Trotter step.

Halving the Trotter step on the same sampling grid, $m=2$ steps per sample, lowers the noiseless error of QSE-S from 0.046 to 0.020 at $N_b=5$ and from 0.032 to 0.009 at $N_b=4$, and its self-energy error by a factor 1.9--3.2, at almost twice the depth; TEV gains less, since part of its error comes from the window. With noise, at exact probabilities and $N_b=4$, the halved step still lowers the error: the stronger damping of the deeper circuits, $\hat r=0.888$ and 0.896, is removed by stage E, while the Trotter error is not. The amplification of the statistical error at the last step, $r^{-K}/f_0$, grows from 2.1 to 3.7 for QSE-S and from 3.6 to 10 for TEV, so that the gain is paid in shots. With finite shots the halved step lowers the 84th percentile of $\mathcal L^{(1)}_A$ of QSE-S by 0.006--0.008 from $10^6$ shots for both members and leaves $\mathcal L^{(1)}_\Sigma$ unchanged within 0.13; for TEV it is worse at $10^5$ shots, breaks even at $10^6$ and is better at $10^7$. Without stage E the halved step is always worse. The noisy simulations at $N_b=5$ and $m=2$ were not run.

\begin{table*}[t]
\caption{Error at exact probabilities, member $+$, stage E, with one ($m=1$) and two ($m=2$) Trotter steps per sample: (i) exact ground state and exact evolution, (ii) prepared state and exact evolution, (iii) prepared state and Trotter evolution, the noiseless reference, (iv) the same with noise. $\mathcal L^{(1)}_\Sigma$ in eV$^2$.}
\label{tab:sm_floor}
\centering
\footnotesize
\setlength{\tabcolsep}{3.5pt}
\begin{tabular}{llcccccccccc}
\hline\hline
 & & \multicolumn{6}{c}{$\mathcal L^{(1)}_A$} & \multicolumn{4}{c}{$\mathcal L^{(1)}_\Sigma$} \\
\cline{3-8}\cline{9-12}
 & & (i) & (ii) & \multicolumn{2}{c}{(iii)} & \multicolumn{2}{c}{(iv)} & \multicolumn{2}{c}{(iii)} & \multicolumn{2}{c}{(iv)} \\
\cline{5-6}\cline{7-8}\cline{9-10}\cline{11-12}
$N_b$ & protocol & & & $m=1$ & $m=2$ & $m=1$ & $m=2$ & $m=1$ & $m=2$ & $m=1$ & $m=2$ \\
\hline
3 & QSE-S & 0.0048 & 0.0069 & 0.0182 & n.c. & 0.0238 & n.c. & 0.87 & n.c. & 1.21 & n.c. \\
 & TEV & 0.0306 & 0.0327 & 0.0379 & n.c. & 0.0394 & n.c. & 1.88 & n.c. & 2.16 & n.c. \\
\hline
4 & QSE-S & 0.0038 & 0.0040 & 0.0320 & 0.0088 & 0.0416 & 0.0356 & 1.04 & 0.33 & 1.45 & 1.41 \\
 & TEV & 0.0195 & 0.0194 & 0.0376 & 0.0212 & 0.0410 & 0.0293 & 1.51 & 0.87 & 1.72 & 1.35 \\
\hline
5 & QSE-S & 0.0100 & 0.0141 & 0.0463 & 0.0196 & 0.0654 & n.c. & 1.65 & 0.88 & 2.53 & n.c. \\
 & TEV & 0.0218 & 0.0228 & 0.0329 & 0.0233 & 0.0423 & n.c. & 1.66 & 1.41 & 2.38 & n.c. \\
\hline\hline
\end{tabular}
\end{table*}

\subsection{Self-energy at $N_b=5$}
\label{sm:sigma}
At $N_b=5$ the noiseless error of the self-energy after stage E, 1.65 (QSE-S) and 1.66~eV$^2$ (TEV) at exact probabilities, is already more than three quarters of $\varepsilon_{\rm disc}/2=2.04$, and the noise adds 0.7--0.9 (Table~\ref{tab:sm_floor}). From $N_b=4$ to 5 the noiseless error rises, the noise excess grows and the reference scale drops by 18\%. The Trotter and noise errors can be traded against each other, by a smaller step at a larger depth, but not reduced together at fixed depth.

\subsection{Estimator of the self-energy}
\label{sm:ufg}
Dyson's equation amplifies the errors of $G$ where $G$ is small. The equation of motion of the impurity operator, $[c_\sigma,\Hop]=(\epsilon_d-\mu)c_\sigma+U\,n_{\bar\sigma}c_\sigma+\sum_kV_kd_{k\sigma}$, gives for each spin $UF_\sigma=\Sigma_\sigma G_\sigma$ with $\Sigma_\sigma=G_0^{-1}-G_\sigma^{-1}$~\cite{Bulla1998,Hafermann2012}, where
\begin{align}
iF_\sigma(t)={}&\Theta(t)\,\langle\psi_0|\{c_\sigma(t)\,n_{\bar\sigma}(t),c_\sigma^\dagger\}|\psi_0\rangle.
\label{eq:sm_ufg}
\end{align}
Since $G_0$ is the same for both spins, the spin averages satisfy the same relation with the self-energy of Eq.~\eqref{eq:dyson}: with $g=G_0^{-1}$,
\begin{align}
\frac{U\bar F}{\bar G}={}&\frac{\Sigma_\uparrow G_\uparrow+\Sigma_\downarrow G_\downarrow}{G_\uparrow+G_\downarrow}\nonumber\\
={}&\frac{g(\Sigma_\uparrow+\Sigma_\downarrow)-2\Sigma_\uparrow\Sigma_\downarrow}{2g-\Sigma_\uparrow-\Sigma_\downarrow}=g-\bar G^{-1},
\label{eq:sm_ufg_identity}
\end{align}
an identity that holds also for $\Sigma_\uparrow\neq\Sigma_\downarrow$, i.e.\ on each polarized member of the doublet. Averaging the ratios $F_\sigma/G_\sigma$ would instead give a different quantity. $F_\sigma$ is measured by the circuits of $G_\sigma$ without further shots. The occupation $n_{\bar\sigma}$ of the other impurity qubit is read with the register at the end of the circuit, after the second insertion, which acts on a different qubit and commutes with it. Weighting each accepted bitstring $x$ by $n_{\bar\sigma}(x)\in\{0,1\}$ in Eq.~\eqref{eq:sm_postsel} therefore multiplies the interference term by the projector $n_{\bar\sigma}(t_k)$ next to the second insertion, and turns $\langle P_B(t_k)P_A\rangle$ into $\langle P_B(t_k)n_{\bar\sigma}(t_k)P_A\rangle$, from which $F_\sigma$ follows by the combinations of Eqs.~\eqref{eq:S_pauli} and \eqref{eq:sm_qses_pairs}. The sequences of $F_\sigma$ are corrected with the same factors $f_0^sr^k$ as those of $G_\sigma$, with $f_0$ and $r$ from $G$. In QSE-S the coefficients $a_p^{\rm e,h}$ of the two channels of $F_\sigma$ are fitted by least squares on the poles of the $G_\sigma$ pencil, with the unprojected moduli, and kept complex, without the clipping of step 6 of App.~\ref{sm:recon}, since the residues of $F$ need not be positive. Since $iF_\sigma(t_k)=S^{\rm e}_{F,k}+\overline{S^{\rm h}_{F,k}}$, the coefficients of the removal channel enter conjugated,
\begin{align}
F_\sigma(\omega)={}&\sum_p\frac{a_p^{\rm e}}{\omega-\varepsilon_p^{\rm e}+i\eta}\nonumber\\
&+\sum_p\frac{\overline{a_p^{\rm h}}}{\omega+\varepsilon_p^{\rm h}+i\eta},
\label{eq:sm_f_qses}
\end{align}
a step invisible in Eq.~\eqref{eq:Gimp_w}, whose weights are real; in TEV the corrected $F_\uparrow(t_k)$ and $F_\downarrow(t_k)$ are averaged and transformed by Eq.~\eqref{eq:sm_filon}. The estimator has no free parameter; under the Trotter evolution neither it nor Dyson's equation with the exact $G_0$ reproduces the self-energy of $\Hop$, and the two differ already without noise.

At $N_b=4$ it is more accurate than Dyson for both protocols and both values of $U$, with and without noise (Table~\ref{tab:sm_ufg}), most markedly for TEV in the metallic configuration, where it reduces the error twentyfold. At $N_b=3$ it is less accurate for QSE-S, with and without noise, and for TEV it is more accurate only with noise. At $N_b=5$ it is less accurate than Dyson without noise for both protocols and more accurate with noise, by 7\% (QSE-S) and 14\% (TEV) for infinitely many shots; only TEV for infinitely many shots reaches $\varepsilon_{\rm disc}/2$, and the medians at $10^7$ shots, 2.39 (QSE-S) and 2.07 (TEV), remain above it. The gain therefore is not systematic: where $|G|$ is of order one Dyson loses nothing and $F$, a correlator of a sub-population of the bitstrings, carries a larger statistical error; the gain comes from the gap, where $|G|$ is small, and at weak coupling from the cancellation between the two terms of Eq.~\eqref{eq:dyson}, which $U\bar F/\bar G$ avoids.

\begin{table*}[t]
\caption{Self-energy error $\mathcal L^{(1)}_\Sigma$ (eV$^2$) of Dyson's equation and of $U\bar F/\bar G$, Eq.~\eqref{eq:sm_ufg}, member $+$, uniform allocation: without noise at exact probabilities (stage N; at $N_b=5$ this differs from the stage-E value of Table~\ref{tab:sm_floor}, since $\hat r=0.991$ there), with noise at exact probabilities and as 84th percentile over 200 replicas at $10^7$ shots (stage E).}
\label{tab:sm_ufg}
\centering
\footnotesize
\begin{tabular}{cclccccccc}
\hline\hline
 & & & \multicolumn{2}{c}{noiseless, exact} & \multicolumn{2}{c}{noise, exact} & \multicolumn{2}{c}{noise, $10^7$} & \\
\cline{4-5}\cline{6-7}\cline{8-9}
$U$ & $N_b$ & protocol & Dyson & $U\bar F/\bar G$ & Dyson & $U\bar F/\bar G$ & Dyson & $U\bar F/\bar G$ & $\varepsilon_{\rm disc}/2$ \\
\hline
5 & 3 & QSE-S & 0.82 & 1.15 & 1.21 & 1.55 & 1.34 & 1.63 & 2.85 \\
 & & TEV & 1.83 & 1.86 & 2.16 & 1.89 & 2.27 & 2.00 & \\
\hline
5 & 4 & QSE-S & 1.05 & 0.86 & 1.45 & 1.17 & 1.57 & 1.30 & 2.49 \\
 & & TEV & 1.49 & 1.20 & 1.72 & 1.32 & 1.82 & 1.38 & \\
\hline
5 & 5 & QSE-S & 1.34 & 1.64 & 2.53 & 2.35 & 2.69 & 2.53 & 2.04 \\
 & & TEV & 1.53 & 1.76 & 2.38 & 2.04 & 2.53 & 2.20 & \\
\hline
1 & 4 & QSE-S & 0.487 & 0.207 & 0.858 & 0.487 & 0.892 & 0.490 & 0.071 \\
 & & TEV & 0.603 & 0.058 & 1.89 & 0.087 & 2.11 & 0.104 & \\
\hline\hline
\end{tabular}
\end{table*}

\subsection{Damage by noise source}
\label{sm:sources}
Switching the channels on one at a time at exact probabilities, the global $R_X$ pulses account for 83--85\% of the damping $1-\hat r$, the $CZ$ for 14--18\%, and the atom loss of the $CZ$ for a negligible part, being removed by the post-selection; empirically the contributions add up to within 3--4\% of the total, at $N_b=3$ and 4. The dominance of the single-qubit pulses follows from their number: with global pulses every layer of single-qubit rotations acts on all qubits, and the bit-flip components that survive the post-selection, together with the dephasing, outweigh the less frequent $CZ$ errors.

\subsection{Noise strength}
\label{sm:lambda}
The incoherent part and the loss of both channels are scaled by a common factor $\lambda$, Eq.~\eqref{eq:lambda} of the main text, the dominant Kraus operator being rebuilt as
\begin{align}
K_0(\lambda)=\sqrt{\mathds{1}-\lambda\big(\mathds{1}-K_0^\dagger K_0\big)}.
\label{eq:sm_lambda}
\end{align}
The channel remains completely positive and trace non-increasing up to the values $\lambda_{\max}$ of Table~\ref{tab:sm_channels}, and the infidelities and the loss probability are $\lambda$ times those of Table~\ref{tab:sm_channels}. The grid $\lambda\in\{0.5,1,2,3,4,6\}$ spans $CZ$ infidelities from $6\times10^{-4}$ to $7.2\times10^{-3}$ and pulse infidelities from $1.9\times10^{-4}$ to $2.3\times10^{-3}$ (Table~\ref{tab:sm_robust}): the $CZ$ reaches the reported range at $\lambda\simeq1.3$, the pulse the reported value of $2.2\times10^{-3}$ only at $\lambda\simeq6$. The runs are at $N_b=4$, member $+$, with uniform allocation. With the envelope correction the median of $\mathcal L^{(1)}_A$ stays below $\varepsilon_{\rm disc}/2$ up to $\lambda=3$ for QSE-S and $\lambda=4$ for TEV; without it only up to $\lambda=1$. The self-energy stays below its reference up to $\lambda=1$ for QSE-S and $\lambda=2$ for TEV. For TEV at $\lambda\ge4$ the finite-shot and the infinite-shot errors differ qualitatively: the statistical error pushes $\hat r$ towards one (App.~\ref{sm:envelope}) and weakens a correction that, with exact data, overshoots the main peaks, so that the median at $10^7$ shots lies below the infinite-shot error at $\lambda=4$ and above it at $\lambda=6$. Member $-$ at $\lambda=4$ gives medians of 0.130 (QSE-S) and 0.090 (TEV) against 0.122 and 0.082 for member $+$, so that the thresholds above hold for both members.

\begin{table*}[t]
\caption{Noise strength, $N_b=4$, member $+$, uniform allocation, stage E: average infidelities $p_{\rm CZ}$ and $p_{\rm RX}$ of the scaled channels, Eq.~\eqref{eq:sm_lambda}; $f_0$ and $\hat r$ at exact probabilities; medians over 200 replicas at $10^7$ shots and values for infinitely many shots ($\infty$) of $\mathcal L^{(1)}_A$, and medians of $\mathcal L^{(1)}_\Sigma$ (eV$^2$); references $\varepsilon_{\rm disc}/2=0.114$ and 2.49. $\lambda=1$ is the working point.}
\label{tab:sm_robust}
\centering
\footnotesize
\setlength{\tabcolsep}{3.5pt}
\begin{tabular}{ccccccccccccc}
\hline\hline
 & & & & \multicolumn{2}{c}{$\hat r$} & \multicolumn{4}{c}{$\mathcal L^{(1)}_A$} & \multicolumn{2}{c}{$\mathcal L^{(1)}_\Sigma$} \\
\cline{5-6}\cline{7-10}\cline{11-12}
$\lambda$ & $p_{\rm CZ}$ & $p_{\rm RX}$ & $f_0$ & QSE-S & TEV & QSE-S & QSE-S, $\infty$ & TEV & TEV, $\infty$ & QSE-S & TEV \\
\hline
0.5 & $6.0\times10^{-4}$ & $1.9\times10^{-4}$ & 0.943 & 0.967 & 0.970 & 0.035 & 0.034 & 0.039 & 0.039 & 1.08 & 1.59 \\
1 & $1.2\times10^{-3}$ & $3.9\times10^{-4}$ & 0.890 & 0.938 & 0.943 & 0.043 & 0.042 & 0.041 & 0.041 & 1.48 & 1.75 \\
2 & $2.4\times10^{-3}$ & $7.7\times10^{-4}$ & 0.794 & 0.880 & 0.893 & 0.069 & 0.068 & 0.053 & 0.050 & 2.61 & 2.48 \\
3 & $3.6\times10^{-3}$ & $1.2\times10^{-3}$ & 0.710 & 0.823 & 0.841 & 0.100 & 0.103 & 0.065 & 0.075 & 4.19 & 3.30 \\
4 & $4.8\times10^{-3}$ & $1.5\times10^{-3}$ & 0.637 & 0.774 & 0.795 & 0.122 & 0.127 & 0.082 & 0.119 & 5.57 & 4.46 \\
6 & $7.2\times10^{-3}$ & $2.3\times10^{-3}$ & 0.516 & 0.731 & 0.774 & 0.142 & 0.141 & 0.166 & 0.113 & 7.83 & 9.95 \\
\hline\hline
\end{tabular}
\end{table*}

\subsection{Window and reconstruction}
\label{sm:grid}
Since both protocols sample the same function, Eq.~\eqref{eq:qses_tev} of the main text, the two reconstructions can be exchanged on the same data; the pencil on the TEV data and the Filon transform on the QSE-S data are cross-reconstructions, not part of either protocol as defined in Sec.~\ref{sec:impurity}. Table~\ref{tab:sm_grid} applies both to the data of each protocol at $N_b=5$. On the TEV data the pencil acts on the single sequence $iG^R_s(t_k)$, which contains both channels, with dimension 20 and the same cut $\tau$, and the sign of the phase of each pole assigns it to the addition or the removal channel; on the QSE-S data the transform acts on $S^{\rm e}_k+\overline{S^{\rm h}_k}$, $k=0,\dots,10$, i.e.\ over the window $T=3$, at which the truncation $e^{-\eta T}$ is 0.22 instead of 0.05. At fixed reconstruction the TEV data are more accurate than the QSE-S data, and at fixed data the pencil is more accurate than the transform. The pencil on the TEV data is the only combination that brings the self-energy below $\varepsilon_{\rm disc}/2=2.04$, for both members: its median crosses the reference from $6\times10^5$ shots and its 84th percentile from $5.7\times10^6$. At $N_b=4$ the ordering is the same, with $\mathcal L^{(1)}_\Sigma=1.10$ for the pencil on the TEV data against 1.75 (Filon, TEV) and 1.48 (pencil, QSE-S). The advantage comes from the window rather than from the circuits. Truncated to the window of QSE-S, $T=3$, the TEV data give with the pencil $\mathcal L^{(1)}_A=0.072$ and $\mathcal L^{(1)}_\Sigma=2.84$ when $r$ is re-estimated on the 11 remaining points, worse than QSE-S, and 0.055 and 2.20 when $r$ is kept at its value on the full window: on the short window the estimate of $r$ is lower by 0.01--0.02 and stage E over-corrects.

\begin{table}[t]
\caption{Reconstruction against data, $N_b=5$, member $+$, $10^7$ shots, uniform allocation, stage E: medians over 200 replicas of $\mathcal L^{(1)}_A$ and $\mathcal L^{(1)}_\Sigma$ (eV$^2$), and in brackets the values for infinitely many shots. TEV data: window $T=6$, 21 points; QSE-S data: 11 steps, $T=3$; TEV data truncated to $T=3$ with $r$ re-estimated on the 11 points. References $\varepsilon_{\rm disc}/2=0.088$ and 2.04.}
\label{tab:sm_grid}
\centering
\footnotesize
\setlength{\tabcolsep}{3pt}
\begin{tabular}{lcccc}
\hline\hline
 & \multicolumn{2}{c}{Filon} & \multicolumn{2}{c}{pencil} \\
\cline{2-3}\cline{4-5}
data & $\mathcal L^{(1)}_A$ & $\mathcal L^{(1)}_\Sigma$ & $\mathcal L^{(1)}_A$ & $\mathcal L^{(1)}_\Sigma$ \\
\hline
TEV, $T=6$ & 0.043 (0.042) & 2.43 (2.38) & 0.034 (0.035) & 1.55 (1.61) \\
QSE-S, $T=3$ & 0.149 (0.149) & 6.47 (6.46) & 0.065 (0.065) & 2.54 (2.53) \\
TEV, $T=3$ & 0.150 (0.150) & 6.61 (6.56) & 0.072 (0.072) & 2.84 (2.79) \\
\hline\hline
\end{tabular}
\end{table}

\subsection{Broadening}
\label{sm:eta_res}
The pencil, $r$ and $\tau$ of QSE-S do not depend on $\eta$: each replica is corrected once and its spectrum evaluated at every $\eta$, with reference and $\varepsilon_{\rm disc}$ recomputed at each $\eta$; TEV, whose window depends on $\eta$, is evaluated only at 0.5. At $N_b=5$ (Fig.~\ref{fig:eta} of the main text), as $\eta$ is reduced from 0.5 to 0.05~eV, $\mathcal L^{(1)}_A$ of QSE-S grows from 0.065 to 0.86 for infinitely many shots, with log--log slopes of $-0.92$ for $0.05\le\eta\le0.2$ and $-1.43$ for $0.2\le\eta\le0.5$; the self-energy grows less steeply. With $10^6$ shots the medians of both coincide with the values for infinitely many shots within a few percent. Below $\eta\simeq0.2$ the error follows the bound of Eq.~\eqref{eq:sm_eta_bound} for separated poles; above it neighbouring Lorentzians overlap and their tails leave the frequency window, the smallest spacing between the dominant poles, 1.19~eV apart from the pair 0.058~eV apart, being about $2.4\eta$ at $\eta=0.5$. The dominant poles are displaced, for infinitely many shots, by at most 0.07--0.09~eV without noise, mostly from the Trotter step (App.~\ref{sm:floor}), and 0.10--0.16~eV with noise, the largest shift being that of the gap edge of the addition channel, from 1.051 to 0.891~eV; the shifts are set by the reconstruction of the time series and do not depend on $\eta$. The reference scale grows faster than the error as $\eta$ decreases: at $\eta=0.2$ and 0.1~eV, $\varepsilon_{\rm disc}/2$ is 0.35 and 0.58 on $A$ and 6.7 and 11.1~eV$^2$ on $\Sigma$, against medians with $10^6$ shots of 0.25 and 0.50 on $A$ and 7.7 and 14.3~eV$^2$ on $\Sigma$, so that the spectral function stays below the reference at every $\eta$ considered while the self-energy exceeds it, already for infinitely many shots; without noise both stay below. TEV at $\eta=0.1$~eV would need a window $T\simeq3/\eta$, about 100 Trotter steps and more than 2000 $CZ$ gates per circuit.

\begin{figure*}[!ht]
\centering
\includegraphics[width=\textwidth]{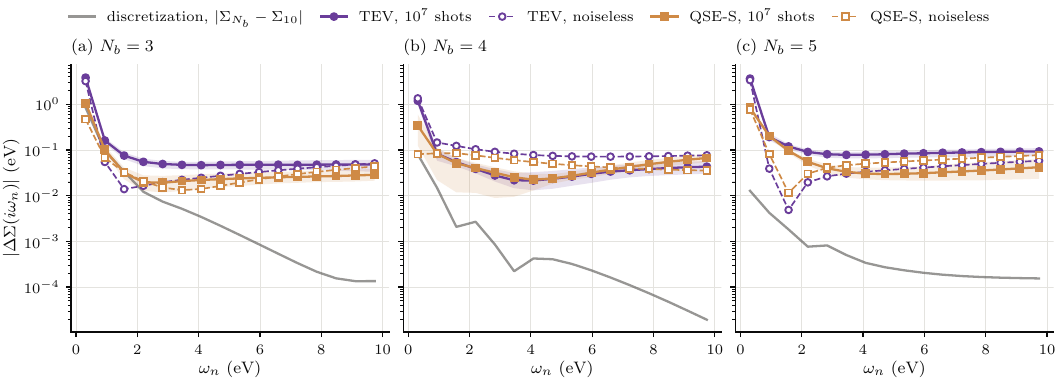}
\caption{Error of the Matsubara self-energy at $N_b=3$, 4 and 5, member $+$: mitigated estimate with $10^7$ shots per reconstruction (filled, median and 16--84\% range over 200 replicas) and from noiseless circuits (open, dashed); grey, discretization error of the exact solution against $N_b=10$.}
\label{fig:sm_matsubara_err}
\end{figure*}

\subsection{Metallic regime}
\label{sm:u1}
At $U=1$ the bath discretization is already accurate at $N_b=4$, and $\varepsilon_{\rm disc}/2$ is four times smaller on $A$ and 35 times smaller on $\Sigma$ than at $U=5$ (Table~\ref{tab:sm_disc}). With noise neither protocol reaches it at any budget up to $10^7$ shots. With noiseless circuits stage E is worse than stage N: in the noiseless replicas at $10^7$ shots the median of $\mathcal L^{(1)}_A$ is 0.054 against 0.033 for QSE-S and 0.085 against 0.019 for TEV. This is the identification ambiguity of App.~\ref{sm:scope}. The metallic spectrum has many closely spaced poles, which the retained rank, 3 for QSE-S and 5--6 for the pencil used to estimate $r$ in TEV, does not resolve; their beating over the sampled window is fitted by effective modes with moduli down to 0.91, Eq.~\eqref{eq:sm_crit2} reads this dephasing as decay and returns a median $r$ of 0.974 and 0.962 instead of 0.999 as at $U=5$, and stage E inflates the late steps. For TEV most of the error observed through Dyson's equation is avoided by $U\bar F/\bar G$ (App.~\ref{sm:ufg}).

\subsection{Self-energy on the Matsubara axis}
\label{sm:matsubara}
We evaluate the same reconstructions on the Matsubara grid $\omega_n=(2n+1)\pi/\beta$ of the classical cycle, $\beta=10$~eV$^{-1}$, as the zero-temperature Green's function at $z=i\omega_n$. QSE-S supplies it directly from the poles and weights, Eq.~\eqref{eq:sm_matsubara}. TEV supplies it as the truncated Laplace transform $G(i\omega_n)=\int_0^Tdt\,e^{-\omega_nt}G^R(t)$, with a cubic spline through the corrected $G^R(t_k)$; at the lowest frequency the damping factor at the end of the window $T=6$ is still $e^{-\omega_0T}=0.15$. The self-energy follows from Eq.~\eqref{eq:dyson} at $z=i\omega_n$, and its error is measured as $\mathcal L^{M}_\Sigma=(2\pi/\beta)\sum_{0<\omega_n\le\omega^*}|\Sigma(i\omega_n)-\Sigma_{\rm ED}(i\omega_n)|$, in eV$^2$, the discrete counterpart of Eq.~\eqref{eq:sm_metrics} on the positive imaginary axis. The discretization error on this axis is the same distance between the exact solutions at $N_b$ and at $N_b=10$.

On the axis on which the bath is fitted the discretization error is small and drops by about an order of magnitude per site, from 0.63 at $N_b=3$ to 0.014~eV$^2$ at $N_b=5$ and $2\times10^{-4}$ at $N_b=6$ (Table~\ref{tab:sm_matsubara} and Fig.~\ref{fig:sm_matsubara_err}). The error of QSE-S stays between 0.4 and 0.9~eV$^2$, so that it exceeds the discretization error by a factor 1.3 at $N_b=3$, 7 at $N_b=4$, where the distribution over the replicas is bimodal and its median, 0.44, lies below the value for infinitely many shots, 0.55, and 63 at $N_b=5$; the error of TEV is two to three and a half times larger at every bath size. The error is concentrated at the lowest frequency, which carries the gap, where it is 3--9\% of $|\Sigma(i\omega_0)|$ for QSE-S. In TEV the lowest frequency is dominated by the truncation of the window, already without noise, and the error at $\omega_0$ reaches 10--33\%; at $N_b=4$ the noisy estimate is even closer to the exact value than the noiseless one, since the envelope correction amplifies the late times and partly compensates the truncation; a TEV solver for the self-consistency would require a window $T\gtrsim3/\omega_0\simeq10$~eV$^{-1}$ or a pole fit of its time series.

\begin{table}[t]
\caption{Error of the Matsubara self-energy, $\mathcal L^{M}_\Sigma$ (eV$^2$), member $+$, uniform allocation, stage E: median over 200 replicas at $10^7$ shots, exact outcome probabilities ($\infty$) and noiseless circuits; median $|\Delta\Sigma(i\omega_0)|$ (eV) at the lowest frequency; discretization error $\varepsilon^{M}_{\rm disc}$ against $N_b=10$.}
\label{tab:sm_matsubara}
\centering
\footnotesize
\setlength{\tabcolsep}{3pt}
\begin{tabular}{cccccccccc}
\hline\hline
 & \multicolumn{4}{c}{QSE-S} & \multicolumn{4}{c}{TEV} & \\
\cline{2-5}\cline{6-9}
$N_b$ & $10^7$ & $\infty$ & noiseless & $\omega_0$ & $10^7$ & $\infty$ & noiseless & $\omega_0$ & $\varepsilon^{M}_{\rm disc}$ \\
\hline
3 & 0.84 & 0.87 & 0.44 & 1.06 & 2.78 & 2.73 & 2.17 & 3.83 & 0.63 \\
4 & 0.44 & 0.55 & 0.41 & 0.34 & 0.95 & 0.89 & 1.38 & 1.19 & 0.064 \\
5 & 0.87 & 0.84 & 0.76 & 0.84 & 2.86 & 2.83 & 2.29 & 3.66 & 0.014 \\
\hline\hline
\end{tabular}
\end{table}

\clearpage
\onecolumngrid
\section{Quantum impurity solvers in the literature}
\label{sm:biblio}

Table~\ref{tab:literature} collects the quantum impurity solvers proposed for DMFT and for impurity Green's functions that have been tested on quantum hardware or in simulations of their circuits, ordered by the largest number of bath sites for which a Green's function or a spectral function is reported. The self-consistency loop has been closed on hardware only for two-site models, larger baths have been reached either with a single call of the solver on a classically converged bath or without gate noise, and ground-state properties alone have been obtained for much larger impurity models. Beyond the comparison of circuit families without noise of Ref.~\cite{Sakurai2024}, to our knowledge none compares solver families on the same problem, at equal shot budgets and, separately, equal numbers of executed $CZ$ gates, under the noise of a specific platform. Abbreviations: VQE, variational quantum eigensolver; qEOM, quantum equation of motion; ZNE(C), zero-noise extrapolation (with Clifford circuits); M3, matrix-free measurement mitigation; SPAM, state preparation and measurement; DOS, density of states; DMRG, density-matrix renormalization group; HW, quantum hardware; Em., emulator or classical simulation of the circuits.

\begin{longtblr}[caption={Quantum impurity solvers for DMFT and impurity Green's functions, ordered by the largest number of bath sites $N_b$ for which a Green's function or spectral function is reported (bath orbitals for multi-orbital impurities); the last entry before this work reports ground-state properties only and is listed for scale. Qubits: $2(N_{\rm imp}+N_b)$, with $N_{\rm imp}$ the number of impurity orbitals, plus ancillas where stated.},label={tab:literature}]
{width=\textwidth,colspec={X[0.5,l]X[2.6,l]X[1.6,l]X[2.1,l]X[3.2,l]},cells={font=\scriptsize},rowhead=1,hline{1,Z}={0.08em},hline{2,Y}={0.05em},rowsep=1.5pt}
Ref. & Solver & $N_b$ (qubits) & Platform, noise & Reported outcome \\
\cite{Keen2020} & Trotterized time-domain $G$, classical fit in frequency & 1 (4+1), two-site DMFT & HW: IBM superconducting; exponential extrapolation, readout correction & Loop closed on HW for the half-filled Mott insulator; no convergence in the metallic phase \\
\cite{Rungger2020} & VQE for ground and excited states in an ED-type solver & 1 (4; 2 with constrained ansatz), two-site DMFT & HW: IBM superconducting and $^{171}$Yb$^+$ trapped ions; SPAM correction & Loop closed on IBM with the 2-qubit ansatz, $V=0.755$ vs.\ $0.745$ exact, with weights from a sum rule; benchmark on ions without loop \\
\cite{Steckmann2023} & Cartan fast-forwarding; Hadamard test & 1 (4+1), two-site DMFT & HW: ibmq\_manila, 77 CNOTs; readout mitigation, post-selection, randomized Cartan, Fourier filtering & Loop closed on HW; $Z(U)$ across the Mott transition, saturating at the noise floor in the insulator \\
\cite{Backes2023} & Krylov variational algorithm, continued fraction & 1 (5), Hubbard--Holstein, one boson & HW: ibm\_kawasaki (Falcon); no mitigation & Self-consistency located by a scan of $V$ on device data; gap and satellites shifted ($\Delta=0.9$ vs.\ $1.25$) \\
\cite{Ehrlich2025} & VQE, Lehmann representation & 1 (4), two-site DMFT & HW: IBMQ Ehningen (single VQE runs); loop in shot-limited simulation, $10^4$ shots & Propagation of shot and device errors to $\Sigma$; loop on HW left as future work \\
\cite{Yao2021} & Gutzwiller variational embedding; VQE (UCCSD, one parameter) for the embedding Hamiltonian; no impurity Green's function & 1 (4; 2 after parity tapering), periodic Anderson model & HW: Rigetti Aspen-4, 2 CNOTs; readout symmetrization & Self-consistency closed on HW; metallic, Kondo and Mott phases reproduced, $Z$ within ${\sim}2\%$ of the statevector result \\
\cite{Wolf2026DMFT} & Compressed time evolution; Lehmann fit & 2 (6), CaCuO$_2$ & HW: ibm\_torino; error mitigation & Hubbard bands and quasiparticle peak resolved; one-shot, self-consistency beyond current HW \\
\cite{Diniz2024} & VQE; Hamiltonian moments; Lanczos continued fraction & 1--3 (4--8) & Loop with statevector up to $N_b=3$ and with the H1-1E emulator at $N_b=1$; emulator at $N_b=2$ and HW (Quantinuum H1-1) at $N_b=1$ only for the final iteration; no mitigation & Peak positions agree with ideal simulation at $N_b=1$ \\
\cite{Singh2026} & Symmetry-adapted VQE; Trotter evolution, Hadamard test & 3 (8) & Statevector; no noise & Energy error ${<}0.01\%$; deviations in low-energy features at weak coupling \\
\cite{Jones2025} & Symmetry-preserving ansatz; Krylov variational algorithm & $G$ up to 4 (10); ground state up to 6 (14) & Em.; no noise & $G$ within 10\% up to $N_b=3$ with linear-depth ansatz \\
\cite{Karabin2026} & VQE; Hamiltonian moments, Hankel determinants, continued fraction & 5 (12); energies at 7, particle--hole symmetric & Em.\ with finite sampling only & DOS shown up to $N_b=5$, with poor agreement at $N_b=5$ for some $U$; noiseless ground-state energies within ${\sim}5\%$ at $N_b=5,7$ \\
\cite{Pedersen2026} & QSCI: determinants sampled on HW, classical diagonalization in their span and in its $N\pm1$ extensions; Lehmann representation & 5 (20), five Fe $3d$ orbitals, Fe-heme & HW: Quantinuum Reimei; Hartree--Fock trial state with 96 two-qubit gates, $3\times10^4$ shots; post-selection on $(N_\uparrow,N_\downarrow)$, augmentation under time reversal & Ground-state fidelity $0.982$, energy 49\,meV above ED; real-frequency $A$ and causal $\Sigma$ close to ED; one call on a converged DFT+DMFT bath \\
\cite{Selisko2025} & VQE ground state (noiseless optimization); truncated qEOM; Lehmann representation & 5, 6 (12, 14), Ca$_2$CuO$_2$Cl$_2$ & HW: ibm\_torino; M3 readout mitigation, ZNE at 12 qubits, ZNEC & $Z=0.265$ vs.\ $0.271$ (ED); DOS agrees within $\pm0.2$\,eV of $E_F$, deviations near 3\,eV; one call on a classically converged DMFT bath (CT-HYB, then ED), one-shot DFT+DMFT \\
\cite{Hogan2026} & Gaussian-state superposition; partially compressed Trotter; Hadamard test & $G$ up to 7 Em.; 3 (8+1) on HW, Bethe lattice & HW: ibm\_sherbrooke, single correlator; Pauli twirling, dynamical decoupling, rescaling & HW correlator matches noiseless Trotter; DMFT convergence shown without noise \\
\cite{Jamet2022} & QSE with multigrid Trotter; Lanczos continued fraction & 7 (16), Bethe lattice & Em.\ (Qulacs); no noise & Loop closed; DOS agrees with exact in the metallic ($U=2$) and Mott ($U=8$) regimes \\
\cite{Jamet2023} & DMRG state compiled to a circuit; QSE; Lanczos continued fraction & 9 (24), three orbitals, SrVO$_3$ & Em.\ (Qulacs); no noise & Exact DOS with exact compilation, or with variational compilation ($F\simeq0.93$) and the MPS energy \\
\cite{Patel2026} & Sample-based Krylov diagonalization; Lanczos continued fraction & 7, 9, 11 (16--24), particle--hole symmetric chain & Em.\ with exact Born sampling; no gate noise & $\max_\omega|A-A_{\rm exact}|$ below the $0.05$ threshold at $\eta=0.1$ \\
\cite{Yu2025SKQD} & Sample-based Krylov diagonalization, ground state only & 41 (85), SIAM; 4 impurities, 28 bath sites (70) & HW: IBM Heron & Ground-state energy and two-point correlations vs.\ DMRG; no $G$ \\
This work & Real-time correlators (TEV) and time-evolution subspace expansion (QSE-S); post-selection on $(N_\uparrow,N_\downarrow)$; sum-rule normalization and envelope correction & 3--5 (8--12, +1), La$_2$CuO$_4$, $U=5$ and $1$ & Em.; gate noise with atom loss, global $R_X$ pulses, finite sampling; readout as post-selection cost & Insulating configuration: median spectral error at $\eta=0.5$ below half the discretization error at $N_b=3$--5, at $N_b=5$ from fewer than $10^5$ shots; self-energy above it at $N_b=5$ except with the matrix pencil on the TEV data; envelope correction fails in the metallic configuration studied \\
\end{longtblr}

\end{document}